\documentclass[11pt,letterpaper]{article}

\usepackage[dvipsnames]{xcolor}
\usepackage{tikz}
\usepackage[T1]{fontenc}
\usepackage{lmodern}
\usepackage[margin=1in,headheight=14pt,headsep=17pt,footskip=30pt]{geometry}
\usepackage{amsmath,amssymb,amsthm,mathtools}
\usepackage{array,booktabs,url,graphicx}
\definecolor{deep}{RGB}{15,39,54}
\definecolor{inkblue}{RGB}{25,91,155}
\definecolor{ochre}{RGB}{197,76,18}
\definecolor{sea}{RGB}{0,112,105}
\definecolor{cloudblue}{RGB}{69,131,179}
\definecolor{quiet}{RGB}{69,77,82}
\usepackage[colorlinks=true,linkcolor=deep,citecolor=deep,urlcolor=deep,
  filecolor=deep,bookmarksnumbered=true,bookmarksopen=true,bookmarksopenlevel=1,
  pdfauthor={Minhao Liu},pdfsubject={From Border Rank to Quantization and Dropout},
  pdfkeywords={precision region, border rank, tensor decomposition, numerical stability, mixed-precision quantization, bit allocation, low-rank computation, component dropout, low-rank approximation, Strassen multiplication, singular value decomposition, weight decay}]{hyperref}
\usepackage[capitalise,noabbrev]{cleveref}
\newcommand{\F}{\mathbb F}
\newcommand{\R}{\mathbb R}
\newcommand{\C}{\mathbb C}
\newcommand{\Z}{\mathbb Z}
\newcommand{\eps}{\varepsilon}
\newcommand{\1}{\mathbf 1}
\newcommand{\pr}{\mathcal P}
\newcommand{\cB}{\mathcal B}
\newcommand{\rad}{\boldsymbol u}
\newcommand{\del}{\boldsymbol\delta}
\newcommand{\bits}{\boldsymbol b}
\newcommand{\rates}{\boldsymbol r}
\newcommand{\price}{\boldsymbol w}
\newcommand{\ve}{\boldsymbol e}
\newcommand{\rankb}{\underline{\mathrm R}}
\newcommand{\rankt}{\mathrm R}
\newcommand{\tr}{\operatorname{tr}}
\newcommand{\spn}{\operatorname{span}}
\newcommand{\diag}{\operatorname{diag}}
\newcommand{\norm}[1]{\lVert#1\rVert}
\newcommand{\ceil}[1]{\lceil#1\rceil}
\newcommand{\floor}[1]{\lfloor#1\rfloor}
\newcommand{\doi}[1]{\href{https://doi.org/#1}{\nolinkurl{#1}}}
\newcommand{\preprint}[1]{\href{https://arxiv.org/abs/#1}{arXiv:#1}}
\makeatletter
\newcommand{\runhead}{Minhao Liu}
\def\ps@precision{%
  \def\@oddhead{\normalfont\footnotesize\color{quiet}\runhead\hfil\thepage}%
  \let\@evenhead\@oddhead
  \def\@oddfoot{}\let\@evenfoot\@oddfoot}
\def\toclevel@part{0}
\makeatother
\newcommand{\papertitle}{Precision Complexity of Algebraic Computation}
\newcommand{\papersubtitle}{From Border Rank to Quantization and Dropout}
\newcommand{\byline}{Minhao Liu\par\vspace{3pt}%
  {\small Texas Tech University, Lubbock, Texas, USA\par
   \href{mailto:minhliu@ttu.edu}{minhliu@ttu.edu}}}

\makeatletter
\let\captionsmall\@makecaption
\long\def\@makecaption#1#2{\begingroup\small\captionsmall{#1}{#2}\endgroup}
\makeatother
\makeatletter
\newcommand{\mathspacing}{%
  \abovedisplayskip=7pt plus 2pt minus 2pt
  \belowdisplayskip=7pt plus 2pt minus 2pt
  \abovedisplayshortskip=2pt plus 1pt
  \belowdisplayshortskip=4pt plus 1pt minus 1pt}
\AtBeginDocument{\mathspacing}
\renewcommand{\section}{\@startsection{section}{1}{0pt}%
 {-2.6ex plus -.6ex minus -.2ex}{1.25ex plus .15ex}{\normalfont\Large\bfseries}}
\renewcommand{\subsection}{\@startsection{subsection}{2}{0pt}%
 {-2.05ex plus -.4ex minus -.2ex}{.9ex plus .15ex}{\normalfont\large\bfseries}}
\renewcommand{\paragraph}{\@startsection{paragraph}{4}{0pt}%
 {1.5ex plus .25ex minus .15ex}{-.8em}{\normalfont\normalsize\bfseries}}
\makeatother
\hypersetup{pdftitle={Precision Complexity of Algebraic Computation. From Border Rank to Quantization and Dropout}}
\renewcommand{\runhead}{Minhao Liu\hspace{1.5em}\textit{\papertitle}}
\newtheorem{theorem}{Theorem}
\newtheorem{proposition}{Proposition}
\newtheorem{corollary}{Corollary}
\theoremstyle{definition}
\newtheorem{definition}{Definition}
\newcommand{\statementroom}{\par\penalty-50\relax
  \ifdim\pagegoal<\dimexpr\pagetotal+4\baselineskip\relax\newpage\fi}
\AddToHook{env/theorem/before}{\statementroom}
\AddToHook{env/corollary/before}{\statementroom}
\AddToHook{env/proposition/before}{\statementroom}
\AddToHook{env/definition/before}{\statementroom}
\newcommand{\Rob}{R_{\mathrm{box}}}
\newcommand{\IntE}{E_{\rm int}}
\newcommand{\NearE}{E_{\rm near}}
\newcommand{\ProbE}{E_{{\rm near},\alpha}}
\newcommand{\begstep}[1]{\par\medskip\noindent\textit{#1.}\enspace}
\newcommand{\paperpart}[2]{%
  \par\penalty-40
  \ifdim\pagegoal<\dimexpr\pagetotal+7\baselineskip\relax\newpage\fi
  \phantomsection\addcontentsline{toc}{part}{#1. #2}%
  \medskip\noindent{\color{deep}\small\sffamily\bfseries #1\quad #2}\par\nobreak
  \vspace{-.52\baselineskip}\nobreak}
\newcommand{\articlelink}[2]{\hyperlink{#1}{#2}}
\newtheoremstyle{appendixstyle}{5pt plus 1pt}{4pt plus 1pt}%
  {\itshape}{}{\bfseries}{.}{.5em}{}
\theoremstyle{appendixstyle}
\newtheorem{suppProp}{Proposition}[section]
\newtheorem{suppLemma}[suppProp]{Lemma}
\crefname{suppProp}{Proposition}{Propositions}
\Crefname{suppProp}{Proposition}{Propositions}
\crefname{suppLemma}{Lemma}{Lemmas}
\Crefname{suppLemma}{Lemma}{Lemmas}
\AddToHook{env/suppProp/before}{\statementroom}
\AddToHook{env/suppLemma/before}{\statementroom}
\makeatletter
\def\ps@transition{\def\@oddhead{\normalfont\footnotesize\color{quiet}%
  Supplementary material\hspace{1.4em}\textit{\papertitle}\hfil\thepage}%
  \let\@evenhead\@oddhead\def\@oddfoot{}\let\@evenfoot\@oddfoot}
\makeatother
\newcommand{\chapterstart}[2]{\par\penalty-50\relax
  \ifdim\pagetotal>.79\textheight\clearpage
  \else\ifdim\pagetotal>0pt
    \vspace{1.0\baselineskip}\thispagestyle{transition}%
  \fi\fi\phantomsection
  \addcontentsline{toc}{part}{#1. #2}%
  \renewcommand{\runhead}{Supplementary material\hspace{1.4em}#1.\enspace #2}%
  \noindent{\sffamily\bfseries\color{deep}#1\enspace}
  \noindent{\Large\bfseries #2\par}\vspace{4pt}\noindent}
\begin{document}
\thispagestyle{plain}
\pdfbookmark[0]{Precision Complexity of Algebraic Computation}{title}
\begin{center}
{\LARGE\bfseries \papertitle\par}
\vspace{4pt}
{\Large \papersubtitle\par}
\vspace{11pt}
{\large\byline\par}
\end{center}
\begin{abstract}
How many bits must each product carry when the formula can change
with the requested accuracy? For fixed-size programs with exact
affine operations, we define the precision region of a nonaffine
target in the coefficient closure of the nominal outputs. Its radial
function determines optimal worst-case accuracy under independent
product perturbations to within a bounded number of bits.

For real bilinear maps the same law governs independent component
dropout and deterministic quantization. Given an affine decoder of
quantized products on independent uniform input balls, we recover
a formula on the original unit directions, even when they coalesce.
Mean error $e$ for arbitrary interval codes gives residual $O(e)$
and term norms $O(2^{b_i}e)$. For midpoint codes a fixed positive
success probability suffices.

At finite precision, a lower bound from nested approximations is
exact for scalar bilinear forms by singular value decomposition.
For real $2\times2$ matrix multiplication in the box model, saving
one of eight products costs exactly one extra bit of common integer
precision at relative tolerance $2^{-L}$ for every positive integer
$L$. A change of basis in Strassen's algorithm attains this bound. Two tensors with the
same rank and border rank have different precision regions and
different optimal loss exponents under dropout and weight decay.
\end{abstract}
\noindent{\small\textit{Keywords.} Precision region, border rank, numerical stability,
mixed precision, deterministic quantization, dropout, low-rank approximation.\par}

\paperpart{I}{The transfer principle}
\section{The price of saving one product}\label{sec:intro}

Consider the first eight coefficients of a product of polynomials,
\[
 y_j=a x_j+b x_{j-1},\qquad 0\le j<8,\qquad x_{-1}=0 .
\]
Nine real products suffice by interpolation. Eight suffice for
arbitrarily small error. What does saving the ninth product cost?
Use exact linear operations and independent relative perturbations
of size at most $2^{-b_i}$ at the products. At absolute Frobenius
coefficient tolerance $2^{-L}$, the minimum total precision rises
from $9L+O(1)$ to $36L+O(1)$. For $n\ge2$ coefficients the
corresponding factor in the leading cost is $n/2$ over $\R$.
At $n=8$ and $L=53$ a nine-product formula uses $528$ bits, while
every eight-product formula needs at least $1878$, even with
unequal widths (\cref{sec:taps}).

This question has a long history. Bini, Lotti and Romani
\cite[Proposition~4.1]{blr} and Romani \cite[CNR report, Section~4]{romani}
balance approximation and arithmetic errors in a prescribed
approximate bilinear algorithm. A residual of order $t^h$ and
an arithmetic error bound of order $2^{-b}t^{-a}$ give an upper
bound of order $2^{-bh/(a+h)}$. What if a competing formula uses
a different degeneration, allocates precision unequally or exploits
cancellation between deterministic rounding errors?

For a bilinear target $T$, rank $\rankt(T)$ counts the products
required for exact evaluation, and border rank $\rankb(T)$ counts
those required for approximation to arbitrary accuracy. Between
these two budgets some term norm must diverge
\cite[Proposition~4.8]{ds}. We track each term.
The vector $\rates$ records budgets $Lr_i+O(1)$ sufficient for error
$2^{-L}$. The resulting precision region determines the optimal
error exponent along every allocation. The crucial step for
quantization runs from performance back to a decomposition.
It recovers controlled output columns without assuming independent
rounding errors or bounding the original decoder.

A common rate predicts the decay of optimal dropout loss, while
individual rates can select different circuits for the same polynomial.

\paragraph{Relation to numerical stability.}
Bini and Lotti \cite[Section~3]{bl1980}, Demmel et al.\
\cite[Section~3]{ddhk} and Ballard et al.\ \cite[Theorem~3]{ballard}
analyze forward error in recursive matrix multiplication.
Dai and Lim \cite[Theorem~3.3]{dl} relate bilinear growth factors
to forward error. Dumitriu et al.\ \cite[Theorem~4.6]{dum}
study a floating-point interpolation algorithm built from
approximate matrix multiplication. Our lower bounds optimize over
formulas at fixed width. The geometric part uses semialgebraic
feasibility. The two deterministic converses use integer differences
and local tests of step functions, respectively.

\paragraph{What is charged.}
In the box model each product has its own unit roundoff.
Exact linear combinations and coefficient storage isolate this cost
from other effects in mixed-precision arithmetic \cite[Sections~2--4]{mary}.
Nonlinear splitting of operands into slices as in the Ozaki
scheme \cite{ozaki} falls outside the model. A backward error analysis of a floating-point program must also account for input representation and reuse.
\section{The precision region and precision transfer}\label{sec:region}

Fix $\F=\R$ or $\C$, the dimensions, a nonaffine polynomial target
$f$ and $m\ge1$ ordered product sites. In a circuit,
\begin{equation}\label{eq:program}
  \widehat q_i=(1+\delta_i)A_i(x,\widehat q_{<i})B_i(x,\widehat q_{<i}),
  \qquad \widehat P=C(x,\widehat q).
\end{equation}
The maps $A_i,B_i,C$ are affine and exact. All uses of a product share its error. A nominal output sets all $\delta_i=0$.
In the separate bilinear model each product multiplies one linear
form in each input. The output consists of linear combinations of
the products alone. All infima are taken within the specified model. Zero terms
are allowed. A complex multiplication counts as one site over $\C$.

A formula is chosen before inputs and errors, and may change with the
requested precision. Only product precision is charged. With real $\bits\ge0$, put
$u_i=2^{-b_i}$ and use the Frobenius norm in fixed coefficient bases.
The optimal worst-case error under independent box perturbations is
\begin{equation}\label{eq:box}
       \Rob(\bits)=\inf_P\ \sup_{|\delta_i|\le u_i}
                              \norm{\widehat P-f}_F ,
\end{equation}
where the errors range freely over real intervals or complex discs.

\begin{definition}[Precision region]\label{def:region}%
\addcontentsline{toc}{subsection}{Definition~\thedefinition. Precision region}%
At multiplication budget $m$ the \emph{precision region} is
\begin{equation}\label{eq:def}
 \boxed{\displaystyle
 \pr_m(f)=\{\rates\in\R_{\ge0}^m:\ \Rob(L\rates)=O(2^{-L})
                                     \text{ as }L\to\infty\}.}
\end{equation}
\end{definition}

Equivalently, $\rates\in\pr_m(f)$ exactly when $L\rates+c\1$
bits suffice for error at most $2^{-L}$ for some fixed $c\ge0$
and all large $L$ (\cref{sec:shifts}). Zero rates allow bounded
precision.

\subsection{A finite minimization for bilinear maps}\label{sec:finite}

For a bilinear map $T$ at any fixed width allow $m$ terms
$S_i=a_i\otimes c_i\otimes w_i$ of rank at most one. Put
$s_i=\norm{S_i}_F$ and $E=\norm{\sum_i S_i-T}_F$. Define
\begin{equation}\label{eq:q}
 \boxed{\displaystyle
 Q_{T,m}(\bits)=\min_{S_1,\dots,S_m}
       \left(E^2+\sum_{i=1}^m 2^{-2b_i}s_i^2\right)^{1/2}.}
\end{equation}
At fixed bits the sublevels bound all $s_i$ and the rank-one cones
are closed, so the minimum exists.

At equal widths the penalty is proportional to $\sum_i s_i^2$.
Phan, Tichavsk\'y and Cichocki minimize this sum subject to a residual cap \cite[preprint, (3)]{epc}. Writing
$h(t)=\inf_{E\le t}\sum_i s_i^2$ for the residual-constrained
value gives $Q^2=\inf_{t\ge0}\{t^2+4^{-b}h(t)\}$ at common
width $b$. This identity compares values and leaves open which
constrained minimizers a penalty can attain. For exact real seven-term
$2\times2$ matrix multiplication the sum is the objective $\Phi$
of Xie et al.\ \cite[Sections~2.1--2.2 and Theorem~1]{fp8}, with
minimum $200/9$. They model roundoff on encoded operands. Here
errors enter at products and $E$ may be positive.

Over $\R$, take independent multipliers $\eta_i$ equal to $0$ with
probability $p_i$ and $1/(1-p_i)$ otherwise. At odds
$d_i=p_i/(1-p_i)=u_i^2$, denote the infimum of
$(\mathbb E\norm{\sum_i \eta_i S_i-T}_F^2)^{1/2}$ by $D(\bits)$.

For deterministic quantization take independent uniform inputs on
the real Euclidean unit balls $B_d$ and $B_k$, integers $b_i\ge1$, $N_i=2^{b_i}$
and unit $a_i,c_i$. An affine decoder sees only the product codes,
\begin{equation}\label{eq:quant}
     F(x,y)=w_0+\sum_i w_i\,q_i\big((a_i^T x)(c_i^T y)\big).
\end{equation}
Each $q_i$ is constant on at most $N_i$ consecutive intervals
partitioning $[-1,1]$. Let $\IntE$ be the infimum of
$\mathbb E\norm{F-T}_2$ over thresholds, levels, directions and
decoders. For nearest midpoints of $N_i$ equal cells let $\NearE$ denote
the optimal uniform error and $\ProbE$ the infimum error bound
met with probability at least a fixed $\alpha\in(0,1]$.
\subsection{One law for all allocations}\label{sec:law}

For a region $\pr$ write
\begin{equation}\label{eq:radial}
 g_{\pr}(\bits)=\sup\big(\{0\}\cup\{t>0:\bits/t\in\pr\}\big).
\end{equation}
Bits are nonnegative reals, restricted to positive integers for interval codes. Each model optimizes its own formula and, where
applicable, its own encoder and affine decoder.

\hypertarget{transfer}{}
\begin{theorem}[Precision transfer]\label{thm:transfer}%
\addcontentsline{toc}{subsubsection}{Theorem~\thetheorem. Precision transfer}%
Fix the model, field, dimensions and product budget $m$. Let $f$
be nonaffine and in the ordinary coefficient closure of the nominal
outputs. For every admissible allocation,
\begin{equation}\label{eq:main}
 \boxed{\displaystyle
      -\log_2\mathcal E(\bits)=g_{\pr_m(f)}(\bits)+O(1).}
\end{equation}
Here $\mathcal E=\Rob$ in either model. For bilinear maps one may
take any error on the corresponding line below, under the hypotheses
of \cref{sec:finite}. More precisely,
\begin{align}
       Q&\le\Rob\le\sqrt{m+1}\,Q &&(\F\in\{\R,\C\}),\label{eq:opt}\\
       D&=Q\asymp\IntE\asymp\NearE\asymp\ProbE
                                        &&(\F=\R).\label{eq:models}
\end{align}
All bounds are uniform in $\bits$ for fixed problem data and
fixed $\alpha\in(0,1]$ where applicable. The region is a finite
union of closed upward rational polyhedra. Its radial function
$g$ is continuous, positively homogeneous and piecewise linear
with nonnegative rational slopes, and
\mbox{$\pr_m(f)=\{\rates\ge0:g(\rates)\ge1\}$}.
\end{theorem}

Here $\asymp$ gives two-sided bounds up to constant factors.
The mask identity also holds for real bit counts. Errors can
cancel in a fixed formula. Both quantization converses recover
new output columns on the original directions, with constants
independent of angles, thresholds and decoder coefficients
(\cref{sec:converse,sec:meanmain}). Even when optimal errors
agree to bounded bits, their rankings can differ (\cref{sec:reversalmain}).

\par\ifdim\pagetotal>.8\textheight\newpage\fi
\subsection{Reading the region}\label{sec:reading}

\hypertarget{matrixform}{}
\begin{corollary}[Matrix characterization]\label{cor:matrix}%
\addcontentsline{toc}{subsubsection}{Corollary~\thecorollary. Matrix characterization}%
For real bilinear $T\ne0$ with $m\ge\rankb(T)$, use its matrix on
$x\otimes y$ in orthonormal bases. Fix $Z=[z_1,\ldots,z_m]$,
$z_i=a_i\otimes c_i$, $\norm{a_i}_2=\norm{c_i}_2=1$, and put
\begin{equation}\label{eq:gram}
       G_{\bits}(Z)=I+\sum_{i=1}^m 4^{b_i}z_i z_i^T .
\end{equation}
Let $\mathcal E^Z$ denote any bilinear optimum in
\cref{thm:transfer} with only these directions fixed.
Uniformly in $Z$ and admissible bits,
\begin{equation}\label{eq:fixed}
       \boxed{\mathcal E^Z(\bits)\asymp Q_Z(\bits)
               =\norm{T G_{\bits}(Z)^{-1/2}}_F .}
\end{equation}
Moreover $\min_Z Q_Z(\bits)=Q(\bits)\asymp 2^{-g(\bits)}$. A vector $\rates\ge0$
lies in $\pr_m(T)$ exactly when for some fixed $C>0$ and every
small $\eps>0$ some $Z=Z(\eps)$ satisfies
\begin{equation}\label{eq:matrixorder}
       T^TT\preceq C\left(\eps^2 I+
              \sum_{i=1}^m\eps^{2(1-r_i)}z_i z_i^T\right).
\end{equation}
\end{corollary}
\begin{proof}
Set $\Delta=\diag(4^{-b_i})$. For $W$ with output columns $w_i$,
\[
 Q_Z^2=\min_W\big\{\norm{T-WZ^T}_F^2+\tr(W\Delta W^T)\big\}.
\]
Substituting $W_*=TZ(Z^TZ+\Delta)^{-1}$ gives the norm in
\eqref{eq:fixed}. Both quantization converses in
\cref{sec:converse,sec:meanmain} keep the $z_i$ and recover a new
$W$ with residual $O(e)$ and columns of norm $O(2^{b_i}e)$ from
error $e$. The forward estimates and the mask identity also hold
at fixed $Z$ (\mbox{\hyperref[sec:fixedZ]{Section~\ref*{sec:fixedZ}}}). The minimum over directions
exists by compactness. At $\bits=L\rates$ and $\eps=2^{-L}$,
\eqref{eq:matrixorder} is equivalent by congruence to
$\norm{TG_{\bits}(Z)^{-1/2}}_{\rm op}\le\sqrt C\,\eps$.
The operator and Frobenius norms are equivalent in fixed dimensions.
\end{proof}

With midpoints and zero offset, $W_*$ gives uniform error at most
$\sqrt{m+1}\,Q_Z$, within a fixed factor of the best interval
\emph{mean} error (\cref{prop:constants}). Elimination is weighted
least squares, related to linear estimation with dithered quantizers
within their dynamic range \cite[preprint, Lemma~1]{shlez}.
Recovery gives \eqref{eq:fixed} for deterministic codes. The
separability constraint on $Z$ keeps the global search nonconvex.

\begin{corollary}[Termwise precision criterion]\label{cor:criterion}%
\addcontentsline{toc}{subsubsection}{Corollary~\thecorollary. Termwise precision criterion}%
Let $T\ne0$ be bilinear over $\F=\R$ or $\C$, let
$m\ge\rankb(T)$ over that field, and fix $\rates\ge0$.
Then $\rates\in\pr_m(T)$ if and only if, for every sufficiently
small $\eps>0$, there exist $m$ tensors $S_i=S_i(\eps)$ of rank
at most one over $\F$ such that
\begin{equation}\label{eq:termbound}
  \boxed{\norm{\textstyle\sum_i S_i-T}_F=O(\eps),\qquad
  \norm{S_i}_F=O(\eps^{1-r_i})\quad(1\le i\le m).}
\end{equation}
The constants are independent of $\eps$.
\end{corollary}
\begin{proof}
At $\eps=2^{-L}$, membership is equivalent to $Q(L\rates)=O(\eps)$
by \eqref{eq:def} and \eqref{eq:opt}. The nonnegative terms of \eqref{eq:q}
give exactly \eqref{eq:termbound} for a single formula at each
tolerance, since $m$ is fixed.
\end{proof}

A term of size $O(\eps^{-\gamma_i})$ thus permits rate
$\max(0,1+\gamma_i)$ at residual $O(\eps)$. Necessity for the
target requires a bound over all competitors. For interval codes $b_i=\max(1,\ceil{Lr_i})$ changes $Q$ by at most a factor of two,
even at zero rates.

\begstep{When the two ranks agree}
If $\rankb(T)=\rankt(T)=r$ and $m\ge r$, the region is
$\{\,\rates:r_{(r)}\ge1\,\}$ in decreasing order. Discard all
terms at rates below one. Each tends to zero, so at least $r$
terms must remain by border rank. Conversely, assign an exact
formula to the $r$ most precise sites. This leaves the finite cost
of the individual sites undetermined.

\begin{corollary}[Optimal precision cost]\label{cor:cost}%
\addcontentsline{toc}{subsubsection}{Corollary~\thecorollary. Optimal precision cost}%
Under the assumptions of \cref{thm:transfer}, let $\cB_L$ consist
of the allocations at which some program attains box error at most
$2^{-L}$. For every fixed price vector $\price\ge0$,
\begin{equation}\label{eq:price}
 C_{\price}(L):=\inf_{\bits\in\cB_L}\price\cdot\bits
       =L\min_{\rates\in\pr_m(f)}\price\cdot\rates+O(1).
\end{equation}
\end{corollary}
\begin{proof}
Minimize on each nonempty polyhedron. By \eqref{eq:main} and
homogeneity, feasible $\bits$ satisfy $\bits/(L-K)\in\pr_m(f)$
for some fixed $K$ and $L>K$. Conversely $(L+d)\rates$ at a
minimizer gives $\Rob<2^{-L}$ for sufficiently large fixed $d$,
hence feasibility. Rounding up costs at most $\norm{\price}_1$.
\end{proof}

\hypertarget{integerprice}{}
For integral $L$ and $\bits$ the minimum box price has an eventually periodic
remainder, with a common period for all $\price\ge0$.
The feasible pairs are the lattice points in a finite union of
rational polyhedra (\mbox{\hyperref[prop:lattice]{Proposition~\ref*{prop:lattice}}}).
\section{Proof of precision transfer}\label{sec:proof}

We first compare feasible allocations to dilates of the region.
For codes we recover a formula from successful integer differences
or from step functions with nearly cancelling jumps.
\hypertarget{shifts}{}
\subsection{Bounded shifts in the bit vector}\label{sec:shifts}

For a fixed program expand $\widehat P-f=\sum_\nu D_\nu\del^\nu$
in the errors at the original product sites. In particular $D_0$
is the nominal discrepancy. Polynomial interpolation of
$\widehat P-f$ at $\delta_i=u_i z_i$ on a fixed grid in $[-1,1]^m$
gives
\begin{equation}\label{eq:extract}
  \sup_{|\delta_i|\le u_i}\norm{\widehat P-f}_F
        \asymp \max_\nu \norm{D_\nu}_F\prod_i u_i^{\nu_i}.
\end{equation}
Degrees depend only on $m$. Fixed inverse interpolation and the
triangle inequality give both bounds, so a bounded shift in bits
changes error by at most a constant factor, even after optimization.

If $L\rates+c\1\in\cB_L$ eventually, removing $c$ bits gives
$\Rob(L\rates)\le C2^{-L}$. Conversely, given that bound, choose
$d>0$ with $C2^{-d}<1$. At $(L+d)\rates$ the infimum is strictly
below $2^{-L}$. Thus $L\rates+d\norm{\rates}_\infty\1$ is feasible,
even at zero rates. We prove a uniform statement for fixed $H,K>0$
and a finite union $\pr$ of rational polyhedra,
\begin{equation}\label{eq:shifts}
        L\pr+K\1\ \subseteq\ \cB_L\
                       \subseteq\ L\pr-K\1 \qquad (L\ge H).
\end{equation}
For general logarithmic limit sets see
\cite[Theorem~3.11]{aless}, \cite[Theorem~6.9 of the preprint]{jsy}.
Vandame \cite[Theorem~7.72, p.~178]{vandame} bounds the directed
distance from the valuation set of a semialgebraic family over
convergent generalized Puiseux series to its specialized logarithmic
image by $O(1/\log t)$. At $t=2^L$ we have $\log_t u_i=-b_i/L$,
so the distance amounts to a bounded number of bits. Monotonicity gives both inclusions at
the same $L$ (\mbox{\hyperref[sec:geometry]{Section~\ref*{sec:geometry}}}).

Real quantifier elimination \cite{bpr} makes feasibility semialgebraic
in $(\eps,\rad)$, separating real and imaginary parts over $\C$.
Collect like monomials in each sign test. At $\bits=L\rates$ the
weight of $c_{a,\nu}\eps^a\rad^\nu$ is $a+\nu\cdot\rates$. Partition
the positive orthant into open cells of unique least weights in the
nonzero tests, leaving ties aside. Let $\pr$ be the union of closures
of cells where the winning coefficients' signs imply feasibility.
Choose $H\ge1$ so that in every test $2^H$ exceeds the sum of
absolute coefficients divided by the smallest nonzero absolute
coefficient. Whenever the weights $aL+\nu\cdot\bits$ within a
test are separated by at least $H$, the least one determines the
sign. That sign persists under simultaneous dilation of $L,\bits$.

Let $J$ count pairs within tests having different $\nu$.
At $L\ge H$ one can separate all weights by setting
\[
     \bits'=\bits+2H v,\qquad v\in\{1,\ldots,J+1\}^m.
\]
Indeed, fix all but one coordinate in which a pair differs. The
pair rules out at most one value there. The $J$ pairs together
exclude fewer than $(J+1)^m$ choices. Pairs with identical $\nu$
are already separated. Put $K=2H(J+1)$.

A feasible $\bits$ remains feasible after the shift, so
$\bits'/L$ is in a retained cell. Conversely each retained open
direction is eventually feasible by dominance. Thus $\pr$ is
exactly the set of finite limits of feasible $\bits/L$ as
$L\to\infty$. In particular it is upward closed, which gives the
right inclusion of \eqref{eq:shifts}. For the left inclusion start
at $\bits=L\rates$ with $\rates\in\pr$. The shifted direction lies
strictly above a nearby point of a retained open cell. It is
therefore feasible at all large dilations. Separation makes it
feasible at the current scale, and $\bits+K\1\ge\bits'$.
Thus \eqref{eq:shifts} holds. By closedness and the bounded-bit
interpretation of \cref{def:region}, $\pr=\pr_m(f)$.

The region is nonempty. Arbitrarily small nominal error followed
by sufficiently small radii gives feasible vectors at every scale,
and the shift gives a retained cell. At unit radii, setting all
$\delta_i=-1$ leaves an affine output, at positive distance from
$f$. Hence \eqref{eq:extract} excludes rate zero for the entire
vector. Add the nonnegative orthant to each polyhedron. This
preserves the union and lets us write each piece in the orthant as
$c_{jk}\cdot\rates\ge1$ with nonnegative rational normals. Then
\begin{equation}\label{eq:fan}
             g(\bits)=\max_j\min_k c_{jk}\cdot\bits
\end{equation}
is Lipschitz, equals \eqref{eq:radial} and has superlevel set
$\{g\ge1\}=\pr$. For
$g(\bits)\ge H$ apply the left inclusion at $L=g(\bits)$
and remove $K$ bits by \eqref{eq:extract}. For smaller $g$ use a
fixed program. Conversely the right inclusion implies
$L\le g(\bits+K\1)\le g(\bits)+O(1)$ for every attainable
$L\ge H$. Passing to the infimum of the errors proves
\eqref{eq:main} for $\Rob$.
The argument includes allocations whose directions vary with $L$.

\par\ifdim\pagegoal<\dimexpr\pagetotal+6\baselineskip\relax\newpage\fi
\subsection{Summand norms and independent masks}\label{sec:lossproof}

Averaging squared error over independent signs $\delta_i=\pm u_i$
gives $E^2+\sum_i u_i^2s_i^2$. The upper bound in \eqref{eq:opt}
follows from $E+\sum_i u_i s_i$ by Cauchy--Schwarz. The independent
centered masks $\eta_i-1$ have variance $d_i=u_i^2$, giving $D=Q$.
This variance calculation is classical for matrices
\cite[Theorem~1]{drop} and is a diagonal instance of the
covariance formula in \cite[preprint, Lemma~10]{pal}.
The same two estimates hold with prescribed directions. Neither
requires independent quantization residuals.

\hypertarget{midpointproof}{}
\subsection{Recovering a formula from rounded values}\label{sec:converse}

We quantize products. Ordentlich and Polyanskiy
\cite[preprint, Section~I]{ord} compress the input matrices
separately. Normalize the input factors in \eqref{eq:q}. Midpoints
add at most $\sum_i s_i/N_i$ to the error, so
$\max(\ProbE,\IntE)\le\NearE\le\sqrt{m+1}\,Q$.
We prove the reverse estimates allowing arbitrary cancellations.
\begstep{Nearest rounding on a set of successes}
Suppose the error is at most $e$ with probability $\ge\alpha>0$.
On $z=x\otimes y$ put $\xi_i=(a_i\otimes c_i)^Tz$. For midpoint
$q_i(\xi_i)=(2j_i+1)/N_i$ take $n_i=j_i\in\{-N_i/2,\ldots,N_i/2-1\}$
and set
\[
 A_{i,:}=\tfrac{N_i}{2}(a_i\otimes c_i)^T,\qquad
 W_{:,i}=\frac{2w_i}{N_i},\qquad
 w=w_0+\sum_i\frac{w_i}{N_i}.
\]
Then $F=Wn+w$ and $-1\le n_i-(Az)_i\le0$ even at ties, since
$|q_i(\xi_i)-\xi_i|\le1/N_i$. Hence
\[
     \norm{n-Az}_\infty\le1,\qquad
     \norm{Wn+w-Tz}_2\le e
\]
on the successful set.

Every vector in the unit ball of the tensor product is a sum of
a bounded number of differences of successful $z$'s. Here and below
the bound may depend on $\alpha$. To see this, take a positive
volume subset $U$ of a Euclidean unit ball. Pack translates of $U$
with centers in the ball, starting at zero, until the packing is
maximal up to null sets \cite[Lemma~3.6]{ruzsa}. There are at most
$C/|U|$ centers. The symmetric set
$V=\{v:|U\cap(U+v)|>0\}\subset U-U$ is open by continuity of
translations in $L^1$. Its translates to the centers cover
the ball. Connectedness gives a chain of overlapping translates
from zero to any desired point, with steps in $V-V$ and one last
step in $V$. Apply this to the $x$-fibers of success of measure
at least $\alpha/2$ and then to the set of $y$ with such fibers,
also of measure at least $\alpha/2$. This represents $u\otimes v$
for unit-ball vectors $u,v$. Sum over the columns of a matrix.

Lift these differences by the corresponding differences of codes.
For every unit-ball vector $v$ the resulting integer vector $N(v)$
satisfies
\[
        N(v)=Av+O(1),\qquad WN(v)=Tv+O(e).
\]
The defects $N(v)-2N(v/2)$ are bounded integers with images
$O(e)$ under $W$. Let $U_*$ be their real span. Every $N(v)$
belongs to $U_*$. Indeed, for any integer normal $h$ to $U_*$,
\[
           h^TN(v)=2^j h^T N(2^{-j}v)\qquad(j\ge1).
\]
The integer on the left is zero by divisibility. Integer normals
span $U_*^\perp$ since the defects are integral.

There are only finitely many possible defect bases. Hence
$\norm{W|_{U_*}}_{\rm op}=O(e)$. Compose $W$ with orthogonal
projection onto $U_*$ to obtain $\widetilde W$. It acts as $W$
on every lift and has norm $O(e)$. Consequently
\[
 (\widetilde W A-T)v=\widetilde W(Av-N(v))+(WN(v)-Tv)=O(e).
\]
The $i$th term of $\widetilde W A$ uses the original direction
$a_i\otimes c_i$ with output vector $(N_i/2)\widetilde W_{:,i}$.
The residual is $O(e)$ in Frobenius norm and the term norms are
$O(eN_i)$. Thus $Q\lesssim\ProbE$ by \eqref{eq:q}, even with a
different successful set at each allocation.

\par\ifdim\pagegoal<\dimexpr\pagetotal+5\baselineskip\relax\newpage\fi
\subsection{Arbitrary interval codes in mean error}\label{sec:meanmain}

\hypertarget{meanproof}{}We now drop the grid assumption and use
the mean error on the whole domain. A code can hide large jumps on
sets of small measure. We will test several such jumps at once. Let $x,y$ be independent and
uniform on the real Euclidean unit balls. In \eqref{eq:quant} allow
arbitrary values on at most $N_i$ intervals at site $i$, with unit
input directions and an affine decoder. Write
$e=\mathbb E\norm{F(x,y)-T(x,y)}_2$. We will keep the directions
and find new output vectors $v_i$ such that
\begin{equation}\label{eq:recover}
    \norm{T-\sum_i a_i\otimes c_i\otimes v_i}_F\lesssim e,
       \qquad \norm{v_i}_2\lesssim N_i e.
\end{equation}
All constants in this subsection depend only on the dimensions and
$m$. \mbox{\hyperref[thm:mean]{Proposition~\ref*{thm:mean}}} also bounds the new coefficients by the
variation of the original profiles.

\begstep{A scalar test}
Work in one output coordinate, with target $x^T B y$. Absorb the
decoder weights into step functions $Q_i$ and retain the offset.
The scalar $L^1$ error is at most $e$. Put $\mu_i=a_i^TM c_i$.
It suffices to prove
\begin{equation}\label{eq:meandual}
 |\langle B,M\rangle_F|\lesssim e
 \quad\text{whenever}\quad \norm M_F+\sum_i N_i|\mu_i|\le1 .
\end{equation}
Indeed the expression on the left of the constraint is the
support function at $M$ of the sum of the unit Frobenius ball
and the segments $[-N_i,N_i]a_i c_i^T$. By homogeneity and
separation, $B$ lies in $Ce$ times this convex body. Stacking
the resulting coefficients proves \eqref{eq:recover}.

\begstep{Turning thresholds into translates}
Choose a patch inside the balls with coordinates
\[
 x=\exp(t)(v_0+\xi),\quad \xi\perp v_0,\quad
 -2<t<-1,\quad u=(\xi,y)\ \text{near}\ u_0=(0,y_0),
\]
where $\norm{v_0}=1$ and $\norm{y_0}=1/2$. We can keep all
projections of the two center vectors on the respective directions
bounded away from zero. For any finite list the union of the
orthogonal hyperplanes misses a direction, and compactness of the
space of lists makes this choice uniform. On a sufficiently small
patch the Jacobian is bounded above and below. Put
\[
 g_i(u)=(a_i^T(v_0+\xi))(c_i^T y),\qquad
 f_i(u)=\log |g_i(u)/g_i(u_0)|.
\]
Here the logarithm is natural, $|g_i|\gtrsim1$, and every threshold
met on the patch has equation $t+f_i(u)=\text{constant}$.

There is no bound on individual decoder coefficients. To estimate the
pairing with $M$ we insert its action into a differential operator.
Use only active sites $I=\{i:\mu_i\ne0\}$. For $C\subseteq I$ define
\[
 G_C=\sum_{i\in C}\frac{\mu_i}{g_i(u)}Q_i(\exp(t)g_i(u)),
 \qquad P_M=\sum_{j,l}M_{jl}\partial_{x_j}\partial_{y_l}.
\]
Then $\partial_t^2G_I=\exp(t)P_M F$ in distributions.
Indeed at $z=\exp(t)g_i(u)$ the mixed derivative contributes
$\mu_i(Q_i'(z)+zQ_i''(z))$ to $P_M F$. One can smooth on the
line before taking derivatives since $z$ is a submersion.
Take smooth nonnegative unit-integral bumps $\chi$ in the angular
patch and $\varphi$ near zero. For a shift $\beta$ uniform on
$[-1.55,-1.45]$, two integrations by parts give
\begin{equation}\label{eq:meanfirst}
 \langle G_I,\chi(u)\varphi''(t-\beta)\rangle
   =\langle B,M\rangle_F\int\exp(t)\varphi(t-\beta)\,dt+O(e).
\end{equation}
The pairing uses $dt\,du$. The adjoint on the fixed bump,
including the change of volume, is bounded since $\norm M_F\le1$.
The integral is bounded below. We must control the left side
without a bound on a single jump height.

\begin{figure}[!htb]
\centering
\hypertarget{scales}{}
\begin{tikzpicture}[x=1cm,y=1cm,font=\small,>=stealth]
\begin{scope}
 \draw[->] (0,0)--(6.15,0) node[right] {$\zeta$};
 \fill[inkblue!18] (.55,-.18) rectangle (2.05,.18);
 \draw[inkblue,line width=.75pt] (.55,.28)--(.55,.40)--(2.05,.40)--(2.05,.28);
 \node at (1.3,.68) {$O(h)$};
 \foreach \x in {1,1.54}\fill[inkblue] (\x,0) circle(2.2pt);
 \node at (1.26,-.46) {$C$};
 \draw[ochre,line width=.8pt,fill=white] (5.24,0) circle(2.3pt);
 \node at (5.24,-.51) {$I\setminus C$};
 \draw[<->,thin] (1.56,.23)--(5.21,.23) node[midway,above] {$\gtrsim H$};
 \node at (3.15,-1.05) {(a) Separate a group};
\end{scope}
\begin{scope}[xshift=7.62cm]
 \fill[inkblue!18] (.38,.3) rectangle (5.88,.52);
 \draw[inkblue,line width=.85pt] (.38,.41)--(5.88,.41);
 \node at (3.13,.78) {Incoming support of length $O(H)$};
 \draw[->] (0,-.16)--(6.23,-.16) node[right] {$s$};
 \foreach \x in {1,2.05,3.1,4.15,5.2}{
  \draw[thin,black!55,densely dotted] (\x,.30)--(\x,-.10);
  \draw[ochre,line width=2.4pt] (\x-.09,-.16)--(\x+.09,-.16);}
 \node at (3.13,-.55) {$q-1$ supports of length $2\tau h$};
 \node at (3.13,-1.05) {(b) Match the moments};
\end{scope}
\end{tikzpicture}
\caption{One step of the mean-error proof, shown for $m=3$.
(a) Interpolation separates $C$ from outsiders without dividing
by the gap inside $C$. (b) The new tests are narrow even when their
centers, $\beta'+\lambda_j H$, are far apart. Bars mark their supports.}\label{fig:group}
\end{figure}
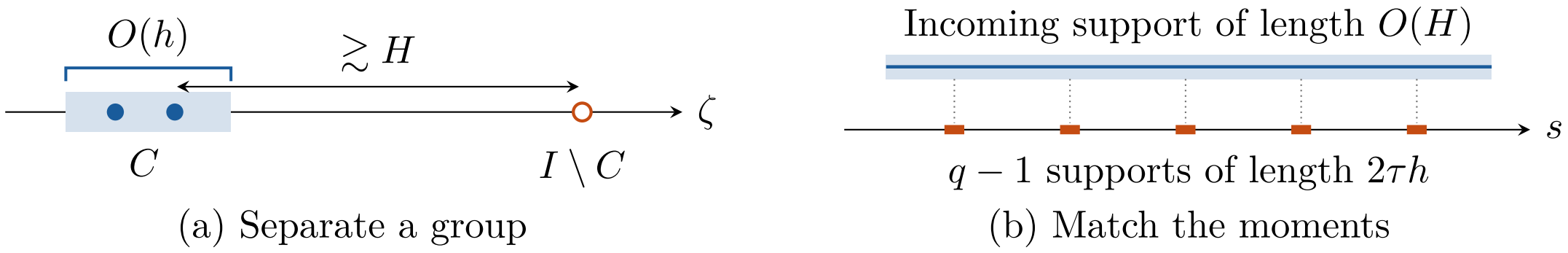

\begstep{Separate directions before reducing the scale}
Let $\delta_{ij}$ be the larger of the operator distances between
the two pairs of line projectors. With $r=\max(2,m)$ and $q=2r$,
the nonzero projections on the patch give
\[
 \norm{f_i-f_j}_{C^q}\lesssim\delta_{ij},\qquad
 \big||\mu_i|-|\mu_j|\big|\le C_0\delta_{ij},\quad C_0\ge1.
\]
At the root $I$ take incoming scale $H=1$. For a nonempty group
$C$ put $\delta=\operatorname{diam} C$, $\kappa=\max_C|\mu_i|$.
If $\delta\le\kappa/(2C_0)$, stop with $h=\min(H,\kappa)$.
Otherwise set $h=\delta$ and split along the connected components
of edges shorter than $\delta/(2m)$. Children have diameter at most
$h/2$, are separated by at least $h/(2m)$ and inherit scale $h$.
Hence $0<h\le H\le1$, $\delta+\kappa\lesssim h$ and every outsider
in $I$ is at distance $\gtrsim H$ from $C$. At a leaf,
$h\le2|\mu_i|$ for every member. There are at most $m$ levels.
Coincident directions stay together. \Cref{fig:group} illustrates
why the two scales $H$ and $h$ play different roles.

\begstep{Extract a group}
Fix $c\in C$, use $s=t+f_c(u)$, and set
$P(D)=\prod_{k=0}^{r-1}(D-k)^2$. The first estimate
(\mbox{\hyperref[lem:extractgroup]{Lemma~\ref*{lem:extractgroup}}}) is
\begin{equation}\label{eq:meangroup}
              P(\partial_s)G_C=\mathcal D_C(F-T).
\end{equation}
The operator has order at most $q$. Each term of its formal adjoint
in $ds\,du$ has a factor $H^{-j}$, $0\le j\le m-1$.
After removing it, a bounded coefficient permits at most
$q-j-1$ radial derivatives. A term with $q-j$ radial derivatives
has coefficient $O(h)$.

Here is why separation from outsiders suffices. Bounded vectors
$v',w'$ can be chosen so that
\[
 \zeta_i=\frac{a_i^Tv'}{a_i^T(v_0+\xi)}
              +\frac{c_i^Tw'}{c_i^T y},
 \qquad |\zeta_i-\zeta_l|\asymp\delta_{il}.
\]
At the center the pairs of normalized forms have distances
comparable to $\delta_{il}$. Apply the same compactness argument
to their normalized nonzero differences, then shrink the patch.
Write $z_i=(\zeta_i-\zeta_c)/H$. On these nodes interpolate the
indicator of $C$ by a polynomial of degree at most $m-1$.
Indeed for $A(z)=\prod_{i\in C}(z-z_i)$ and
$D(z)=\prod_{i\in I\setminus C}(1-z/z_i)$, multiplication by
$D$ modulo $A$ has determinant $\prod_{i\in C}D(z_i)$ bounded
away from zero. The inside nodes are bounded and all outside
nodes are separated from them. Multiplying $D$ by its inverse
modulo $A$ gives the interpolant with bounded smooth coefficients
even when inside nodes coincide.

To implement the interpolant, differentiate $r$ times on each
input before contracting any slots. For a scalar profile at
$z=(a_i^T x)(c_i^T y)$, one leg contributes the falling
factorial of $z\partial_z$, times one ratio per slot. These
ratios are $a_i^T U/(a_i^T x)$ on the first leg and
$c_i^T V/(c_i^T y)$ on the second. The two factorials multiply
to $P(\partial_s)$ since $z\partial_z=\partial_s$ on profiles
(\mbox{\hyperref[eq:falling]{Equation~\ref*{eq:falling}}}). Contract one slot on each side with
$M$ and multiply by $\exp(t)$ to obtain $\mu_i/g_i$. The ratios
for
\[
 U=\exp(t)v'-x\frac{a_c^Tv'}{a_c^T(v_0+\xi)},\qquad
 V=w'-y\frac{c_c^Tw'}{c_c^T y}
\]
sum to $\zeta_i-\zeta_c$. Both slots are tangent to $s$ since
$a_c^TU=c_c^TV=0$. Expand $z_i^j$ as a product of $j$ such
sums divided by $H^j$, filling unused slots with $x$ or $y$.
There are enough slots since $j\le m-1$. Interpolation selects
$C$ without dividing by any gap inside it, and the tangent slots
remove at least $j$ radial derivatives.

To see the derivative count also for variable coefficients, expand
the contracted Cartesian derivatives in fixed orthonormal frames
starting with $a_c,c_c$. Each noncentral direction annihilates
$s=\log|(a_c^Tx)(c_c^Ty)/g_c(u_0)|$ throughout the patch. Products
of these tangential derivatives cannot differentiate in $s$.
The contraction with $M$ either removes one more or contributes
$\mu_c=O(h)$. The derivatives annihilate $T$ and the offset.
This explains both bounds in \eqref{eq:meangroup}.

\begstep{Change scale once per group}
An incoming test $\omega$ has zero integral in $s$ for each $u$,
support $|s-\beta'|\lesssim H$ and angular derivatives through
order $q$ bounded by $O(H^{-2})$. Its center $\beta'$ is $\beta$
plus a fixed shift. The test of \eqref{eq:meanfirst} has these
properties. For small fixed distinct $\lambda_j$ and small
$\tau>0$, \mbox{\hyperref[lem:testmove]{Lemma~\ref*{lem:testmove}}} replaces it by
\begin{equation}\label{eq:meanmove}
 \omega'=\sum_{j=1}^{q-1} d_j(u)
       \psi_{\tau h}'(s-\beta'-\lambda_j H),\qquad
 \psi_l(v)=l^{-1}\psi(v/l),
\end{equation}
where $\psi$ is a smooth probability bump on $(-1,1)$. The $d_j$
have bounded derivatives through order $q$. The change costs
$\mathbb E_\beta|\langle G_C,\omega-\omega'\rangle|\lesssim e$,
uniformly even as $h/H\to0$.

To see the mechanism, match the moments against
$\ker P(\partial_s)$ at each $u$. The constant moment is zero.
In $(s-\beta')/H$ the derivatives of the other kernel functions
span a space with roots $0$ once and $kH$ twice for
$1\le k<r$. Use the basis normalized by initial derivatives at
zero. It extends continuously to $H=0$. A nonzero solution has
at most $q-2$ distinct zeros, by dividing out an exponential
and applying Rolle's theorem inductively. Evaluation at the
$q-1$ points $\lambda_j$ is therefore uniformly invertible by
compactness, as is averaging within $\tau h/H$ of these points.
The corresponding primitives in $s$ are $O(H)$ on the incoming
support. Pairing them with $\omega$ costs $O(H\cdot H^{-2}\cdot H)$,
giving bounded coefficients in \eqref{eq:meanmove}.

Solve $P(-\partial_s)\Psi=\omega-\omega'$ one factor at a
time. For a root $a$, replace the current function $U$ by
$\int_{-\infty}^s\exp(-a(s-v))U(v,u)\,dv$.
The moment against $\exp(as)$ makes this primitive compactly
supported, and its exponential transform is the old transform
divided by $a-z$ at parameter $z$. Each step therefore removes
one required zero, including multiplicity. The first root is zero.
Its primitive has bounded radial $L^1$ norm because the outgoing
tests are derivatives of scaled bumps. The next integration gives
a bounded function, and every further integration costs $O(H)$.
Let $J$ cover both supports at length $O(H)$,
and $J'$ be the union of the narrow intervals of length $O(h)$.
The derivative estimate in \mbox{\hyperref[eq:testsize]{Equation~\ref*{eq:testsize}}}, valid also with
angular derivatives up to total order $q$, gives
\[
 |\partial_s^l\Psi|\lesssim
 \begin{cases}
 H^{q-2-l}\1_J & l\le q-2,\\
 H^{-1}\1_J+h^{-1}\1_{J'} & l=q-1,\\
 H^{-2}\1_J+h^{-2}\1_{J'} & l=q .
 \end{cases}
\]
Thus $|\mathcal D_C^*\Psi|\lesssim H^{-1}\1_J+h^{-1}\1_{J'}$.
At $j=0$ the extra derivative carries $h$. At $j=1$ it costs
$h/H$ times the middle line. For $j\ge2$ the two costs are
$H^{-j}H^{j-1}$ and $H^{-j}hH^{j-2}$, both at most $H^{-1}$.
Every interval translates at unit speed with $\beta$, so this
bound has pointwise mean $O(1)$. Pair \eqref{eq:meangroup} with
$\Psi$ and apply Fubini to $|F-T|$ to obtain the claimed $O(e)$.

\begstep{Avoid the jumps at the leaves}
Pass each outgoing bump to each child. The coordinate change
$f_{c'}-f_c=O(h)$ in $C^q$ preserves the incoming bounds at the
new scale. There are boundedly many tests. Small fixed shifts and
supports keep them in the patch. Changes cost $O(e)$ in mean
independently of the ratios of successive scales.

At a leaf each threshold graph varies by $O(\eta h)$ across a patch
of radius $\eta$, since $f_i(u_0)=f_c(u_0)=0$. Intersecting a
terminal bump excludes shifts of length $O((\eta+\tau)h)$. By
$h\le2|\mu_i|$ and the constraint in \eqref{eq:meandual}, the total excluded length
is at most
\[
            C(\eta+\tau)\sum_i N_i|\mu_i|\le C(\eta+\tau).
\]
Here $C$ uses only the number of bumps and the direction bounds.
Fix $\eta,\tau$ small enough to leave half the shifts. There every
terminal profile is radially constant on each bump, so all terminal
pairings vanish. Restriction costs at most a factor two in mean.
Thus \eqref{eq:meanfirst} gives \eqref{eq:meandual}, directly if
$I=\varnothing$. Substituting \eqref{eq:recover} in \eqref{eq:q}
gives $Q\lesssim\IntE$ after taking infima. This proves
\eqref{eq:models}, hence \cref{thm:transfer} by \eqref{eq:opt}
and the box law.\nobreak\hfill$\square$
\subsection{How the constants depend on dimension and width}\label{sec:transfercost}

The comparison with $Q_Z$ is uniform in the target.
\hypertarget{constants}{}
\begin{proposition}[Finite transfer bounds]\label{prop:constants}%
\addcontentsline{toc}{subsubsection}{Proposition~\theproposition. Finite transfer bounds}%
For a real bilinear map on $\R^d\times\R^k$ take any $m\ge1$,
any normalized $Z$ and positive integer widths. Write
$\Gamma=\sqrt{(d+2)(k+2)}$, $q=2\max(2,m)$ and
$C_{\rm int}(m)=(4096(m+1))^{256q^2}$. With $E_{{\rm int},\infty}^Z$
the optimal uniform error for arbitrary intervals,
\begin{equation}\label{eq:constantmain}
 \frac{Q_Z}{\Gamma}\le
 \min\left\{2\sqrt{m+1}\, E_{{\rm int},\infty}^Z,\quad
             C_{\rm int}(m)\IntE^Z,\quad A_m(\alpha)\ProbE^Z\right\}.
\end{equation}
Here $A_m(\alpha)$ has degree $2m+2$ in $\alpha^{-1}$
(\mbox{\hyperref[eq:successbudget]{Equation~\ref*{eq:successbudget}}}). No factor depends on output dimension.
\end{proposition}
\begin{proof}
At uniform error $e$, crossing a nonzero threshold away from other
groups bounds each combined jump of proportional products by $2e$.
Subtract one-sided limits at zero, project onto bilinear maps
($L^2$ operator norm $\Gamma$) and split by interval count.
The residual and columns are bounded by $2\Gamma e$ and
$2\Gamma N_i e$ (\mbox{\hyperref[eq:uniformbudget]{Equation~\ref*{eq:uniformbudget}}}).

In the mean bound, projecting each input to at most $m$ dimensions
and rescaling costs $\Gamma$. Newton and contour interpolation
control coincident nodes (\mbox{\hyperref[sec:meanbudget]{Section~\ref*{sec:meanbudget}}}). For midpoint
success, use $128/\alpha^2$ differences per rank-one test of norm
$\le1/\Gamma$, integrality of the defect Gram determinant and a
small-ball estimate off the measured spans (\mbox{\hyperref[sec:midfraction]{Section~\ref*{sec:midfraction}}}).
\end{proof}
\paperpart{II}{Finite precision}
\section{Which allocations work at finite precision?}\label{sec:spectral}

The region discards additive bits. The uniform mean bound can
also be too large to guide a choice, since $\log_2 C_{\rm int}(7)=752640$.
We give finite tests using the approximation errors of the target.

Sort
$b_1\ge\cdots\ge b_m$ and write $\Delta_j$ for the infimum distance
of $T$ to sums of $j$ simple terms, with $\Delta_0=\norm T_F$.
Consider the first $j$ terms of a candidate formula. Discarding the
rest is generally outside the error box. We can nevertheless test the
average effect of these truncations using admissible perturbations.

\hypertarget{prefix}{}
\begin{proposition}[Precision and nested approximations]\label{prop:prefix}%
\addcontentsline{toc}{subsection}{Proposition~\theproposition. Precision and nested approximations}%
With $u_i=2^{-b_i}$, $u_0=0$ and $u_{m+1}=1$,
\begin{equation}\label{eq:prefix}
 \boxed{\displaystyle
 \Rob^2\ \ge\ \sum_{j=0}^m (u_{j+1}^2-u_j^2)\Delta_j^2 .}
\end{equation}
Equality holds if one ordered list realizes every best prefix.
For strictly increasing radii in $(0,1)$ this condition is also necessary.
In particular, for the scalar bilinear form $x^TAy$ with decreasing
singular values $\sigma_i$ padded by zeros,
\begin{equation}\label{eq:svd}
 \Rob^2=\sum_{i=1}^m4^{-b_i}\sigma_i^2+\sum_{i>m}\sigma_i^2 .
\end{equation}
\end{proposition}

\begin{proof}
Sample $\delta_m\in\{\pm u_m\}$ with mean $-u_m^2$. Proceed backwards,
sampling $\delta_i\in\{\pm u_i\}$ conditionally on $\delta_{i+1}$
with mean $(u_i/u_{i+1})^2\delta_{i+1}$. This is feasible since the
absolute mean is at most $u_i$. The box permits every realization.
For $i\le j$ the tower property gives
$\mathbb E\delta_i=-u_i^2$ and $\mathbb E\delta_i\delta_j=u_i^2$.
Thus $1+\delta_i$ has mean $1-u_i^2$ and
\[
 \mathbb E(1+\delta_i)(1+\delta_j)=1-u_{\max(i,j)}^2.
\]
These are precisely the first and second moments of
$\1_{\{i\le J\}}$ for $\Pr(J=j)=u_{j+1}^2-u_j^2$. A squared residual
uses only those moments. Its expectation is therefore the weighted
sum of squared prefix residuals, which proves \eqref{eq:prefix}.

At nested best prefixes, varying each preceding coefficient shows
the residual is orthogonal to the preceding terms. Subtract successive
conditions to get orthogonal increments. Pythagoras gives equality.
Conversely a box minimizer exists by boundedness of each term at
positive radii. Positive weights in \eqref{eq:prefix} force every
prefix to minimize. Singular value decomposition (SVD) realizes
all prefixes for matrices \cite{ey,mirsky}, giving \eqref{eq:svd}.
\end{proof}

Ordered truncation appears in nested dropout \cite[(11)]{nested}
and in joint low-rank approximation \cite[(6) and Theorem~3.3]{ryu}.
The endpoint law realizes the same quadratic objective inside the
relative perturbation box. The resulting minimax value covers all
refactorizations, including biased and redundant ones. The argument
also supplies a lower bound from any matrix unfolding. Attainment
requires that the unfolded terms remain admissible when folded back.

\par\ifdim\pagegoal<\dimexpr\pagetotal+7\baselineskip\relax\newpage\fi
\hypertarget{seven}{}
\subsection{Matrix multiplication at a prescribed tolerance}\label{sec:sevenmain}

\begin{proposition}[The one-bit cost of Strassen multiplication]\label{prop:seven}%
\addcontentsline{toc}{subsubsection}{Proposition~\theproposition. The one-bit cost of Strassen multiplication}%
For real $2\times2$ matrix multiplication take relative Frobenius
coefficient tolerance $2^{-L}$ with integer $L\ge1$. Under independent
box perturbations at the products and exact linear operations, the
minimum common integer widths for seven and eight sites are $L+1$
and $L$, respectively. At common radius $u$, the optimal seven-site
relative error is asymptotic to $2u$ as $u\downarrow0$.
\end{proposition}
\begin{proof}
For the product of real $a\times c$ and $c\times d$ matrices, set
$h=acd$, the classical product count. For any number of sites,
\begin{equation}\label{eq:matmult}
 \frac{\Rob(\bits)^2}{\norm T_F^2}
      \ \ge\ \frac{h}{h+\sum_i(4^{b_i}-1)} .
\end{equation}
Take independent $\delta_i=\pm u_i$ of mean $-u_i^2$.
For $X_i=(1-u_i^2)S_i$ the expected squared error is
$\norm{T-\sum_i X_i}_F^2+\sum_i\norm{X_i}_F^2/(4^{b_i}-1)$,
omitting zero-bit sites. Since $\norm{AB}_F\le\norm A_F\norm B_F$,
$|\langle T,X_i\rangle_F|\le\norm{X_i}_F$. Pair $T$ with the residual
and terms. Weighted Cauchy--Schwarz gives \eqref{eq:matmult} as
$\norm T_F^2=h$.

At $h$ sites the classical formula attains common width $L$. With
fewer sites, \eqref{eq:matmult} forces at least one width above $L$,
even with nominal bias. For $2\times2$ matrices a basis change
in Strassen's formula \cite{strassen} attains relative error
$2u$ at seven sites. The construction and the limiting lower
bound over all competing approximations are in \mbox{\hyperref[sec:seven]{Section~\ref*{sec:seven}}}.
\end{proof}
At uniform widths the minimum total bit counts $7(L+1)$ and
$8L$ coincide at $L=7$. The seven-product formula saves bits
precisely when $L>7$.

\par\ifdim\pagegoal<\dimexpr\pagetotal+7\baselineskip\relax\newpage\fi
\hypertarget{spectral}{}
\subsection{A finite transfer estimate for scalar outputs}

Let $E_{\rm joint}$ denote optimal mean Euclidean error for the
interval codes of \cref{sec:finite} with an arbitrary joint decoder.
For a real bilinear map, conditioning on $j$ measured directions
reduces the number of intervals that can convey new information.
Write $N_i=2^{b_i}$ and $K_j=1+\sum_{i>j}(N_i-1)$.

\begin{proposition}[Scalar transfer at arbitrary widths]\label{prop:scalar}%
\addcontentsline{toc}{subsubsection}{Proposition~\theproposition. Scalar transfer at arbitrary widths}%
For $T(x,y)=x^TAy$ on the two real balls and $m\ge\rankt(A)$,
\begin{equation}\label{eq:scalartransfer}
 \frac{2}{\pi m}\Rob
 \ \le\ \Gamma E_{\rm joint}
 \ \le\ \Gamma\IntE
 \ \le\ \pi\sqrt8\,\Rob,\qquad
 \Gamma=\sqrt{(d+2)(k+2)} .
\end{equation}
No $o(m)$ factor can replace $m$ in the lower bound.
\end{proposition}

\begin{proof}
Let $P$ project off the span of the first $j$ directions in $x$.
For fixed $y$ slice the $x$-ball along the vector $PAy$.
The first $j$ codes are constant on a chord. The remaining codes
cut it into at most $K_j$ intervals. On a piece of length $l$
a line of slope $\lambda$ has integrated absolute error at least
$|\lambda|l^2/4$ against any constant. Summing and using
Cauchy--Schwarz gives conditional mean error at least the conditional
mean of $|x^TPAy|$ divided by $K_j$. Consequently
\[
 \mathbb E|F(x,y)-T(x,y)|\ge
 \frac{2\norm{PA}_F}{\pi\Gamma K_j}
 \ge\frac{2\Delta_j}{\pi\Gamma K_j}
\]
by \mbox{\hyperref[eq:ballmeans]{Equation~\ref*{eq:ballmeans}}} and the best rank-$j$ approximation bound.
The last quantity is independent of the directions, so it also
bounds $E_{\rm joint}$ below. Since $\Delta_m=0$ and \eqref{eq:prefix}
is exact,
\[
 \sum_{j<m}(u_{j+1}^2-u_j^2)K_j^2
 \le\sum_{i,l}N_i N_l\min(u_i^2,u_l^2)\le m^2
\]
gives the lower bound. Repeated scalar products with interleaved
thresholds attain the order (\cref{sec:widthlaw}).

For the upper bound use the SVD. For each normalized product
$z=\Gamma(a^Tx)(c^Ty)$ divide $\arctan(|z|/\sqrt3)$ into
$N_i/2$ equal cells on $[0,\pi/2)$, return the left endpoint in
the original magnitude and restore the sign. The absolute error
is at most $\pi(3+z^2)/(\sqrt3 N_i)$. Since
$\mathbb E z^2=1$ and $\mathbb E z^4\le9$, its mean square is
at most $8\pi^2/N_i^2$. Different errors are orthogonal by reflection
in the left singular directions. Summation with weights
$\sigma_i/\Gamma$ proves the result.
\end{proof}

The chord lower bound holds also for vector outputs with the
singular tails of either input unfolding (\mbox{\hyperref[sec:chords]{Section~\ref*{sec:chords}}}).
For equal bits and large $m$ it gives the correct order even for
joint decoding. 
\begstep{When measurements are prescribed}\hypertarget{anglebound}{}
At arbitrary $Z$ and for vector outputs, the same scalar grids
with $W_*$ give $\Gamma\IntE^Z\le\sqrt{1+8\pi^2m}\,Q_Z$ by the
triangle inequality followed by Cauchy--Schwarz. For a useful
reverse bound, suppose $T$ is represented exactly on $Z$ and the
first directions $a_i$ are independent. Write
$d_i=\operatorname{dist}(a_i,\spn\{a_l:l\ne i\})$. Then
\begin{equation}\label{eq:angularmain}
 Q_Z\le \frac{\pi\Gamma}{2}\left(\sum_i d_i^{-2}\right)^{1/2}\IntE^Z.
\end{equation}
Indeed, if the exact output columns are $w_i$, revealing all sites
except $i$ in the chord argument gives
$d_i\norm{w_i}_2\le\pi\Gamma N_i\IntE^Z/2$. Use these columns
in the quadratic criterion. For arbitrary targets and repeated
measurements see \mbox{\hyperref[eq:angles]{Equation~\ref*{eq:angles}}}. The general converse in
\cref{prop:constants} remains uniform when the angles collapse.
\section{The full allocation law for two taps}\label{sec:taps}

Let $T_n((a,b),x)=(aI+bJ)x$ for the lower shift of size $n\ge2$.
The rank and border rank belong to the classical theory of
matrix pencils \cite[Section~3]{bpen}. Splitting the roots gives
a small residual. To bound the necessary precision we estimate
every spectral projection, including when extra terms are available. Sort rates and bits in decreasing order and set
$b_{(n+1)}=r_{(n+1)}=0$ at $m=n$.
\begin{proposition}[Two taps at every budget]\label{prop:taps}%
\addcontentsline{toc}{subsection}{Proposition~\theproposition. Two taps at every budget}%
We have $\rankb(T_n)=n$ and $\rankt(T_n)=n+1$. For every fixed
$m\ge n$,
\begin{equation}\label{eq:taps}
   g(\bits)=\frac{b_{(n)}+\rho b_{(n+1)}}{1+\rho},
     \qquad
   \rho=\begin{cases}
        (n-1)/2&\text{over }\R,\\
        (n-1)/n&\text{over }\C .
   \end{cases}
\end{equation}
Thus $\rates$ is feasible exactly when
$r_{(n)}+\rho r_{(n+1)}\ge1+\rho$.
\end{proposition}
\begin{figure}[!htb]
\centering
\hypertarget{region}{}
\begin{minipage}[b]{.49\linewidth}
\centering
\begin{tikzpicture}[x=4.15cm,y=.87cm,>=stealth,font=\small]
  \path[use as bounding box] (-.25,-.70) rectangle (1.45,5.85);
  \fill[inkblue!14] (0,4.5)--(1,1)--(1.2,1)--(1.2,5)--(0,5)--cycle;
  \draw[->] (0,0)--(1.28,0) node[right] {$s$};
  \draw[->] (0,0)--(0,5.30) node[above] {$q$};
  \node[below left] at (0,0) {$0$};
  \draw (1,0)--++(0,-2pt) node[below] {$1$};
  \draw (0,1)--++(-2pt,0) node[left] {$1$};
  \draw (0,1.875)--++(-2pt,0) node[left] {$15/8$};
  \draw (0,4.5)--++(-2pt,0) node[left] {$9/2$};
  \draw[dotted] (1,0)--(1,1)--(0,1);
  \draw[dotted] (0,2.75)--(.5,2.75)--(.5,0);
  \draw (0,2.75)--++(-2pt,0) node[left] {$11/4$};
  \draw (.5,0)--++(0,-2pt) node[below] {$1/2$};
  \draw[inkblue,very thick] (0,4.5)--(1,1)--(1.2,1);
  \fill[inkblue] (.5,2.75) circle (1.45pt);
  \draw[ochre,very thick,dash pattern=on 4pt off 2.2pt] (0,1.875)--(1,1);
  \node[above right] at (.42,3.03) {$\R$};
  \node[below left] at (.29,1.62125) {$\C$};
\end{tikzpicture}\par
\smallskip
{\small (a)\enspace $n=8,\quad \rates=(q,\ldots,q,s)$}
\end{minipage}%
\hfill
\begin{minipage}[b]{.49\linewidth}
\centering
\begin{tikzpicture}[x=2.175cm,y=2.175cm,>=stealth,font=\small]
  \path[use as bounding box] (-.48,-.28) rectangle (2.46,2.34);
  \fill[inkblue!14] (0,1.5)--(1,1)--(1.5,0)--(2,0)--(2,2)--(0,2)--cycle;
  \draw[->] (0,0)--(2.14,0) node[right] {$x$};
  \draw[->] (0,0)--(0,2.12) node[above] {$y$};
  \node[below left] at (0,0) {$0$};
  \foreach \v/\t in {1/1,1.5/{3/2}} {
    \draw (\v,0)--++(0,-2pt) node[below] {$\t$};
    \draw (0,\v)--++(-2pt,0) node[left] {$\t$};
  }
  \draw[dotted] (1,0)--(1,1)--(0,1);
  \draw[inkblue,very thick] (0,1.5)--(1,1)--(1.5,0);
  \draw[ochre,dash pattern=on 3.3pt off 2.2pt] (0,1.5)--(1.5,0);
  \fill (0,1.5) circle (1.6pt) node[above right] {$A$};
  \fill (1.5,0) circle (1.6pt) node[above right] {$B$};
  \draw[ochre,fill=white,thick,text=black] (.75,.75) circle (2pt) node[below left] {$M$};
\end{tikzpicture}\par
\smallskip
{\small (b)\enspace $n=2,\quad \rates=(x,3/2,y)$}
\end{minipage}
\caption{Two sections of the precision region for the two-tap filter.
The shaded region is feasible over $\R$. (a) The first eight products
share rate $q$. The boundary is \mbox{$q=\max(1,(9-7s)/2)$} over
$\R$ and \mbox{$q=\max(1,(15-7s)/8)$} over $\C$ (dashed until the
curves meet). (b) Fixing the middle rate at $3/2$ gives the boundary
\mbox{$2\max(x,y)+\min(x,y)=3$}. The feasible points $A$ and $B$
have an infeasible midpoint $M$.}\label{fig:region}
\end{figure}
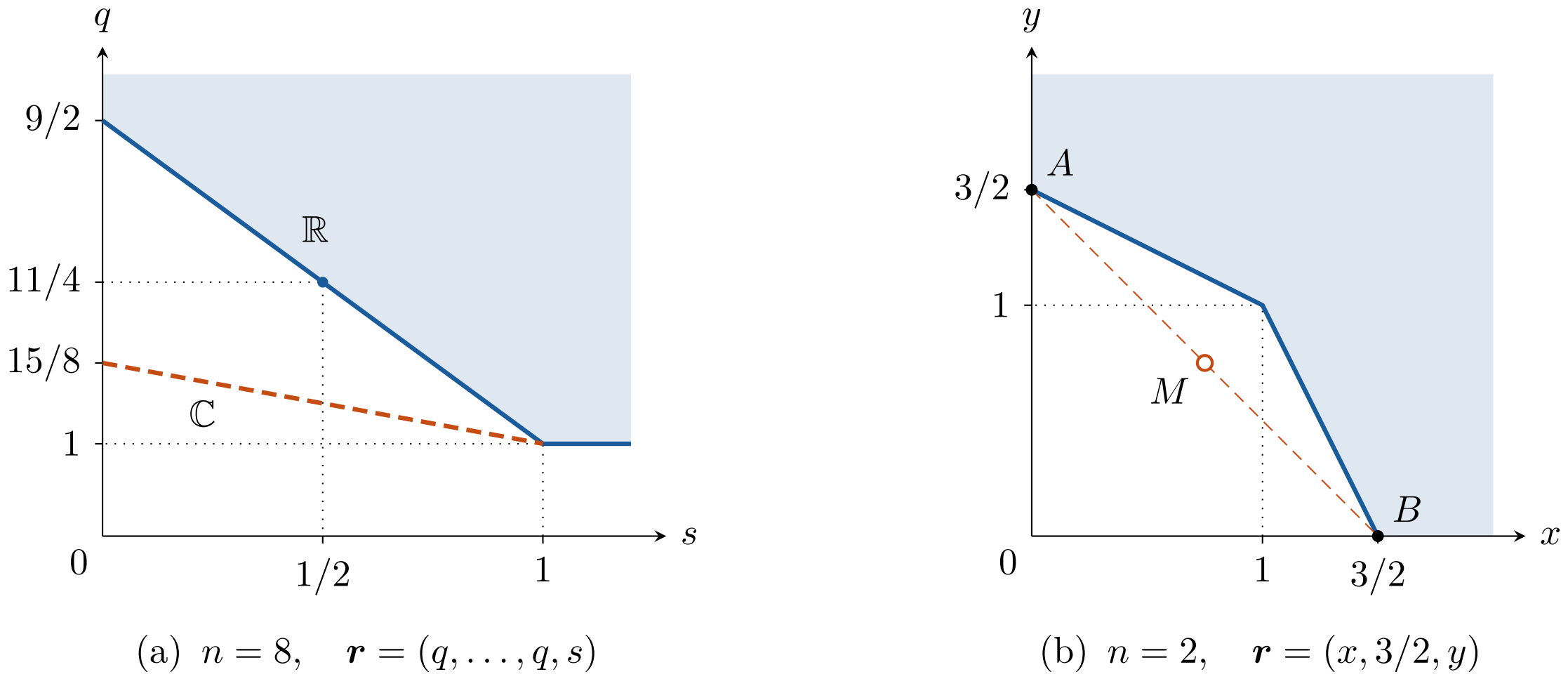

\begin{proof}
The slice $I$ forces at least $n$ terms even in the limit.
Suppose $n$ terms give $A=I+O(h)$ and $B=J+O(h)$ at small $h>0$.
Absorb the $A$-weights into $U$ to write
\[
      A=UV^T,\qquad B=U\diag(\lambda_i)V^T,\qquad
      D=BA^{-1}=J+O(h),
\]
where $A$ forces $U,V$ invertible. The vectors
$e_1,De_1,\ldots,D^{n-1}e_1$ remain a basis. Thus $D$ is cyclic
and diagonalizable with distinct eigenvalues. Exactness would require
the nondiagonalizable $J$ to be diagonalizable.
Over $\C$, $\norm{D^n}_F=O(h)$ gives $|\lambda_i|=O(h^{1/n})$.
Over $\R$, all the $\lambda_i$ are real and
$\sum_i\lambda_i^2=\tr(D^2)=O(h)$, giving $O(\sqrt h)$.
The $i$th term in $A$ is $P_i A$, where
\begin{equation}\label{eq:projector}
        P_i=\frac{\prod_{j\ne i}(D-\lambda_j I)}
                   {\prod_{j\ne i}(\lambda_i-\lambda_j)} .
\end{equation}
Every numerator tends to $J^{n-1}\ne0$. The denominator is
$O(h^\rho)$. Hence \emph{each} term has norm at least a constant
times $h^{-\rho}$.

For a complex Jordan block, Banks et al.\
\cite[preprint, Proposition~4.1 and proof, pp.~10--11]{banks}
bound eigenbasis conditioning. Their proof bounds the pairing of
unit left and right eigenvectors for each eigenvalue by
$O(h^{(n-1)/n})$. Its reciprocal is the simple projector norm.
A split real spectrum gives the exponent $(n-1)/2$. In both fields
we still need to price the extra products.
Set $s=\min(1,r_{(n+1)})$. If $s=1$ the required inequality
holds by sorting. Otherwise discard all sites beyond the first $n$.
By \eqref{eq:termbound} their total norm is
$O(h)$ with $h=\eps^{1-s}$. Applying the projector bound to the
retained formula gives $r_{(n)}\ge1+\rho(1-s)$.

For the converse replace $J$ by multiplication by $z$ modulo
a monic polynomial of degree $n$. Over $\R$ take distinct roots
symmetric about zero, scaled by $\sqrt h$. Over $\C$ take the roots
of $z^n-h$. Only the last column changes, by $O(h)$. The distinct
roots have spacings comparable to $\sqrt h$ or $h^{1/n}$,
respectively, so \eqref{eq:projector} gives an $n$-term formula
with norms $O(h^{-\rho})$. Taking $h\downarrow0$ proves the
border rank assertion. The product of $b$ and the last entry of $x$ corrects
the last column exactly and proves the rank assertion.

At $m=n$ use $h=\eps$ and omit the correction. Otherwise take
$h=\eps^{1-s}$, including $h=1$ when $s=1$. The correcting
term has norm $O(h)$ and the others have norms $O(h^{-\rho})$.
These are precisely the allowances in \eqref{eq:termbound}.
Radial recovery gives \eqref{eq:taps}.
\end{proof}

At width $n$ the minimum rate sum is $n(1+\rho)$, or $n(n+1)/2$
over $\R$ and $2n-1$ over $\C$. For larger widths minimize
$n(1+\rho(1-s))+s$ on $[0,1]$ to get $n+1$.

\hypertarget{taplaw}{}At $n=8$ over $\R$, an extra product at rate
$1/2$ cuts each required rate from $9/2$ to $11/4$
(\cref{fig:region}a). At absolute Frobenius
tolerance $2^{-53}$, every eight-product formula requires at least
$1878$ bits in total. A nine-product interpolation uses $528$ bits.
The lower bound uses the determinant of a moment matrix and the
upper bound checks all $512$ endpoint signs (\mbox{\hyperref[sec:tapbounds]{Section~\ref*{sec:tapbounds}}}).

\par\ifdim\pagegoal<\dimexpr\pagetotal+11\baselineskip\relax\newpage\fi
\subsection{The leading constant for two products}\label{sec:two}

At $n=2$, the two-tap map is multiplication of dual numbers. The
centered formula and the common-bit exponent $2/3$ already appear in
Bini, Lotti and Romani \cite[(2.4) and pp.~695--696]{blr}.
A finite lower bound for all two-term competitors also determines
the leading constants when the bits differ.

\par\ifdim\pagegoal<\dimexpr\pagetotal+8\baselineskip\relax\newpage\fi
\begin{proposition}[Two-product cost]\label{prop:dual}%
\addcontentsline{toc}{subsubsection}{Proposition~\theproposition. Two-product cost}%
For $T_2$ over $\R$ and $m=2$, put
$v_R=(u_1+u_2)/2$ and $v_Q=\sqrt{u_1^2+u_2^2}/2$. As both radii
tend to zero, uniformly in their ratio,
\begin{equation}\label{eq:dualasymp}
 \frac{\Rob}{\norm{T_2}_F}\sim (v_R^2/2)^{1/3},\qquad
 \frac{Q}{\norm{T_2}_F}\sim(v_Q^2/2)^{1/3}.
\end{equation}
The minimum total integer box prices at $5\%$ and $2\%$ relative
Frobenius error are $12$ and $16$ bits, respectively.
\end{proposition}
\begin{proof}
For nominal slices $A,B$ within Frobenius error $e<1/2$ of $I,J$,
write the two terms as $(A_i,\lambda_i A_i)$.
For every $w$, $\norm{B-wA}_F\ge1-e$ by comparison with $J-wI$.
At an eigenvalue $\lambda_i$ the matrix $B-\lambda_i A$ is singular.
The smaller singular value of $J-\lambda_i I$ gives
\[
 \frac{\sqrt{1+4|\lambda_i|^2}-1}{2}
       \le e\sqrt{1+|\lambda_i|^2},\qquad
 |\lambda_i|^2\le H(e)=\frac{e(1+e)}{1-e/2-e^2}.
\]
Thus $\norm{A_i}_F\ge(1-e)/(2\sqrt{H(e)})$ by writing $A_1$ as
$(B-\lambda_2 A)/(\lambda_1-\lambda_2)$ and likewise for $A_2$.
Taking $w=(u_1\lambda_2+u_2\lambda_1)/(u_1+u_2)$ gives
$\norm{u_1 A_1-u_2 A_2}_F\ge v_R(1-e)/\sqrt{H(e)}$.
Average the squared errors at $\pm(u_1,-u_2)$, or use the
mask identity. For $v=v_R$ or $v_Q$ the squared risk is at least
\[
 e^2+v^2(1-e)^2/H(e)\ \ge\ e^2+v^2/e-7v^2/2 .
\]
Minimizing gives $3h^2-O(h^3)$ at $h=(v^2/2)^{1/3}$.
The centered formula replaces $J$ by $J+h\ve_1\ve_2^T$ and uses
its two projectors. Its squared risk is at most $3h^2+O(h^3)$.
Since $\norm{T_2}_F^2=3$ this gives \eqref{eq:dualasymp}.

At finite bit counts a tangent to the unrelaxed lower bound excludes
every split of $11$ or $15$ bits, respectively. The relative errors
exceed $6.029\%$ and $2.503\%$. Equal widths of six and eight give
upper bounds of $4.973\%$ and $1.970\%$ (\mbox{\hyperref[sec:finitedual]{Section~\ref*{sec:finitedual}}},
\mbox{\hyperref[tab:dualbounds]{Table~\ref*{tab:dualbounds}}}).
\end{proof}
\section{Certifying a bit budget}\label{sec:decide}

\hypertarget{observed}{}
\subsection{Reallocating bits across a single cut}

For \eqref{eq:svd} the next bit at site $i$ saves
$3\sigma_i^2 4^{-b_i}/4$ in squared error. Each site's successive
gains decrease. Selecting a largest remaining gain at each step
therefore solves the unit-price problem at every budget
\cite{greedy}. For independent masks, the value changes because
redundancy can reduce variance. In singular coordinates the optimal
$Q^2$ is
\begin{equation}\label{eq:maskprice}
 \sum_{i>m}\sigma_i^2+
 \max_{0\le l_1\le\cdots\le l_m}
 \sum_{i=1}^m\big[\sigma_i^2-(\sigma_i-l_i)_+^2-4^{b_i}l_i^2\big].
\end{equation}
Here $z_+=\max(z,0)$. The common-probability case uses singular
thresholding and factor equalization \cite[Theorem~3.6]{mia}.
At unequal odds, merging adjacent violations of the order gives
the optimizer. A rotation of singular factors realizes its value
(\mbox{\hyperref[prop:pool]{Proposition~\ref*{prop:pool}}}). Both formulas allow arbitrary matrix
refactorization. Mixed-precision storage of singular vectors
\cite[Theorem~2.1]{mbl} and perturbation bounds for a computed
tensor train \cite[Theorem~6.1]{ttcomp} place errors elsewhere.

We applied the box rule to the $224\times448$ coefficient
unfoldings of five two-core tensor trains trained on Fashion-MNIST
\cite{fmn}. Each has rank eight. One multiplier acts on each
of the eight cut labels. For a retrospective target of $1\%$
relative coefficient error, all five require exactly $54$ bits.
Six sevens and two sixes suffice. With $53$ bits the optimal error
exceeds $1.046\%$ in every case. Uniform precision requires $56$
bits. The spectral intervals in \mbox{\hyperref[tab:spectra]{Table~\ref*{tab:spectra}}} certify the minima
in \mbox{\hyperref[tab:cuts]{Table~\ref*{tab:cuts}}} over all eight-term refactorizations at one
cut with exact surrounding arithmetic. The tolerance controls the
coefficient error at that cut. Classification accuracy would require
additional information about the network and the inputs.

\par\ifdim\pagegoal<\dimexpr\pagetotal+9\baselineskip\relax\newpage\fi
\subsection{Choosing bits with fixed measurements}\label{sec:filters}
For fixed directions we can certify a different decision directly
from \cref{cor:matrix}. Completing a square gives
\begin{equation}\label{eq:fixedcert}
 Q_Z^2=\max_Y\left\{2\langle T,Y\rangle_F-\norm Y_F^2
                -\sum_i4^{b_i}\norm{Yz_i}_2^2\right\}.
\end{equation}
Every $Y$ bounds a whole set of assignments from below. Maximize
the last sum under the bit cap by dynamic programming. Refine a
loose bound by fixing one site's choice and branching. An attaining
decoder and covering lower bounds certify the optimum on a finite
menu (\mbox{\hyperref[sec:fixedZ]{Section~\ref*{sec:fixedZ}}}). Worst-case search can be exponential.

Does the resulting plan also perform well under deterministic rounding?
We tested the one-dimensional Winograd filtering maps
$T_j(x,y)=\sum_{l=0}^2 x_{j+l} y_l$, $0\le j<p$, for $p=2,4$
\cite{lavin}. Each uses $m=p+2$ normalized products.
Point choice affects Toom--Cook error propagation
\cite[Section~4.3]{rar}, and input perturbations lead to other
bilinear bounds \cite[Theorem~9.1]{ju}. We varied the nodes while
quantizing only the completed products.

\begin{figure}[htbp]
\centering
\begin{tikzpicture}[x=1cm,y=1cm,font=\small]

\begin{scope}[shift={(0.0,0)},x=7.55cm,y=12.8cm]
\draw[thin] (1.1,.54) rectangle (1.90,.86);
\foreach \v in {1.1,1.3,1.5,1.7,1.9}
  \draw (\v,.54)--++(0,-2pt) node[below] {$\v$};
\foreach \v in {0.55,0.65,0.75,0.85}
  \draw (1.1,\v)--++(-2pt,0) node[left] {$\v$};
\node at (1.50,.485) {$Q_Z$};
\node[rotate=90] at (0.925,.70) {Mean output error};
\node at (1.5,.885) {(a) $q=2$, $\rho_{\rm S}=0.547$};
\fill[cloudblue] (1.2439617,0.7297993) circle (1.05pt);
\fill[cloudblue] (1.1810768,0.6562836) circle (1.05pt);
\fill[cloudblue] (1.1963467,0.6813272) circle (1.05pt);
\fill[cloudblue] (1.2210079,0.6925931) circle (1.05pt);
\fill[cloudblue] (1.3614645,0.6881721) circle (1.05pt);
\fill[cloudblue] (1.2390969,0.6834846) circle (1.05pt);
\fill[cloudblue] (1.2508925,0.6764013) circle (1.05pt);
\fill[cloudblue] (1.4160214,0.7765892) circle (1.05pt);
\fill[cloudblue] (1.2676058,0.7005504) circle (1.05pt);
\fill[cloudblue] (1.4541936,0.7634219) circle (1.05pt);
\fill[cloudblue] (1.1963467,0.6839954) circle (1.05pt);
\fill[cloudblue] (1.1810768,0.6560646) circle (1.05pt);
\fill[cloudblue] (1.2210079,0.6940982) circle (1.05pt);
\fill[cloudblue] (1.3113043,0.6918837) circle (1.05pt);
\fill[cloudblue] (1.1637313,0.6286512) circle (1.05pt);
\fill[cloudblue] (1.3113043,0.6907321) circle (1.05pt);
\fill[cloudblue] (1.1637313,0.6270496) circle (1.05pt);
\fill[cloudblue] (1.3748709,0.7052992) circle (1.05pt);
\fill[cloudblue] (1.3547491,0.7116737) circle (1.05pt);
\fill[cloudblue] (1.3467160,0.6737382) circle (1.05pt);
\fill[cloudblue] (1.3642128,0.7257490) circle (1.05pt);
\fill[cloudblue] (1.2100428,0.6382485) circle (1.05pt);
\fill[cloudblue] (1.3902033,0.6866043) circle (1.05pt);
\fill[cloudblue] (1.3591335,0.6951602) circle (1.05pt);
\fill[cloudblue] (1.3927980,0.6889935) circle (1.05pt);
\fill[cloudblue] (1.4160214,0.7779783) circle (1.05pt);
\fill[cloudblue] (1.2390969,0.6841509) circle (1.05pt);
\fill[cloudblue] (1.2676058,0.7031655) circle (1.05pt);
\fill[cloudblue] (1.3614645,0.6872586) circle (1.05pt);
\fill[cloudblue] (1.2508925,0.6758851) circle (1.05pt);
\fill[cloudblue] (1.4541936,0.7646745) circle (1.05pt);
\fill[cloudblue] (1.3642128,0.7251884) circle (1.05pt);
\fill[cloudblue] (1.3591335,0.6953645) circle (1.05pt);
\fill[cloudblue] (1.3547491,0.7112449) circle (1.05pt);
\fill[cloudblue] (1.2100428,0.6379429) circle (1.05pt);
\fill[cloudblue] (1.3927980,0.6897150) circle (1.05pt);
\fill[cloudblue] (1.3467160,0.6728695) circle (1.05pt);
\fill[cloudblue] (1.3902033,0.6856872) circle (1.05pt);
\fill[cloudblue] (1.5350332,0.8030788) circle (1.05pt);
\fill[cloudblue] (1.3932763,0.7070610) circle (1.05pt);
\fill[cloudblue] (1.5027658,0.7017741) circle (1.05pt);
\fill[cloudblue] (1.3932763,0.7077589) circle (1.05pt);
\fill[cloudblue] (1.4101417,0.6745109) circle (1.05pt);
\fill[cloudblue] (1.5027658,0.7021782) circle (1.05pt);
\fill[cloudblue] (1.2912251,0.7293189) circle (1.05pt);
\fill[cloudblue] (1.2912251,0.7278740) circle (1.05pt);
\fill[cloudblue] (1.3224897,0.7569095) circle (1.05pt);
\fill[cloudblue] (1.3652500,0.6865072) circle (1.05pt);
\fill[cloudblue] (1.2396219,0.6728059) circle (1.05pt);
\fill[cloudblue] (1.2541284,0.6742883) circle (1.05pt);
\fill[cloudblue] (1.4071752,0.7541213) circle (1.05pt);
\fill[cloudblue] (1.2669062,0.6913286) circle (1.05pt);
\fill[cloudblue] (1.4536418,0.7589096) circle (1.05pt);
\fill[cloudblue] (1.4066930,0.7048107) circle (1.05pt);
\fill[cloudblue] (1.3983544,0.6684854) circle (1.05pt);
\fill[cloudblue] (1.4442199,0.7642455) circle (1.05pt);
\fill[cloudblue] (1.2964713,0.6806079) circle (1.05pt);
\fill[cloudblue] (1.4600801,0.7308625) circle (1.05pt);
\fill[cloudblue] (1.4473414,0.7541646) circle (1.05pt);
\fill[cloudblue] (1.4702896,0.7423605) circle (1.05pt);
\fill[cloudblue] (1.4071752,0.7559243) circle (1.05pt);
\fill[cloudblue] (1.2396219,0.6735031) circle (1.05pt);
\fill[cloudblue] (1.2669062,0.6940238) circle (1.05pt);
\fill[cloudblue] (1.3652500,0.6850885) circle (1.05pt);
\fill[cloudblue] (1.2541284,0.6732193) circle (1.05pt);
\fill[cloudblue] (1.4536418,0.7595704) circle (1.05pt);
\fill[cloudblue] (1.3527008,0.6954046) circle (1.05pt);
\fill[cloudblue] (1.3472216,0.6648291) circle (1.05pt);
\fill[cloudblue] (1.3527008,0.6953962) circle (1.05pt);
\fill[cloudblue] (1.3874764,0.6760427) circle (1.05pt);
\fill[cloudblue] (1.3472216,0.6639545) circle (1.05pt);
\fill[cloudblue] (1.3874764,0.6748101) circle (1.05pt);
\fill[cloudblue] (1.5247142,0.7759607) circle (1.05pt);
\fill[cloudblue] (1.3811609,0.6751854) circle (1.05pt);
\fill[cloudblue] (1.4913273,0.6714488) circle (1.05pt);
\fill[cloudblue] (1.3898004,0.6904515) circle (1.05pt);
\fill[cloudblue] (1.4043595,0.6578543) circle (1.05pt);
\fill[cloudblue] (1.5000041,0.6895111) circle (1.05pt);
\fill[cloudblue] (1.4442199,0.7641289) circle (1.05pt);
\fill[cloudblue] (1.4473414,0.7551153) circle (1.05pt);
\fill[cloudblue] (1.4066930,0.7041976) circle (1.05pt);
\fill[cloudblue] (1.2964713,0.6807681) circle (1.05pt);
\fill[cloudblue] (1.4702896,0.7438214) circle (1.05pt);
\fill[cloudblue] (1.3983544,0.6672365) circle (1.05pt);
\fill[cloudblue] (1.4600801,0.7301759) circle (1.05pt);
\fill[cloudblue] (1.5247142,0.7750903) circle (1.05pt);
\fill[cloudblue] (1.3898004,0.6892781) circle (1.05pt);
\fill[cloudblue] (1.5000041,0.6892230) circle (1.05pt);
\fill[cloudblue] (1.3811609,0.6750351) circle (1.05pt);
\fill[cloudblue] (1.4043595,0.6572595) circle (1.05pt);
\fill[cloudblue] (1.4913273,0.6707420) circle (1.05pt);
\fill[cloudblue] (1.5404533,0.7581443) circle (1.05pt);
\fill[cloudblue] (1.5151002,0.6756097) circle (1.05pt);
\fill[cloudblue] (1.5151002,0.6766267) circle (1.05pt);
\fill[cloudblue] (1.4838527,0.7772634) circle (1.05pt);
\fill[cloudblue] (1.3574604,0.7425901) circle (1.05pt);
\fill[cloudblue] (1.3790001,0.7625032) circle (1.05pt);
\fill[cloudblue] (1.4838527,0.7753063) circle (1.05pt);
\fill[cloudblue] (1.3790001,0.7606010) circle (1.05pt);
\fill[cloudblue] (1.5533480,0.8323835) circle (1.05pt);
\fill[cloudblue] (1.4320596,0.7186058) circle (1.05pt);
\fill[cloudblue] (1.4264710,0.6921391) circle (1.05pt);
\fill[cloudblue] (1.4601055,0.7632840) circle (1.05pt);
\fill[cloudblue] (1.3231502,0.6953405) circle (1.05pt);
\fill[cloudblue] (1.4840889,0.7490965) circle (1.05pt);
\fill[cloudblue] (1.4630222,0.7539793) circle (1.05pt);
\fill[cloudblue] (1.4917025,0.7570828) circle (1.05pt);
\fill[cloudblue] (1.5959014,0.7975059) circle (1.05pt);
\fill[cloudblue] (1.4586518,0.7018360) circle (1.05pt);
\fill[cloudblue] (1.5634729,0.7050939) circle (1.05pt);
\fill[cloudblue] (1.4919294,0.7585538) circle (1.05pt);
\fill[cloudblue] (1.4999938,0.7329408) circle (1.05pt);
\fill[cloudblue] (1.5972137,0.7697926) circle (1.05pt);
\fill[cloudblue] (1.4601055,0.7637341) circle (1.05pt);
\fill[cloudblue] (1.4630222,0.7555361) circle (1.05pt);
\fill[cloudblue] (1.4320596,0.7182193) circle (1.05pt);
\fill[cloudblue] (1.3231502,0.6957497) circle (1.05pt);
\fill[cloudblue] (1.4917025,0.7587428) circle (1.05pt);
\fill[cloudblue] (1.4264710,0.6906954) circle (1.05pt);
\fill[cloudblue] (1.4840889,0.7480942) circle (1.05pt);
\fill[cloudblue] (1.5394416,0.7739721) circle (1.05pt);
\fill[cloudblue] (1.4056277,0.6879477) circle (1.05pt);
\fill[cloudblue] (1.5145611,0.6903542) circle (1.05pt);
\fill[cloudblue] (1.4056277,0.6882926) circle (1.05pt);
\fill[cloudblue] (1.4263508,0.6733922) circle (1.05pt);
\fill[cloudblue] (1.5145611,0.6897074) circle (1.05pt);
\fill[cloudblue] (1.5548100,0.7573717) circle (1.05pt);
\fill[cloudblue] (1.5294249,0.6756776) circle (1.05pt);
\fill[cloudblue] (1.5355360,0.6918488) circle (1.05pt);
\fill[cloudblue] (1.5959014,0.7964080) circle (1.05pt);
\fill[cloudblue] (1.4919294,0.7578014) circle (1.05pt);
\fill[cloudblue] (1.5972137,0.7700886) circle (1.05pt);
\fill[cloudblue] (1.4586518,0.7012453) circle (1.05pt);
\fill[cloudblue] (1.4999938,0.7327084) circle (1.05pt);
\fill[cloudblue] (1.5634729,0.7036721) circle (1.05pt);
\fill[cloudblue] (1.5548100,0.7565283) circle (1.05pt);
\fill[cloudblue] (1.5355360,0.6903285) circle (1.05pt);
\fill[cloudblue] (1.5294249,0.6756207) circle (1.05pt);
\fill[cloudblue] (1.6370045,0.7163035) circle (1.05pt);
\draw[ochre,fill=ochre!14,thick] (1.1438634,0.6300727) ++(-2.55pt,-2.55pt) rectangle ++(5.1pt,5.1pt);
\draw[sea,fill=sea!12,thick] (1.2066036,0.6202558) circle (2.65pt);
\end{scope}
\begin{scope}[shift={(7.35,0)},x=7.55cm,y=12.8cm]
\draw[thin] (1.1,.54) rectangle (1.90,.86);
\foreach \v in {1.1,1.3,1.5,1.7,1.9}
  \draw (\v,.54)--++(0,-2pt) node[below] {$\v$};
\foreach \v in {0.55,0.65,0.75,0.85}
  \draw (1.1,\v)--++(-2pt,0) node[left] {$\v$};
\node at (1.50,.485) {$Q_Z$};
\node at (1.5,.885) {(b) $q=3$, $\rho_{\rm S}=-0.316$};
\fill[cloudblue] (1.3549595,0.6851623) circle (1.05pt);
\fill[cloudblue] (1.3644899,0.6982251) circle (1.05pt);
\fill[cloudblue] (1.4743523,0.7064610) circle (1.05pt);
\fill[cloudblue] (1.5655692,0.7033674) circle (1.05pt);
\fill[cloudblue] (1.4479172,0.7146148) circle (1.05pt);
\fill[cloudblue] (1.5185494,0.6793583) circle (1.05pt);
\fill[cloudblue] (1.5921280,0.7391643) circle (1.05pt);
\fill[cloudblue] (1.5260885,0.6892934) circle (1.05pt);
\fill[cloudblue] (1.7020756,0.6713856) circle (1.05pt);
\fill[cloudblue] (1.3644899,0.7002410) circle (1.05pt);
\fill[cloudblue] (1.3549595,0.6848092) circle (1.05pt);
\fill[cloudblue] (1.4743523,0.7073567) circle (1.05pt);
\fill[cloudblue] (1.5296990,0.6788117) circle (1.05pt);
\fill[cloudblue] (1.3919163,0.6710471) circle (1.05pt);
\fill[cloudblue] (1.4685664,0.6325992) circle (1.05pt);
\fill[cloudblue] (1.5296990,0.6777964) circle (1.05pt);
\fill[cloudblue] (1.4685664,0.6318004) circle (1.05pt);
\fill[cloudblue] (1.6542599,0.6154750) circle (1.05pt);
\fill[cloudblue] (1.5916304,0.7055742) circle (1.05pt);
\fill[cloudblue] (1.6059821,0.6438729) circle (1.05pt);
\fill[cloudblue] (1.5955595,0.7107588) circle (1.05pt);
\fill[cloudblue] (1.5169822,0.6239885) circle (1.05pt);
\fill[cloudblue] (1.6677012,0.6017696) circle (1.05pt);
\fill[cloudblue] (1.6107634,0.6526203) circle (1.05pt);
\fill[cloudblue] (1.6685528,0.6029767) circle (1.05pt);
\fill[cloudblue] (1.5921280,0.7406039) circle (1.05pt);
\fill[cloudblue] (1.4479172,0.7157368) circle (1.05pt);
\fill[cloudblue] (1.5260885,0.6910235) circle (1.05pt);
\fill[cloudblue] (1.5655692,0.7033844) circle (1.05pt);
\fill[cloudblue] (1.5185494,0.6797248) circle (1.05pt);
\fill[cloudblue] (1.7020756,0.6723160) circle (1.05pt);
\fill[cloudblue] (1.5955595,0.7100210) circle (1.05pt);
\fill[cloudblue] (1.6107634,0.6527550) circle (1.05pt);
\fill[cloudblue] (1.5916304,0.7061565) circle (1.05pt);
\fill[cloudblue] (1.5169822,0.6239581) circle (1.05pt);
\fill[cloudblue] (1.6685528,0.6037392) circle (1.05pt);
\fill[cloudblue] (1.6059821,0.6438501) circle (1.05pt);
\fill[cloudblue] (1.6677012,0.6012633) circle (1.05pt);
\fill[cloudblue] (1.7510321,0.7616810) circle (1.05pt);
\fill[cloudblue] (1.6507423,0.6566245) circle (1.05pt);
\fill[cloudblue] (1.7400700,0.6386887) circle (1.05pt);
\fill[cloudblue] (1.6507423,0.6572447) circle (1.05pt);
\fill[cloudblue] (1.6832121,0.5878978) circle (1.05pt);
\fill[cloudblue] (1.7400700,0.6383255) circle (1.05pt);
\fill[cloudblue] (1.4143916,0.7337879) circle (1.05pt);
\fill[cloudblue] (1.4143916,0.7327718) circle (1.05pt);
\fill[cloudblue] (1.5239923,0.7509592) circle (1.05pt);
\fill[cloudblue] (1.5596760,0.6946392) circle (1.05pt);
\fill[cloudblue] (1.4394995,0.7020164) circle (1.05pt);
\fill[cloudblue] (1.5115123,0.6703103) circle (1.05pt);
\fill[cloudblue] (1.5804711,0.7226714) circle (1.05pt);
\fill[cloudblue] (1.5174131,0.6776552) circle (1.05pt);
\fill[cloudblue] (1.6947670,0.6617227) circle (1.05pt);
\fill[cloudblue] (1.6203200,0.7187134) circle (1.05pt);
\fill[cloudblue] (1.6350210,0.6578278) circle (1.05pt);
\fill[cloudblue] (1.6371453,0.7401059) circle (1.05pt);
\fill[cloudblue] (1.5584959,0.6603104) circle (1.05pt);
\fill[cloudblue] (1.7047317,0.6406897) circle (1.05pt);
\fill[cloudblue] (1.6554846,0.6951741) circle (1.05pt);
\fill[cloudblue] (1.7083923,0.6473151) circle (1.05pt);
\fill[cloudblue] (1.5804711,0.7240239) circle (1.05pt);
\fill[cloudblue] (1.4394995,0.7028919) circle (1.05pt);
\fill[cloudblue] (1.5174131,0.6791605) circle (1.05pt);
\fill[cloudblue] (1.5596760,0.6941394) circle (1.05pt);
\fill[cloudblue] (1.5115123,0.6702912) circle (1.05pt);
\fill[cloudblue] (1.6947670,0.6622771) circle (1.05pt);
\fill[cloudblue] (1.5826820,0.6879439) circle (1.05pt);
\fill[cloudblue] (1.5981406,0.6285568) circle (1.05pt);
\fill[cloudblue] (1.5826820,0.6885830) circle (1.05pt);
\fill[cloudblue] (1.5069657,0.6045581) circle (1.05pt);
\fill[cloudblue] (1.6590629,0.5853334) circle (1.05pt);
\fill[cloudblue] (1.5981406,0.6284783) circle (1.05pt);
\fill[cloudblue] (1.6590629,0.5846100) circle (1.05pt);
\fill[cloudblue] (1.7390511,0.7396511) circle (1.05pt);
\fill[cloudblue] (1.6381108,0.6305062) circle (1.05pt);
\fill[cloudblue] (1.7284704,0.6120455) circle (1.05pt);
\fill[cloudblue] (1.6413047,0.6375255) circle (1.05pt);
\fill[cloudblue] (1.7314008,0.6194528) circle (1.05pt);
\fill[cloudblue] (1.6371453,0.7399705) circle (1.05pt);
\fill[cloudblue] (1.6554846,0.6959687) circle (1.05pt);
\fill[cloudblue] (1.6203200,0.7198478) circle (1.05pt);
\fill[cloudblue] (1.5584959,0.6610293) circle (1.05pt);
\fill[cloudblue] (1.7083923,0.6487599) circle (1.05pt);
\fill[cloudblue] (1.6350210,0.6583015) circle (1.05pt);
\fill[cloudblue] (1.7047317,0.6407458) circle (1.05pt);
\fill[cloudblue] (1.7390511,0.7393116) circle (1.05pt);
\fill[cloudblue] (1.6413047,0.6367179) circle (1.05pt);
\fill[cloudblue] (1.7314008,0.6199335) circle (1.05pt);
\fill[cloudblue] (1.6381108,0.6310541) circle (1.05pt);
\fill[cloudblue] (1.6734523,0.5664253) circle (1.05pt);
\fill[cloudblue] (1.7284704,0.6112851) circle (1.05pt);
\fill[cloudblue] (1.7621546,0.6814360) circle (1.05pt);
\fill[cloudblue] (1.7466414,0.5952977) circle (1.05pt);
\fill[cloudblue] (1.7466414,0.5950884) circle (1.05pt);
\fill[cloudblue] (1.6303849,0.7629660) circle (1.05pt);
\fill[cloudblue] (1.5082052,0.7567088) circle (1.05pt);
\fill[cloudblue] (1.5805162,0.7386612) circle (1.05pt);
\fill[cloudblue] (1.6303849,0.7619408) circle (1.05pt);
\fill[cloudblue] (1.5805162,0.7378499) circle (1.05pt);
\fill[cloudblue] (1.7534240,0.7290299) circle (1.05pt);
\fill[cloudblue] (1.6326045,0.7281697) circle (1.05pt);
\fill[cloudblue] (1.6482090,0.6725397) circle (1.05pt);
\fill[cloudblue] (1.6454927,0.7446554) circle (1.05pt);
\fill[cloudblue] (1.5706395,0.6713555) circle (1.05pt);
\fill[cloudblue] (1.7162609,0.6543841) circle (1.05pt);
\fill[cloudblue] (1.6638824,0.7001620) circle (1.05pt);
\fill[cloudblue] (1.7190687,0.6590746) circle (1.05pt);
\fill[cloudblue] (1.7847183,0.7764881) circle (1.05pt);
\fill[cloudblue] (1.6869455,0.6746262) circle (1.05pt);
\fill[cloudblue] (1.7762271,0.6550168) circle (1.05pt);
\fill[cloudblue] (1.7003388,0.6999462) circle (1.05pt);
\fill[cloudblue] (1.7300569,0.6375820) circle (1.05pt);
\fill[cloudblue] (1.7886149,0.6860641) circle (1.05pt);
\fill[cloudblue] (1.6454927,0.7446094) circle (1.05pt);
\fill[cloudblue] (1.6638824,0.7008647) circle (1.05pt);
\fill[cloudblue] (1.6326045,0.7290900) circle (1.05pt);
\fill[cloudblue] (1.5706395,0.6720179) circle (1.05pt);
\fill[cloudblue] (1.7190687,0.6603320) circle (1.05pt);
\fill[cloudblue] (1.6482090,0.6724299) circle (1.05pt);
\fill[cloudblue] (1.7162609,0.6540530) circle (1.05pt);
\fill[cloudblue] (1.7467080,0.7429554) circle (1.05pt);
\fill[cloudblue] (1.6495207,0.6407894) circle (1.05pt);
\fill[cloudblue] (1.7395579,0.6239586) circle (1.05pt);
\fill[cloudblue] (1.6495207,0.6414265) circle (1.05pt);
\fill[cloudblue] (1.6841195,0.5786728) circle (1.05pt);
\fill[cloudblue] (1.7395579,0.6230958) circle (1.05pt);
\fill[cloudblue] (1.7697021,0.6853859) circle (1.05pt);
\fill[cloudblue] (1.7546032,0.5985787) circle (1.05pt);
\fill[cloudblue] (1.7566767,0.6060847) circle (1.05pt);
\fill[cloudblue] (1.7847183,0.7763488) circle (1.05pt);
\fill[cloudblue] (1.7003388,0.6997637) circle (1.05pt);
\fill[cloudblue] (1.7886149,0.6871172) circle (1.05pt);
\fill[cloudblue] (1.6869455,0.6753760) circle (1.05pt);
\fill[cloudblue] (1.7300569,0.6381009) circle (1.05pt);
\fill[cloudblue] (1.7762271,0.6541390) circle (1.05pt);
\fill[cloudblue] (1.7697021,0.6850412) circle (1.05pt);
\fill[cloudblue] (1.7566767,0.6061972) circle (1.05pt);
\fill[cloudblue] (1.7546032,0.5980484) circle (1.05pt);
\fill[cloudblue] (1.8304267,0.6072672) circle (1.05pt);
\draw[ochre,fill=ochre!14,thick] (1.3200753,0.7274091) ++(-2.55pt,-2.55pt) rectangle ++(5.1pt,5.1pt);
\draw[sea,fill=sea!12,thick] (1.6734523,0.5663949) circle (2.65pt);
\end{scope}
\end{tikzpicture}
\caption{Allocation at fixed directions for four-output filtering.
The $141$ assignments in each panel spend 18 bits. Each has its own
quadratic decoder. Squares minimize $Q_Z$ and circles minimize
observed mean error with that decoder rule. Coincident points can
overlap. Changing the node pair from $\pm2$ to $\pm3$ reverses the
sign of the Spearman correlation $\rho_{\rm S}$. The other nodes are
$0,\pm1,\infty$.}\label{fig:filter}
\end{figure}
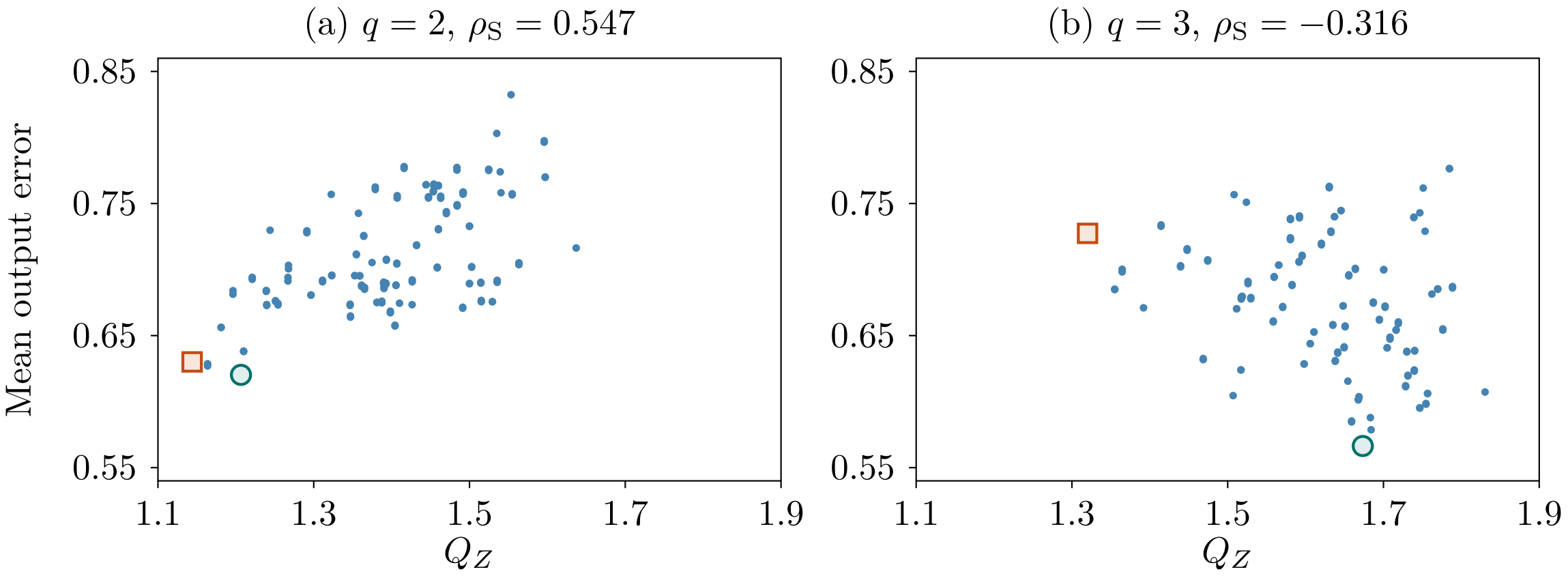

Before sampling, we certified $Q_Z$-minimizing assignments from
$\{2,3,4\}$ under a cap of $3m$ bits. In all six designs they
coincided with the diagonal choices obtained by retaining the
original output columns in the penalty. We then compared every
exact-spend assignment on $65536$ independent uniform input pairs
per shape, using each assignment's $W_*$ and rounding
each product to the nearest cell midpoint. The primary endpoint was mean Euclidean
error. All three two-output plans minimized the observed error.
For four outputs and interpolation points $0,\pm1,\pm q,\infty$,
the selected plans increased error relative to uniform widths by
$1.47\%$, $1.58\%$ and $20.32\%$ at $q=1/2,2,3$,
respectively (\cref{fig:filter}).
With original decoders the selected plans attained the smallest
observed errors in all six designs (\mbox{\hyperref[tab:filters]{Table~\ref*{tab:filters}}}).

At $q=3$ refitting improved the selected plan from $0.9513$ to
$0.7274$, and uniform allocation from $1.1675$ to $0.6046$. Thus
minimizing mean squared coefficient error under matched masks can
reverse the ordering by mean output error. Even an optimal affine
decoder for each objective permits reversals (\cref{sec:reversalmain}).
\par\penalty-200\relax
\paperpart{III}{What the region records}
\section{What rank and linear prices miss}\label{sec:invariants}

\subsection{Degeneration orders and optimal regularization}\label{sec:common}
For a bilinear map $T$ over $\F$ at fixed $m\ge\rankb(T)$ let
\[
 M_m(e)=\min_{\|\sum_i S_i-T\|_F\le e}\max_i\norm{S_i}_F .
\]
Hackbusch \cite[Sections~2.2 and 4, Definition~1 and Proposition~1]{hacknote}
uses the minimum tuple norm $\delta(T,e)$ on an open error ball
and proves divergence at a rank gap. In Frobenius norms
$M_m(e)\le\delta(T,e)\le\sqrt m\,M_m(e/2)$.
For each integer $h\ge1$, let $o_h$ be the least integer $a\ge0$
for which $m$ simple terms with polynomial factors in $t$ sum to
$t^a(T+O(t^h))$ over the chosen field.

\begin{corollary}[Common rate]\label{cor:rho}%
\addcontentsline{toc}{subsubsection}{Corollary~\thecorollary. Common rate}%
For $T\ne0$ there are $c>0$ and a rational $\rho_m\ge0$ with
\begin{equation}\label{eq:rho}
 M_m(e)\sim c\,e^{-\rho_m},\qquad
 \rho_m=\min_{h\ge1}\frac{o_h}{h}
       =\min\{s:s\1\in\pr_m(T)\}-1 .
\end{equation}
The exponent $\rho_m$ is positive exactly when $m<\rankt(T)$.
\end{corollary}
\begin{proof}
Define $\rho_m$ by the rightmost expression. The common rate is
at least one by \cref{cor:criterion} and is rational by
\cref{thm:transfer}. The criterion gives $M_m(e)\lesssim e^{-\rho_m}$
by rescaling the tolerance by a constant. Conversely, take a minimizer,
which exists by compact sublevels. A common bit count
$\log_2(m M_m(e)/e)$ gives error at most $2e$. Since the common cost is
$(1+\rho_m)\log_2(1/e)+O(1)$ by the main theorem, this forces the
matching lower bound. The bounded semialgebraic function $e^{\rho_m}M_m(e)$
has a limit \cite[Proposition~1.16]{coste}, necessarily positive.
Bounded term norms are equivalent to exact
representability by compactness.

Dividing a polynomial witness by $t^a$ gives $\rho_m\le a/h$.
For the converse write $\rho_m=A/B$ with $B>0$ and use tolerance
$t^B$. Normalize the first two legs of each term and multiply its
output leg by $t^A$. These bounded variables satisfy semialgebraic
constraints, including residual at most $t^{A+B}$ after scaling
the target by $t^A$. At a cluster point with $t=0$ take a real
analytic semialgebraic arc into the set with $t>0$
\cite[Theorem~1.15]{coste}, using real and imaginary coordinates if
needed. Write $t=s^p v(s)$, $v(0)>0$. Divide the output factors by
$v(s)^A$ and truncate the analytic factors through degree
$p(A+B)-1$. The sum is $s^{pA}(T+O(s^{pB}))$, proving attainment.
Replacing $s$ by a sufficiently high power gives a witness
for any prescribed $h$.
\end{proof}

\begstep{Dropout and weight decay}\hypertarget{lossrates}{}
Measure a real bilinear map in the full coefficient norm. The least common
rate $1+\rho_m$ gives $g(\1)=1/(1+\rho_m)$. At common dropout
odds $d=4^{-b}$, \cref{thm:transfer} therefore gives
$D(b\1)^2\asymp d^{1/(1+\rho_m)}$. A penalty on the factors
of a simple term gives a different exponent.

For $S_i=a_i\otimes c_i\otimes w_i$ put
$B_i=\norm{a_i}_2^2+\norm{c_i}_2^2+\norm{w_i}_2^2$.
Let $\mathcal L_m(d,\lambda)$ be the infimum of the expected
squared Frobenius coefficient error under independent inverted
dropout, plus $\lambda\sum_i B_i$. The variance identity in
\cref{sec:lossproof} gives
\[
 \mathcal L_m(d,\lambda)
 =\inf_{\text{factors}}\left\{
 E^2+d\sum_i s_i^2+\lambda\sum_i B_i\right\}.
\]
Here all factors can be rescaled freely, $E$ is the nominal residual
and $s_i=\norm{S_i}_F$.

\begin{corollary}[Optimal regularization at a rank gap]\label{cor:reg}%
\addcontentsline{toc}{subsubsection}{Corollary~\thecorollary. Optimal regularization at a rank gap}%
Fix $\rankb(T)\le m<\rankt(T)$ over $\R$ and write $\rho=\rho_m$.
As $d,\lambda\ge0$ tend to zero with $d+\lambda>0$,
\begin{equation}\label{eq:reg}
 \boxed{\displaystyle
 \mathcal L_m(d,\lambda)\asymp
         d^{1/(1+\rho)}+\lambda^{3/(3+\rho)} .}
\end{equation}
The constants are uniform in the relative sizes of $d$ and $\lambda$.
\end{corollary}
\begin{proof}
For each term, the arithmetic--geometric mean inequality
gives $\min B_i=3s_i^{2/3}$. Equal factor norms attain this value
\cite[(4)]{ticha}. At residual at most $e$, the smallest possible
$\sum_i s_i^q$ lies between $M_m(e)^q$ and $mM_m(e)^q$ for $q>0$.
By \cref{cor:rho}, the loss at small residual $e$ is bounded below
by a constant times
\[
          e^2+d e^{-2\rho}+\lambda e^{-2\rho/3}.
\]
Balancing $e^2$ against each penalty gives the two lower bounds.
Their maximum controls half their sum, and residuals bounded
away from zero already suffice. For the upper bound take $e^2$
equal to the right side of \eqref{eq:reg}, choose a minimizer of
$M_m(e)$ and balance its factors. Each penalty is then $O(e^2)$.
\end{proof}
\hypertarget{fibproof}{}
\subsection{Equal ranks and different loss exponents}\label{sec:fibmain}
Hackbusch proved lower exponents $1/2$ and $1/3$ for two and
three terms \cite{hack,hack3}. The proposed generalization
\cite[p.~2, footnote~1]{hack3} would imply $\rho_r\ge1/r$
when $\rankb(T)=r<\rankt(T)$. Over either field the following
zero-one tensor $T_{\rm Fib}$ of format $27\times6\times6$ satisfies
\begin{equation}\label{eq:fibresult}
 \rankb(T_{\rm Fib})=27,\qquad \rankt(T_{\rm Fib})=28,\qquad
 \rho_{27}(T_{\rm Fib})=1/34<1/27 .
\end{equation}

\begstep{The slice space}
Use row indices $0,1,2,3,4,v$ and column indices $0,1,2,3,4,*$.
The slices of $T_{\rm Fib}$ are determined by the nine equations
\begin{equation}\label{eq:constraints}
\begin{aligned}
 Z_{10}&=Z_{01}, & Z_{v1}&=0, & Z_{44}&=Z_{v4},\\
 Z_{11}&=Z_{20}+Z_{4*}, & Z_{21}&=Z_{02}+Z_{3*}+Z_{v*},\\
 Z_{22}&=Z_{30}, & Z_{32}&=Z_{03},\\
 Z_{33}&=Z_{40}, & Z_{43}&=Z_{04}.
\end{aligned}
\end{equation}
Each left entry is determined by the $36-9=27$ free entries.
Set these in turn to the standard basis vectors. This gives an
identity minor of order 27 and the slice $E_{01}+E_{10}$.

\begstep{Why the power 34 appears}
Take $Z=pq^T$ with both maximum norms at most one and let $e$
bound the nine defects. Write $x=|p_0q_1|$. We claim $x^{34}\lesssim e$.
Otherwise on a sequence with $e=o(x^{34})$ the first line gives
$|p_0|,|q_0|,|p_1|,|q_1|\gtrsim x$, $|p_v|=o(x^{33})$ and
$|p_4q_4|=o(x^{33})$.

The extra column $*$ could cancel the first two products in the
recurrence. To exclude this, work backwards. If $|p_4|\gtrsim x^2$
on a subsequence, the last line forces $|q_3|\gtrsim x^3$ and
$|q_4|\gtrsim x^5$. If $|p_3|\gtrsim x^3$, the last two lines force
$|q_2|,|q_3|,|p_4|,|q_4|$ to dominate $x^4,x^7,x^{10},x^{17}$,
respectively. Both cases contradict the bound on $|p_4q_4|$.
Thus $p_4=o(x^2)$ and $p_3=o(x^3)$. The second line now forces
$|p_2|\gtrsim x^2$ and $|q_2|\gtrsim x^3$.
Each subsequent product adds the preceding exponents.
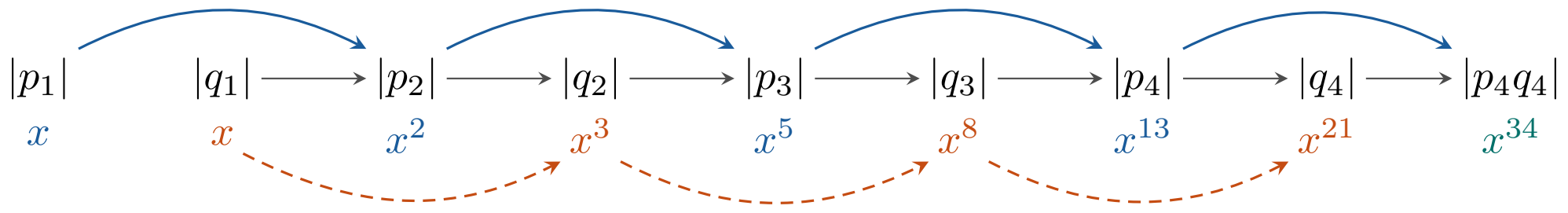
\[
\begin{tikzpicture}[x=1.55cm,y=.91cm,>=stealth,font=\small]
 \foreach \j/\var/\power/\col in {1/p_1/x/inkblue,2/q_1/x/ochre,3/p_2/x^2/inkblue,4/q_2/x^3/ochre,5/p_3/x^5/inkblue,6/q_3/x^8/ochre,7/p_4/x^{13}/inkblue,8/q_4/x^{21}/ochre,9/{p_4q_4}/x^{34}/sea}{
  \node[inner sep=1.9pt] (term\j) at (\j,0) {$|\var|$};
  \node[inner sep=1.9pt,text=\col] (pow\j) at (\j,-.53) {$\power$};}
 \foreach \j in {3,...,9}{
   \pgfmathtruncatemacro{\last}{\j-1}
   \pgfmathtruncatemacro{\prev}{\j-2}
   \draw[->,thin,black!70] (term\last.east)--(term\j.west);
   \ifodd\j
     \draw[->,inkblue,semithick] (term\prev.north east) to[out=27,in=153] (term\j.north west);
   \else
     \draw[->,ochre,semithick,densely dashed] (pow\prev.south east) to[out=-27,in=-153] (pow\j.south west);
   \fi}
\end{tikzpicture}
\]
Consequently $|(p_4-p_v)q_4|\gtrsim x^{34}$, contradicting the
last constraint of the first line.

\begstep{From one matrix to all formulas}
In any 27-term approximation of residual $e$, the free-entry
minor is $I+O(e)$. Thus the 27 matrix factors span the same
space as the approximating slices. Normalize each matrix to
maximum entry one. Its free entries are bounded, so the inverse
minor expresses it as a bounded combination of those slices.
It satisfies \eqref{eq:constraints} to $O(e)$, and its $01$ entry
is $O(e^{1/34})$. To recover the target entry one, a term must
have norm $\gtrsim e^{-1/34}$. Since the sum is bounded, a second
term must grow at least as fast. Deleting a vanishing term would
contradict the flattening rank.

Conversely, taking the displayed powers of $t$ for the entries
of $p,q$ with $p_0=q_0=1$ and $p_v=q_*=0$ leaves just the defect
$t^{34}$. Even and odd combinations of the matrices at $\pm t$
and 25 bounded terms attain the lower bounds. The basis construction
and exact rank proof are in \mbox{\hyperref[sec:fibonacci]{Section~\ref*{sec:fibonacci}}}. Thus the region
is the upward closure of the permutations of
$(35/34,35/34,1,\ldots,1)$.

\begstep{What the two ranks miss}
Over $\R$ the two-tap map $T_{27}$ also has border rank 27
and rank 28. By \cref{prop:taps} it requires rate $14$ at
\emph{every} site. The two regions meet the diagonal
at different rates. By \cref{cor:reg} this changes both optimal
loss exponents (\cref{tab:equalranks}).

\begin{table}[!htb]
\centering\small
\caption{Equal ranks and different regularization laws. Both real
targets have border rank 27 and rank 28. At width 27, $h$ is the
fewest sites that must have rates strictly above one. The last
two columns give the orders of the optimal objectives under dropout
alone (odds $d$) and weight decay alone (penalty $\lambda$).}
\label{tab:equalranks}
\begin{tabular}{@{}lccccc@{}}
\toprule
Target & $h$ & $\rho_{27}$ & Least common rate &
$\mathcal L_{27}(d,0)$ & $\mathcal L_{27}(0,\lambda)$\\
\midrule
$T_{\rm Fib}$ in \eqref{eq:constraints} & $2$ & $1/34$ & $35/34$ & $d^{34/35}$ & $\lambda^{102/103}$\\
Two taps $T_{27}$ & $27$ & $13$ & $14$ & $d^{1/14}$ & $\lambda^{3/16}$\\
\bottomrule
\end{tabular}
\end{table}

At common odds $d\downarrow0$ the ratio of the optimal dropout
loss for $T_{27}$ to that for $T_{\rm Fib}$ has order
$d^{1/14-34/35}=d^{-9/10}$. This uses only the diagonal rates.

Unequal odds reveal the individual sites. Take
$\rates=(35/34,35/34,1,\ldots,1)$ and $d_i=2^{-2Lr_i}$.
By \cref{thm:transfer} the optimal squared dropout loss has order
$2^{-2Lg(\rates)}$. For $T_{\rm Fib}$ we have $g(\rates)=1$,
since decreasing these rates proportionally leaves its region.
For $T_{27}$, \eqref{eq:taps} gives $g(\rates)=1/14$.
The same mask odds thus give loss orders $2^{-2L}$ and $2^{-L/7}$,
respectively.

\hypertarget{prices}{}
\subsection{Identical minimum prices at every budget}\label{sec:prices}
Linear prices see only the convex hull of a region. For example the
midpoint in \cref{fig:region}b gives only $3L/4+O(1)$ accurate bits.
More generally, on the positive semialgebraic feasibility set
$0<\eps<1$, $0<u_i\le1$, the lower bound
$\price\cdot\bits\ge cL-O(1)$ is equivalent to boundedness of
$\eps^{-c}\prod_i u_i^{w_i}$ when $\price\ge0$.
This is a dual-cone test \cite[Theorem~1.1]{brat}.

To compare two targets, allow simple tensors of higher order and
charge one relative perturbation per completed simple term. The
box proof and termwise criterion apply unchanged. Let $W_k$ have
entry one at binary words of weight one and zero elsewhere.
Up to a mode permutation and an output reversal $W_3$ is $T_2$.
Contracting the fourth leg of $W_4$ by $\ve_0^T$ gives $W_3$.
At increasing prices $w_1\le\cdots\le w_m$ and $m\ge2$,
\eqref{eq:taps} therefore gives the lower bound
$3(w_1+w_2)/2$ for both $W_3\otimes\ve_0$ and $W_4$.
Indeed, pair the largest rates with the cheapest sites.
Then $r_{(1)}\ge r_{(2)}$ and $2r_{(2)}+r_{(3)}\ge3$,
with $r_{(3)}=0$ at width two. If present, the third site costs
at least $(w_1+w_2)/2$ per bit.
Both attain it by differencing $(\ve_0\pm t\ve_1)^{\otimes k}$
on the two cheapest sites, with $t=\sqrt\eps$.

At $m=3$, however, the least common rates are $1$ and $4/3$,
respectively (\mbox{\hyperref[sec:w4]{Section~\ref*{sec:w4}}}). Thus even all optimal linear
prices at all feasible widths can leave an allocation undecided.

\par\ifdim\pagegoal<\dimexpr\pagetotal+16\baselineskip\relax\newpage\fi
\hypertarget{septic}{}
\subsection{Prices select different circuits for the same polynomial}\label{sec:septic}
In a bilinear sum one may permute the sites. A circuit fixes
their order. Consider a polynomial $f\in\F[x]$ of degree exactly
seven, with $\F=\R$ or $\C$. Jarlebring and Lorentzon
\cite[preprint, (2.3a)--(2.3b)]{jl} realize $x^7+\eta x^8$
with three products for small $\eta\ne0$. For any such $f$,
Liu \cite{early} proves that the equal-price cost is $14L+O(1)$
and that bounded excess cost forces rates $(4,5,5)$. Tracking all
three sites reveals a second way to approach the target.

With exact affine operations and perturbations at the original
products of \eqref{eq:program}, the full region is
\begin{equation}\label{eq:septic}
 \boxed{\displaystyle
 \pr_3(f)=\big((4,5,5)+\R_{\ge0}^3\big)
        \ \cup\ \big((6,4,6)+\R_{\ge0}^3\big).}
\end{equation}
Write $D_i$ for the derivative of the output with respect to
$\delta_i$ at zero perturbation. At nominal residual $O(\eps)$
the three norms $\norm{D_i}_F$ are bounded below, up to constants, by $\eps^{-3},\eps^{-3}$
and $\eps^{-4}$. To attain box error $O(\eps)$
with $r_2<5$, \eqref{eq:extract} forces $\norm{D_2}_F=o(\eps^{-4})$.
The remaining coefficient identities then give
$\norm{D_1}_F,\norm{D_3}_F\gtrsim\eps^{-5}$.
Two constructions attain the corners, including all higher
error terms (\mbox{\hyperref[prop:septic]{Proposition~\ref*{prop:septic}}}).

By \cref{cor:cost} the second corner is cheaper exactly when
$w_2>2w_1+w_3$. At prices $(1,4,1)$ it reduces the leading
cost from $29L$ to $28L$, while raising the unweighted rate sum from 14 to 16.
\section{Limits of precision transfer}\label{sec:boundaries}

\hypertarget{ranking}{}
\subsection{Equal budgets can give opposite rankings}\label{sec:reversalmain}
Consider $T(x,y)=xy$ on independent uniform intervals $[-1,1]$.
All normalized measurements agree up to sign. Compare
\[
 A=(3,3,1,1),\qquad B=(3,2,2,1).
\]
Repeating a direction reduces the optimal mask error according to
$Q^2=(1+\sum_i4^{b_i})^{-1}$ by \eqref{eq:fixed}. Thus
$Q(A)^2=1/137<1/101=Q(B)^2$. For optimal mean absolute
error $M_{\rm mid}$ with midpoint codes and affine decoding,
\begin{equation}\label{eq:reverse}
 M_{\rm mid}(A)>0.061339>0.061275>M_{\rm mid}(B).
\end{equation}
Indeed, by symmetry the decoder can be odd. On the four positive
cells $j=0,1,2,3$ the first design can only return $a+bj$.
The second can additionally shift cells 2 and 3 together. Integration
against the density $-\log z$ of $|xy|$ gives the strict bounds
(\mbox{\hyperref[sec:reversal]{Section~\ref*{sec:reversal}}}). A finite ordering can therefore change even
when both decoders are separately optimized. Each mean midpoint error
still lies between $\IntE$ and $\NearE$.

\par\ifdim\pagegoal<\dimexpr\pagetotal+8\baselineskip\relax\newpage\fi
\hypertarget{widthlaw}{}
\subsection{Growing width}\label{sec:widthlaw}
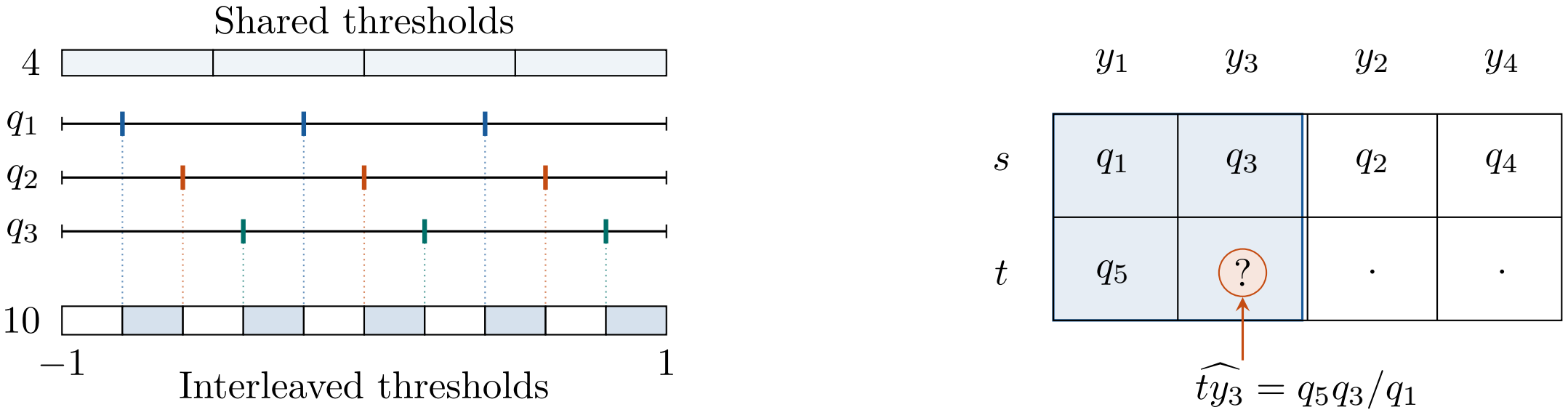
\begin{figure}[!htb]
\centering
\hypertarget{twomechanisms}{}
\begin{minipage}[b]{.52\linewidth}
\centering
\begin{tikzpicture}[x=.55cm,y=.48cm,>=stealth,font=\small]
 \path[use as bounding box] (-1.29,-1.25) rectangle (10.64,5.93);
 \foreach \y/\tag/\tone in {4.12/1/inkblue,3.10/2/ochre,2.08/3/sea}{
   \node[left] at (-.11,\y) {$q_{\tag}$};
   \draw[semithick] (0,\y)--(10,\y);
   \foreach \i in {0,10} \draw (\i,\y)+ (0,-.13)--+(0,.13);
   \foreach \j in {0,1,2}{
     \pgfmathtruncatemacro{\tx}{3*\j+\tag}
     \draw[\tone!65,densely dotted] (\tx,\y-.21)--(\tx,.66);
     \draw[very thick,\tone] (\tx,\y)+(0,-.23)--+(0,.23);
   }
 }
 \foreach \x in {0,2.5,5,7.5} {
  \draw[thin,fill=inkblue!7] (\x,5.03) rectangle +(2.5,.49);
 }
 \node[left] at (-.11,5.275) {$4$};
 \node at (5,6.09) {Shared thresholds};
 \foreach \x in {0,...,9}{
   \ifodd\x \fill[inkblue!18] (\x,.12) rectangle +(1,.54);\fi
   \draw[thin] (\x,.12) rectangle +(1,.54);
 }
 \node[left] at (-.11,.39) {$10$};
 \node[below] at (0,.10) {$-1$};
 \node[below] at (10,.10) {$1$};
 \node at (5,-.83) {Interleaved thresholds};
\end{tikzpicture}\par
\small (a) Three two-bit codes
\end{minipage}\hfill
\begin{minipage}[b]{.465\linewidth}
\centering
\begin{tikzpicture}[x=1.18cm,y=1.01cm,>=stealth,font=\small]
 \path[use as bounding box] (-1.28,-2.21) rectangle (3.63,1.3);
 \draw[semithick,inkblue,fill=inkblue!11] (-.46,.43) rectangle (1.46,-1.43);
 \draw[thin] (-.46,.43) rectangle (3.46,-1.43);
 \draw[thin] (-.46,-.50)--(3.46,-.50);
 \foreach \x in {.50,1.50,2.50} \draw[thin] (\x,.43)--(\x,-1.43);
 \foreach \i/\j in {0/1,1/3,2/2,3/4}{
    \node at (\i,.90) {$y_{\j}$};
    \node at (\i,0) {$q_{\j}$};}
 \node at (-.86,0) {$s$}; \node at (-.86,-1) {$t$};
 \node at (0,-1) {$q_5$};
 \foreach \i in {2,3} \node at (\i,-1) {$\cdot$};
 \node[draw=ochre,circle,fill=ochre!14,inner sep=1.4pt] (unknown) at (1,-1) {$?$};
 \node at (1.50,-2.02) {$\widehat{t y_3}=q_5q_3/q_1$};
 \draw[->,semithick,ochre] (1,-1.79)--(unknown.south);
\end{tikzpicture}\par
\small (b) Five observed products
\end{minipage}
\caption{Two mechanisms that break precision transfer.
(a) Repeating a four-cell grid leaves four cells. Assigning every
third boundary of a ten-cell grid to each code lets an affine sum of
the three counts recover the refined index.
(b) Columns 1 and 3 are adjacent. The shaded
minor has determinant zero before rounding. Joint decoding uses its
three observed entries to estimate the fourth when the pivot is
bounded away from zero. Dots mark unused products.}
\label{fig:mechanisms}
\end{figure}

Let every site have $b\ge1$ bits, $N=2^b$, and $K=1+m(N-1)$.
For scalar multiplication the exact values are
\begin{equation}\label{eq:scalarwidth}
 \Rob=\NearE=N^{-1},\qquad D=Q=(1+mN^2)^{-1/2},\qquad
 E_{{\rm int},\infty}=K^{-1}.
\end{equation}
All midpoint observations share one grid up to orientation.
For arbitrary grids the output is constant on at most $K$ intervals
of the product. Assign the $K-1$ boundaries of a uniform grid to
the $m$ sites, $N-1$ each. If $j_i$ counts thresholds passed at site $i$, the midpoint of
the resulting cell is $-1+(1+2\sum_i j_i)/K$ (\cref{fig:mechanisms}a).
This affine rule uses unpriced comparisons and threshold storage.

\begin{proposition}[Three width laws]\label{prop:widthlaw}%
\addcontentsline{toc}{subsubsection}{Proposition~\theproposition. Three width laws}%
Fix a nonzero real bilinear map $T$. For $m\ge\rankt(T)$, uniformly
in $m,b$, under the respective observation models of \cref{sec:finite},
\begin{equation}\label{eq:widthlaws}
 \Rob\asymp_T\NearE\asymp_T N^{-1},\qquad
 D=Q\asymp_T\frac1{N\sqrt m},\qquad
 \IntE\asymp_T E_{{\rm int},\infty}\asymp_T\frac1{mN}.
\end{equation}
\end{proposition}
\begin{proof}
Write $S=\norm T_F$. Equation~\eqref{eq:prefix} forces
$\Rob\ge S/N$. The bound $G_{\bits}(Z)\preceq(1+mN^2)I$ forces
$Q\ge S/\sqrt{1+mN^2}$. Along $(tu,v)$ for unit $u,v$,
every midpoint code is constant for $0<t<2/N$. Maximize over
generic $u,v$ and pass to the limit. This gives
$\NearE\ge \max_{\norm u=\norm v=1}\norm{T(u,v)}_2/N$.
Use $j=0$ in \mbox{\hyperref[eq:chord]{Equation~\ref*{eq:chord}}} for the interval lower bound.

For the upper bounds fix an exact decomposition of length
$r=\rankt(T)$. One copy per term suffices for box and midpoint
errors. Splitting a term into $\floor{m/r}$ equal copies divides
its squared mask penalty by that number. With arbitrary thresholds
apply the scalar construction separately to each group of copies.
Summing the output errors gives a uniform bound of order $1/(mN)$.
\end{proof}

For $m=\ceil{2^{\beta b}}$, $\beta>0$, the respective leading output
bits per local bit are $1$, $1+\beta/2$ and $1+\beta$.
For redundancy in frames see \cite[pp.~19--20]{gvt}, and for
shifted scalar lattices see \cite[preprint, (3)--(5)]{mdsq}.
Here the interval construction keeps the decoder affine. The lower
bound holds over all bilinear measurement directions.

\subsection{Joint decoding at fixed width}\label{sec:jointdecode}
Take two dual-number blocks sharing their first input,
\[
 T((s,t),y)=(sy_1,sy_2+ty_1,sy_3,sy_4+ty_3).
\]
Use five products, $N=2^b$ midpoint levels each and independent
uniform inputs in $B_2,B_4$. For any fixed $0<\alpha<1$, write
$e_\alpha$ for the optimal threshold met with probability at least
$\alpha$. With unpriced operations on the codes alone,
\begin{equation}\label{eq:separation}
 e_\alpha^{\rm joint}=\Theta_\alpha(N^{-1}),\qquad
 Ne_\alpha^{\rm affine}\longrightarrow\infty .
\end{equation}

For the upper bound quantize $sy_1,\ldots,sy_4,ty_1$ to
$q_1,\ldots,q_5$. Output
\[
 (q_1,q_2+q_5,q_3,q_4+q_5q_3/q_1).
\]
Panel (b) of \cref{fig:mechanisms} illustrates the rank-one CUR
identity \cite[preprint, Theorem~2.2]{cur}. Choose $c_\alpha>0$ so that
$|sy_1|\ge c_\alpha$ on a set of mass at least $\alpha$.
For $N\ge 2/c_\alpha$ the rounded denominator has magnitude
at least $c_\alpha/2$, giving error $O_\alpha(N^{-1})$
(\mbox{\hyperref[sec:codes]{Section~\ref*{sec:codes}}}). Conversely discard
$|s|<c$ with probability less than $\alpha/2$. For fixed remaining
coordinates, the $y_1$ chord has at most $5(N-1)+1$ cells. On each,
the first output can be accurate to $e$ only on a subset of length
at most $2e/c$. Integrating over the bounded projections of the
balls gives $\alpha/2\lesssim_\alpha Ne$.

For affine decoding, bounded $Ne$ on a subsequence would give,
by \cref{sec:converse} and compactness, exact rank at most five.
The slices are $I_4$ and $J=J_2\oplus J_2$ with $J^2=0$ and
$\operatorname{rank}J=2$. In a five-term representation select
four terms of the identity slice with independent left factors
and nonzero coefficients. Define a diagonalizable $D$ on that
basis by the ratios of second to first coefficients. The remaining
term gives $J-D=pq^T$. Every nonzero-eigenvalue eigenvector of
$D$ belongs to $\spn\{p,Jp\}$ by the formula for $(J-\lambda I)^{-1}$.
This span then contains the images of $D$ and $J$. It must equal
the image of $J$, forcing $Jp=0$, a contradiction.
\par\ifdim\pagegoal<\dimexpr\pagetotal+9\baselineskip\relax\newpage\fi
\section{Applications and open problems}\label{sec:use}

A formula family with a controlled residual gives feasible rates
by \cref{cor:criterion}. A lower bound must cover every family
allowed at the same width. For an already specified set of
directions, solve the augmented least-squares problem with design
$[Z^T,\diag(2^{-b_i})]^T$ and right-hand side $[T,0]^T$.
Its residual norm is $Q_Z$. With $K=1+\sum_i(2^{b_i}-1)$,
\cref{prop:constants} and \mbox{\hyperref[lem:chord]{Lemma~\ref*{lem:chord}}} give the decision bounds
\begin{equation}\label{eq:decision}
 \frac{1}{\Gamma}\max\!\left\{\frac{Q_Z}{C_{\rm int}(m)},
          \frac{2\norm T_F}{\pi K}\right\}
 \le\IntE^Z\le\norm{F_*-T}_\infty\le\sqrt{m+1}\,Q_Z ,
\end{equation}
where $F_*$ uses $W_*$ with midpoints. A tolerance below the
lower bound excludes all affine interval schemes on those directions.
The upper bound supplies an implementation. Inside the gap the test
is inconclusive. For a scalar target at or above rank,
\cref{prop:scalar} and the singular values bound the optimum
over directions. For linearly independent first directions, \eqref{eq:angularmain} can
sharpen the exclusion for an exact representation. See \mbox{\hyperref[eq:angles]{Equation~\ref*{eq:angles}}}
when the representation has a residual or a direction is repeated.

The two converses suggest two open problems. Can one bound the
constant in the mean converse by a polynomial in the width for
general vector outputs and prescribed directions? Can one recover
the same termwise bounds from a fixed positive success probability
for arbitrary interval encoders? The midpoint proof uses the
integer structure of the codes, whereas the interval proof
integrates the error over the whole input domain.
\begingroup
\parfillskip=0pt plus .64\linewidth
\hyphenpenalty=400
\section*{Acknowledgments}
\addcontentsline{toc}{section}{Acknowledgments}
\label{sec:acknowledgments}
I am grateful to the teams at OpenAI and Anthropic for developing Codex and Claude.

\section*{Disclosure on AI Use}
\addcontentsline{toc}{section}{Disclosure on AI Use}
\label{sec:disclosure}
I directed the research and guided its development toward a unified theory of precision complexity.
I relied primarily on OpenAI Codex, including sessions with GPT-6.3 Astra, to develop the mathematical proofs.
I also used Codex for literature searches, critical review, computational experiments, figure preparation, and manuscript drafting.
I used Anthropic's Claude for a critical review of an earlier draft.
I assume full responsibility for all content, including the supplementary material.
\par\endgroup
\clearpage

\setcounter{section}{0}
\setcounter{equation}{0}
\setcounter{table}{0}
\setcounter{figure}{0}
\renewcommand{\thesection}{S\arabic{section}}
\renewcommand{\thetable}{S\arabic{table}}
\renewcommand{\thefigure}{S\arabic{figure}}
\numberwithin{equation}{section}
\renewcommand{\theHsection}{supp.\arabic{section}}
\renewcommand{\theHsubsection}{\theHsection.\arabic{subsection}}
\renewcommand{\theHequation}{\theHsection.\arabic{equation}}
\renewcommand{\theHtable}{supp.\arabic{table}}
\renewcommand{\theHfigure}{supp.\arabic{figure}}
\renewcommand{\theHsuppProp}{\theHsection.\arabic{suppProp}}
\renewcommand{\runhead}{Supplementary material\hspace{1.4em}\textit{\papertitle}}
\thispagestyle{plain}
\pdfbookmark[0]{Supplementary material}{guide}
\begin{center}
{\LARGE\bfseries Supplementary material\par}
\end{center}
\noindent\textbf{Proof guide.}
The first column links to the article. The last column locates the
corresponding argument or numerical data in this supplement.

\medskip
\noindent\begin{tabular}{@{}>{\raggedright\arraybackslash}p{.253\linewidth}@{\hspace{.02\linewidth}}>{\raggedright\arraybackslash}p{.46\linewidth}@{\hspace{.02\linewidth}}>{\raggedright\arraybackslash}p{.245\linewidth}@{}}
\toprule
Question & Check & Location\\
\midrule
\articlelink{shifts}{Bounded shifts} & Monotonicity at a fixed tolerance and polynomial extrapolation & \cref{sec:geometry}\\[4pt]
\articlelink{integerprice}{Integer prices} & Exact sign tests and periodic corrections to linear costs & Proposition~\ref{prop:lattice}\\[4pt]
\articlelink{matrixform}{Prescribed directions} & Primal and dual quadratics and finite menu verification & \cref{sec:fixedZ}\\[4pt]
\articlelink{midpointproof}{Midpoint success} & Defect span, integer normals and the unobserved directions & \cref{sec:midfraction}\\[4pt]
\articlelink{meanproof}{Arbitrary intervals} & Recovery without a threshold spacing or angle assumption & Proposition~\ref{thm:mean}\\[4pt]
\articlelink{scales}{Changing scales} & Derivative count, compact primitives and support exclusion & Lemmas~\ref{lem:extractgroup} and~\ref{lem:testmove}\\[4pt]
\articlelink{constants}{Uniform constants} & Angular derivatives, near-coincident nodes and dimension dependence & \cref{sec:meanbudget}\\[4pt]
\articlelink{prefix}{Finite costs} & Equality at nested optima and an attaining mask decomposition & \cref{sec:prefix,sec:pool}\\[4pt]
\articlelink{seven}{Seven products} & An attaining formula and a sharp limiting constant & \cref{sec:seven}\\[4pt]
\articlelink{spectral}{Interval lower bounds} & Conditional chords and quantization of singular components & \cref{sec:chords}\\[4pt]
\articlelink{taplaw}{Two taps} & Finite exclusion of cheaper formulas and explicit witnesses & \cref{sec:finitedual,sec:tapbounds}\\[4pt]
\articlelink{fibproof}{Equal ranks} & Two growing terms and the \articlelink{lossrates}{loss exponents} they force & \cref{sec:fibonacci}\\[4pt]
\articlelink{prices}{Linear prices} & The width-three lower and upper bounds for $W_4$ & \cref{sec:w4}\\[4pt]
\articlelink{septic}{Ordered products} & Two rate vectors for a septic and checks at all sites & Proposition~\ref{prop:septic} and \cref{sec:monomial}\\[4pt]
\articlelink{ranking}{Ordering by error} & A rational certificate for a mean-error reversal & \cref{sec:reversal}\\[4pt]
\articlelink{twomechanisms}{Changing the codes} & Interleaved thresholds and a missing product & \cref{sec:codes}\\[4pt]
\articlelink{observed}{Numerical evidence} & Spectral intervals, filter designs and sampling & \cref{sec:evidence}\\
\bottomrule
\end{tabular}

\bigskip
\noindent\textbf{Conventions.}
All logarithms used for bits have base two. Logarithmic input
coordinates and scalar densities use natural logarithms. The
default norm is Frobenius for coefficients and Euclidean for
outputs. A fixed budget allows zero terms. Comparisons of error
models refer to their separate infima. Unless stated otherwise,
constants may depend on fixed dimensions, target and width.
\clearpage
\section{Reading the bit law and fixing the measurements}\label{sec:scale}

\subsection{Feasibility at a finite scale}\label{sec:geometry}
Use Frobenius norms in the coefficient bases of the
\articlelink{transfer}{main theorem}. At width $m$ the circuit template
has finitely many free parameters. All affine work between products can
be combined into affine functions of inputs and preceding products.
Real quantifier elimination therefore applies, also to complex data in
real coordinates \cite{bpr}, by closure under projections and complements \cite[Theorem~1.1]{coste}. In the bilinear case constrain the two input
forms separately. In either case feasibility at a specified tolerance is
an existential statement about coefficients followed by a universal
statement about the admissible errors. This uses existence of a formula,
even if an optimum at some other bit vector is unattained.

Here are explicit constants for the \articlelink{shifts}{bounded shift argument}.
In each nonzero sign polynomial in tolerance $\eps$ and radii $\rad$,
collect identical powers and retain all coefficient signs. Choose $H\ge1$
so that $2^H$ exceeds the sum of absolute coefficients divided by the
smallest absolute nonzero coefficient in each polynomial. Take
$K=2H(1+J)$, where $J$ counts pairs in individual tests with different
$\rad$-exponents. The cell selection and the two bit shifts then hold
simultaneously for $L\ge H$. The exponent function
$g=\max_j\min_k c_{jk}\cdot\bits$ has Lipschitz constant
$M=\max_{jk}\norm{c_{jk}}_1$ in the maximum norm. The sign procedure
applies on each specialization of a semialgebraic family. The selected
cells depend only on vanishing and signs of the specialized coefficients.
The displacements can vary within a cell of that parameter partition.

For nonaffine $f$ in the nominal closure we obtain
\begin{equation}\label{eq:explicitbox}
 2^{-\max(H,KM)}\ \le\
 2^{g(\bits)}R_{\rm box}(\bits)
 \ \le\ \max\{2^H\norm f_F,I_m(K)\}.
\end{equation}
Indeed, for each attainable $L\ge H$ the shifted vector
$\bits+K\1$ has exponent at least $L$. Smaller $L$ give the other
term in the maximum on the left. Conversely, if $g(\bits)<H$ use the
zero output. Otherwise use the upper bit shift at $L=g(\bits)$
and enlarge the radii by $2^K$. One can take $I_m(K)=2^K$ for
bilinear programs by affine extrapolation along antipodal perturbations.
For circuits, put $n_i=2^{m-i}$. The degree in the error at site $i$
starts at one and at most doubles at each later product. Interpolating
at $n_i+1$ equally spaced points of $[-1,1]$ in each normalized error
coordinate gives
\[
 I_m(K)=\prod_{i=1}^m
     \frac{((1+2^K)n_i)^{n_i}}{n_i!}.
\]
Each Lagrange numerator on the complex disc is bounded by
$(1+2^K)^{n_i}$ and the sum of the reciprocal denominators is
$n_i^{n_i}/n_i!$. The two shifts also bound the absolute price error
for $L\ge H$ by $(K+1)\norm{\price}_1$ including integer rounding.
Obtaining the sign polynomials may be expensive. The finite
calculations in \cref{sec:prefix,sec:finitedual} bypass this step.

\paragraph{Relation to logarithmic limits.}
For the polyhedral limit see \cite[Theorem~3.11]{aless}
and \cite[preprint, Theorem~6.9]{jsy}. Vandame's
\cite[Theorem~7.72, p.~178]{vandame} metric lifting estimate goes from
valuations of a basic semialgebraic family over convergent generalized
Puiseux series to the specialized logarithmic image. At $t=2^L$
its $O(1/\log t)$ distance corresponds to $O(1)$ bits.
The estimate in the other direction in \cite[Theorem~6.14]{vandame}
uses signed tropical inequalities, whose solution set can be larger.
In our setting the upward property in bits permits both shifts at
the same tolerance.

\subsection{Integer prices and bounded periodic corrections}\label{sec:lattice}
For the \articlelink{integerprice}{integer price formula}, fix a nonaffine target
in the coefficient closure of the nominal outputs and the circuit or
bilinear model of the article. Let $\cB_L$ be the set of real
allocations at which some formula attains box error at most $2^{-L}$.
Write $\alpha(\price)=\min_{\rates\in\pr_m(f)}\price\cdot\rates$.

\begin{suppProp}[Integer precision]\label{prop:lattice}%
\addcontentsline{toc}{subsubsection}{Proposition~\thesuppProp. Integer precision}%
The feasible $(L,\bits)\in\Z_{\ge1}\times\Z_{\ge0}^m$ are the lattice
points of a finite union of rational polyhedra. For each fixed
$\price\ge0$, the integer minimum satisfies
\begin{equation}\label{eq:lattice}
 C_{\price}^{\rm int}(L)
 =\min_{\bits\in\cB_L\cap\Z_{\ge0}^m}\price\cdot\bits
 =L\alpha(\price)+\psi_{\price}(L)
\end{equation}
for all sufficiently large integers $L$, with a bounded periodic
function $\psi_{\price}$ on the integers. A single period works
for all prices, with possibly different onsets.
\end{suppProp}

\begin{proof}
After quantifier elimination as in \cref{sec:geometry}, each sign
test is the sign of a real sum
\[
 \sum_j c_j 2^{-\ell_j},\qquad
 \ell_j=a_j L+\nu_j\cdot\bits
\]
with integral exponents at integer arguments. Discard zero coefficients.
Order the exponents by linear comparisons. With at least two terms
choose an integer $H$ such that $2^H$ exceeds the sum of absolute
coefficients divided by the smallest nonzero absolute coefficient.
A gap $\ell_2-\ell_1\ge H$ gives the sign of $c_1$. Otherwise branch
on the finitely many gaps $k=0,\ldots,H-1$. Merge the first two terms
at exponent $\ell_1$ with coefficient $c_1+2^{-k}c_2$. Remove it
if zero, and recompute $H$ as needed. Each merge reduces the number
of terms. The empty sum gives sign zero. All branch conditions compare
integer linear forms with integers. Replacing strict comparisons by
weak ones shifted by one proves the first assertion, including ties.

Each nonempty polyhedron lies in the nonnegative orthant. By the
polyhedral decomposition into a bounded polytope and its recession
cone, its lattice points are finitely many seeds plus nonnegative
integer combinations of primitive integral rays $(d_i,v_i)$.
Indeed subtract the integer parts of the ray coefficients. The
remaining lattice point lies in the polyhedron and in a bounded set.
The converse follows by adding recession rays.

For minimization the rays with $d_i=0$ may be discarded since
prices are nonnegative. In a piece unbounded in $L$ choose a
remaining ray $*$ of smallest price per output bit
$\price\cdot v_i/d_i$. Replace $d_*$ copies of any other ray $i$
by $d_i$ copies of $*$ without increasing price or changing $L$.
Thus only finitely many remainders need be considered. For each
residue modulo $d_*$ the minimum in this piece is eventually affine
in $L$ or infeasible. Use a common multiple of all positive $d_i$
across the pieces. On each residue the minimum of the resulting
finite list of affine functions is eventually affine. The price
formula in the article and upward rounding by at most
$\norm{\price}_1$ in cost give $C_{\price}^{\rm int}(L)
=L\alpha(\price)+O(1)$, forcing slope $\alpha(\price)$ on every
residue. This argument also allows zero prices.
\end{proof}

For example the scalar predicate $2u^2\le 2^{-L}$ with $u=2^{-b}$
gives $b_{\min}=\ceil{(L+1)/2}$. Its correction to $L/2$ alternates
between $1/2$ and $1$. The proof uses feasibility of the original
box problem. A constant-factor comparison to another loss alone
does not imply periodicity for that loss.

\subsection{Prescribed product directions}\label{sec:fixedZ}
For a real bilinear target $T$ write $T(x,y)=T(x\otimes y)$, with
the second input index varying faster. On independent uniform balls
$B_d,B_k$, let
\begin{equation}\label{eq:step}
 F(x,y)=w_0+\sum_{i=1}^m w_i Q_i((a_i^Tx)(c_i^Ty)),\qquad
 \norm{a_i}_2=\norm{c_i}_2=1 .
\end{equation}
Each scalar $Q_i$ has at most $N_i=2^{b_i}$ intervals with
$b_i\ge1$ integral. $Q_i$ denotes a code and $Q_Z$ an optimized
quadratic error. Put $z_i=a_i\otimes c_i$, $Z=[z_i]$,
$\Delta=\diag(4^{-b_i})$, $G=I+Z\Delta^{-1}Z^T$ and
$H_Z=Z^TZ+\Delta$. For a decoder matrix $W$ put
$J(W)=\norm{T-WZ^T}_F^2+\tr(W\Delta W^T)$.
Completion of the square gives
\begin{align}
 W_*&=TZH_Z^{-1},\qquad
 J(W)=Q_Z^2+\norm{(W-W_*)H_Z^{1/2}}_F^2,\label{eq:fixedsquare}\\
 Q_Z^2&=\tr(TG^{-1}T^T)
 =\max_Y\{2\langle T,Y\rangle_F-\tr(YGY^T)\}.\label{eq:fixedtrace}
\end{align}
Indeed $I-ZH_Z^{-1}Z^T=G^{-1}$ by multiplication, and the
last maximum occurs at $Y=TG^{-1}$. Both inverses exist at every
finite bit vector, including repeated columns. The same quadratic
loss is the expected squared coefficient error for independent
inverted masks at odds $4^{-b_i}$ or for independent equiprobable
endpoint signs. These identities optimize the output coefficients
at fixed $Z$. They require no distribution for quantization noise.

For a scalar output row $B$ reshaped as a $d$ by $k$ matrix, the
corresponding $Q_Z$ is also
\begin{equation}\label{eq:rowdual}
 \max_M\left\{|\langle B,M\rangle_F|:
 \norm M_F^2+\sum_i N_i^2 |a_i^TMc_i|^2\le1\right\}
\end{equation}
by Cauchy--Schwarz in the $G$ metric. The square of the vector
value is the sum of these row optima squared.

\paragraph{A finite menu.}
At fixed $Z$, each $Y$ gives a lower bound for every assignment
in a set $\mathcal B$ by subtracting
$\max_{\bits\in\mathcal B}\sum_i4^{b_i}\norm{Yz_i}_2^2$
from $2\langle T,Y\rangle_F-\norm Y_F^2$. With integer costs
and independent per-site menus, keep the largest sum at each cost,
extending one site at a time. This computes the maximum under a cap.
Fixing an initial segment of choices leaves the same recursion.
A prefix-free set of such segments covering the affordable vectors,
one $Y$ per segment, and a feasible $W$ whose objective meets every
lower bound certify optimality. Singletons always permit equality by
\eqref{eq:fixedtrace}. A search can require exponentially many segments.

For rational raw columns $v_i$ with $h_i=v_i^Tv_i>0$, take
$z_i=v_i/\sqrt{h_i}$. With $V=[v_i]$, the rational optimizer
$U=TV(V^TV+\diag(h_i4^{-b_i}))^{-1}$ gives
$W_*=U\diag(\sqrt{h_i})$. Use $Y=T-UV^T$ and
$\norm{Yz_i}_2^2=\norm{Yv_i}_2^2/h_i$. Thus the primal value, each lower bound and the coverage of the
finite set can all be checked using rational arithmetic.
\section{Uniform accuracy and midpoint success}\label{sec:nearbudget}

\subsection{Uniform accuracy with arbitrary thresholds}
For the interval decoder \eqref{eq:step} write $\Gamma=\sqrt{(d+2)(k+2)}$.
At essential uniform error $e$, group sites with proportional products,
reversing the profile argument for opposite signs. At every nonzero
interior threshold a combined profile has jump of norm at most $2e$.
Indeed its level hypersurface is regular in the open balls.
No other group is constant on an open portion of it. For two common
nonzero levels, variation in $\ker a^T$ at fixed $y$ forces parallel
first directions, and variation in $\ker c^T$ forces parallel second
directions. A zero level for a second group cannot cover an open
portion since the two projections of the first hypersurface contain
open sets. Avoiding finitely many relatively closed sets of empty
interior leaves a crossing where only this group jumps. Take one-sided
limits from points satisfying the error bound.

Subtract the value at $0^+$ or $0^-$ separately on each half-axis.
On any open sign sector the removed parts plus the offset have norm
at most $e$, by shrinking the inputs to zero within that sector.
The remaining profile in a group $I$ has norm at most
$2e\sum_{i\in I}(N_i-1)$ almost everywhere. Project by
\[
 \mathcal L F=\Gamma^2\mathbb E[x\otimes y\otimes F(x,y)].
\]
The functions $\Gamma x_j y_l$ are orthonormal. Thus $\mathcal L$
fixes bilinear tensors, has $L^2$ operator norm at most $\Gamma$,
and by reflection sends each profile to its own product direction
times an output column. Split a combined column in proportion to the
$N_i$, correcting for orientation. The residual is at most $2\Gamma e$
and the columns have norms at most $2\Gamma eN_i$. This proves
\begin{equation}\label{eq:uniformbudget}
 Q_Z\le2\Gamma\sqrt{m+1}\,E_{{\rm int},\infty}^Z
\end{equation}
also for pointwise uniform error. An isolated threshold says little
about a mean error. Section~\ref{sec:intervals} supplies the missing argument.

\subsection{Accuracy on a positive fraction}\label{sec:midfraction}
Let $P_x,P_y$ project onto the spans of the two lists of measured directions, with ranks $p,l\le m$, and put $P=P_x\otimes P_y$. Suppose an affine
decoder of the nearest midpoint codes succeeds within $e$ with
probability at least $\alpha\in(0,1]$. For all $m\ge1$ and all
positive integer bit counts, put
\begin{equation}\label{eq:successbudget}
 L=\frac{128}{\alpha^2},\qquad
 B_m=6L\sqrt m\,(3Lm)^{m-1},\qquad
 A_m(\alpha)=m(2L+\sqrt m\,L B_m)+288\alpha^{-2}
                                      +\tfrac12\sqrt m\, B_m .
\end{equation}
Here $L$ counts differences. We show $Q_Z\le\Gamma A_m(\alpha)e$,
independently of target, decoder, directions and output dimension.

\paragraph{Short rank-one differences.}
Let $v_n$ be the volume of $B_n$ with $v_0=1$. If $U\subset B_n$ has relative volume $\ge\gamma>0$, some chord of
length $a$ parallel to any prescribed unit $v$ meets $U$ in a set $S$
of length $\ge\gamma(a+1/\sqrt{n+2})/2$. Indeed the parenthesis
integrates to at most $2v_n$ by \eqref{eq:volratio}. Pack translates
of $S$ as in the \articlelink{midpointproof}{packing proof} over $[0,1/\sqrt{n+2}]$ starting at
zero. At most $2/\gamma$ centers suffice, hence at most $4/\gamma$
differences for each $uv/\sqrt{n+2}$, $|u|\le1$.

A set of $y$ of relative measure $\ge\alpha/2$ has successful
$x$-fibers of relative measure $\ge\alpha/2$. Express $v/\sqrt{k+2}$
in $8/\alpha$ or fewer differences there, then $u/\sqrt{d+2}$
in at most $8/\alpha$ differences in each endpoint fiber. Thus
$z=u\otimes v/\Gamma$, $\norm u,\norm v\le1$, takes at most $L$
differences. Use measurable fibers by Fubini.
\paragraph{Eliminating cancellation.}
Use signed midpoint indices, so the code is $n$ with
$n-A(x\otimes y)\in[-1,0]^m$ and $A=\diag(N_i/2)Z^T$.
In index coordinates the new columns are $W_{:,i}=2w_i/N_i$ and the
offset is $w=w_0+\sum_i w_i/N_i$. For each test $z$, fix one
representation by successful differences. Summing the corresponding
code differences cancels both offsets, giving an integer $N(z)$ with
\[
 \norm{N(z)-Az}_\infty\le L,\qquad
 \norm{WN(z)-Tz}_2\le 2Le .
\]
The tests are closed under halving. If an integer vector $h$ annihilates
all defects $N(z)-2N(z/2)$ then the integer $h^TN(z)$ is divisible
by $2^a$ for every $a$, so it vanishes. A basis of the orthogonal
complement of the defect span can be taken integral by rational
elimination and clearing denominators. All lifts thus lie in the
defect span. Take $s$ basis
defects as columns of $U$, with entries $\le3L$ in magnitude and
image norms $\le6Le$. For $s>0$, $\det(U^TU)\ge1$ by integrality
and $\norm U_{\rm op}\le3Lm$, giving least singular value
$\ge(3Lm)^{1-s}$. Precompose $W$ with projection onto this span,
taking zero if $s=0$. Then $\norm{\widetilde W}_{\rm op}\le B_m e$
and $\norm{(\widetilde W A-T)z}_2\le(2L+\sqrt m\,L B_m)e$ since
$\widetilde W N(z)=WN(z)$. For $V=\widetilde W\diag(N_i/2)$,
testing on $pl$ basis products of the measured spans gives
\[
 \norm{(VZ^T-T)P}_F\le m\Gamma(2L+\sqrt m\,LB_m)e,\qquad
 \norm{V\Delta^{1/2}}_F\le\tfrac12\sqrt m\,B_m e.
\]
\paragraph{Unobserved components on a successful set.}
Let $P_1$ be any orthogonal projection on $\R^n$ and let $A\ne0$
be a linear map with $AP_1=0$. For uniform $X$ in the unit ball,
any measurable function $a$ of $P_1X$ and any $t\ge0$,
\begin{equation}\label{eq:shiftedball}
 \mathbb P\{\norm{AX-a(P_1X)}_2\le t\norm A_F\}
                              \le 6t\sqrt{n+2}.
\end{equation}
In singular coordinates assign each nonzero singular value weight
$\sigma_j^2/\norm A_F^2$. On this event at least $3/4$ of the weight
has $|v_j^TX-u_j^Ta(P_1X)/\sigma_j|\le2t$, since the weighted mean
square is $\le t^2$. Each $v_j$ is in $\ker P_1$, so slicing gives
probability at most $4t v_{n-1}/v_n$ for each interval. Average
and use \eqref{eq:volratio}.

Write $P=P_x\otimes P_y$, $R=T((I-P_x)\otimes I)$. If $R\ne0$,
\eqref{eq:shiftedball} for $y\mapsto R_y$ with zero projection gives
$\mathbb P(\norm{R_y}_F\le t\norm R_F/\sqrt{k+2})\le6t$.
Outside this event subtract $T(P_xx,y)$ from the decoder
and apply \eqref{eq:shiftedball} to $A=R_y$. Thus
$\alpha\le6t+6\Gamma e/(t\norm R_F)$. Setting $t=\alpha/12$ gives
$\norm R_F\le144\Gamma e/\alpha^2$. Including the other leg gives
$\norm{T(I-P)}_F\le288\Gamma e/\alpha^2$. Combine in $J(V)$ to
obtain \eqref{eq:successbudget}, of degree $2m+2$ in $\alpha^{-1}$.

\paragraph{One final binary rounding.}
The index proof also explains the restriction to product observations.
Suppose the decoder receives integer indices within $H\ge1$ of affine
functions with linear rows $\lambda_i z_i^T$, $|\lambda_i|\le HN_i$,
on a successful set of mass $\alpha'$. The lifted difference errors are
at most $2LH$ and the defect entries at most $6LH$. With
$L=128/(\alpha')^2$ and $B=6L\sqrt m(6LHm)^{m-1}$ the preceding proof gives
\[
 Q_Z\le\Gamma e\big(m(2L+2\sqrt m\,LHB)+288/(\alpha')^2+\sqrt m\,HB\big).
\]
For example take one positive gain per scalar product, followed by one
rounding to nearest in binary with $b_i$ significand bits including the
leading bit, unbounded exponents or gradual underflow and finite
saturation. Only significand bits are charged. Put
$\delta=\alpha/(4m(\sqrt{d+2}+\sqrt{k+2}))$. Discard inputs where a
normalized form has magnitude below $\delta$. By \eqref{eq:volratio}
this costs at most $\alpha/4$ in mass. Select the most frequent pattern
of negative saturation, positive saturation and in-range sites within
the remaining successes. It suffices to use
$\alpha'=\alpha/(2\cdot3^m)$. Absorb each saturated constant in the offset.

At a remaining in-range site with gain $g_i$ the unrounded magnitude
is in $[g_i\delta^2,g_i]$. Take $2^{q_i}$ the largest power of two
at most $g_i\delta^2$, raised to the smallest normal if necessary.
Nested binary spacings make the output a multiple of
$2^{q_i+1-b_i}$, with absolute error at most
$2^{-b_i}\max(g_i,2^{q_i})$. Division by this spacing gives admissible
integer indices with $H=\delta^{-2}$. In the forward direction a
gain equal to the smallest normal, or unit gain for unbounded exponents,
gives error at most $2^{-b_i}$ after rescaling. This observation
does not charge the gain, exponents or input conversions.
\par\ifdim\pagetotal>.8\textheight\clearpage\fi
\section{Recovery from arbitrary intervals}
\label{sec:intervals}
The proof has two estimates. Group extraction limits radial differentiation.
Moment matching changes the test scale at a cost controlled by that derivative
count. Only the last step uses the number of intervals. Set $r=\max(m,2)$ and $q=2r$.

We strengthen the \articlelink{meanproof}{article's converse} by also controlling the recovered columns by the variation of the original profiles.
\begin{suppProp}[Recovery from mean error]\label{thm:mean}%
\addcontentsline{toc}{subsection}{Proposition~\thesuppProp. Recovery from mean error}%
For $F$ in \eqref{eq:step} allow arbitrary thresholds and values. For
$e=\norm{F-T}_{L^1}$ on the balls and $V_i$ the total variation of $w_i Q_i$
on $[-1/2,1/2]$, there exist vectors $v_i$ with
\begin{equation}\label{eq:recovermean}
 \left\|T-\sum_i a_i\otimes c_i\otimes v_i\right\|_F\lesssim e,
 \qquad \norm{v_i}\lesssim\min\{N_i e,V_i\}.
\end{equation}
The constants depend only on the dimensions and $m$.
\end{suppProp}

\paragraph{Scalar duality.}
Work coordinatewise, absorbing weights into $Q_i$ and zero directions
into the offset. For $e=0$, continuity and the finite range of $F$
give $T=0$. Otherwise write $T(x,y)=x^TBy$, $\mu_i=a_i^TMc_i$.
We prove
\begin{equation}\label{eq:dualstep}
  |\langle B,M\rangle_F|\lesssim e\qquad\text{if}\qquad
  \norm{M}_F+\sum_i|\mu_i|\min(N_i,V_i/e)\le1 .
\end{equation}
The left side of the constraint is the support function of the
Minkowski sum of the Frobenius unit ball and the segments with
endpoints $\pm\min(N_i,V_i/e)a_ic_i^T$. Apply separation to each
coordinate and stack the resulting rows to obtain
\eqref{eq:recovermean}. The full error and variation bound the
corresponding quantities in each coordinate.

\paragraph{Local coordinates.}
Write $x=\exp(t)v(\xi)$, $v(\xi)=v_0+\xi$, $\xi\perp v_0$,
$-2<t<-1$, with $u=(\xi,y)$ near $u_0=(0,y_0)$, $\norm{v_0}=1$,
$\norm{y_0}=1/2$. Maximize the smallest absolute projection of each
center on its list of input directions. The maximum is positive
(hyperplane avoidance) and continuous on the compact space of lists.
A uniform patch therefore gives
\[
 g_i=(a_i^Tv(\xi))(c_i^Ty),\qquad f_i=\log|g_i/g_i(u_0)|,\qquad
 |g_i|\gtrsim1,\quad |\exp(t)g_i|<1/2 .
\]
Coordinates and inverses have bounded fixed-order derivatives.
Each profile jumps on at most $N_i-1$ graphs $t+f_i(u)=\mathrm{const}$
up to null sets. Let $\delta_{ij}$ be the larger of the two operator
distances between line projectors. This metric is comparable to the
maximum distance between unit representatives up to signs, so
\begin{equation}\label{eq:ang}
 \norm{f_i-f_j}_{C^q}\lesssim \delta_{ij},\qquad
 \big||\mu_i|-|\mu_j|\big|\le C_0\delta_{ij}
\end{equation}
with $C_0\ge1$. Moreover $f_i(u_0)=0$.

For $C\subseteq C'_0=\{i:\mu_i\ne0\}$ put
\[
 G_C=\sum_{i\in C}(\mu_i/g_i)Q_i(\exp(t)g_i),\qquad
 P_M=\sum_{j,l}M_{jl}\partial_{x_j}\partial_{y_l}.
\]
Then $\partial_t^2G_{C'_0}=\exp(t)P_M F$. Indeed at $z=\exp(t)g_i$
each profile contributes $\mu_i(Q_i'(z)+zQ_i''(z))$ to $P_M F$.
All distributional identities follow by smoothing on the line,
since $z$ is a submersion. Use measure $dt\,du$,
a uniform shift $b\in[-1.55,-1.45]$ and
smooth nonnegative unit-mass bumps $\chi$ in the patch and $\rho$
in $(-1/20,1/20)$. Integrating twice by parts with the smooth
volume factor gives
\begin{equation}\label{eq:firsttest}
  \langle G_{C_0'},\chi(u)\rho''(t-b)\rangle
       =\langle B,M\rangle_F\int\exp(t)\rho(t-b)\,dt+O(e).
\end{equation}
The integral is bounded below. This suffices if $C'_0$ is empty.

\paragraph{Tree of directions.}
Start at $H=1$. In $C$ let $\delta$ be the diameter,
$\kappa=\max_C|\mu_i|$. For $\delta\le\kappa/(2C_0)$ stop with
$h=\min(H,\kappa)$. Otherwise set $h=\delta$ and split by edges
shorter than $\delta/(2m)$. Components have diameter at most
$\delta/2$ and inherit scale $h$. Consequently
\begin{equation}\label{eq:scales}
   0<h\le H\le1,\qquad
   \delta\le H,\quad \delta+\kappa\lesssim h,\qquad
   \operatorname{dist}(C,C^c)\gtrsim H ,
\end{equation}
with complement among active sites, vacuous at the root.
Indeed a splitting parent has $\kappa<2C_0h$, and earlier separations
persist. Leaves have $|\mu_i|\ge\kappa/2$. There are at most $m$ levels. See the \articlelink{scales}{group and test diagram} in the article.

\begin{suppLemma}[Extracting a group]\label{lem:extractgroup}%
\addcontentsline{toc}{subsection}{Lemma~\thesuppProp. Extracting a group}%
Let $P(D)=\prod_{j=0}^{r-1}(D-j)^2$.
For $c\in C$ use $s=t+f_c(u)$, keeping $u$. A differential operator $\mathcal
D_C$ of order at most $q$ satisfies
\begin{equation}\label{eq:extractcluster}
           P(\partial_s)G_C=\mathcal D_C(F-T).
\end{equation}
In $(s,u)$ coordinates every term of the operator or its formal adjoint for
$ds\,du$ has, for some $0\le j\le m-1$, a factor $H^{-j}$. After its removal
the number of $s$ derivatives and coefficient size are bounded by $q-j-1$ and
$O(1)$, or by $q-j$ and $O(h)$, respectively.
\end{suppLemma}

\begin{proof}
We combine directional differentiation for ridge sums
\cite[pp.~6 and 21]{ridgepaper} with interpolation on groups.
Choose bounded $v',w'$ such that
\[
 \zeta_i=\frac{a_i^Tv'}{a_i^Tv(\xi)}+\frac{c_i^Tw'}{c_i^Ty},
 \qquad |\zeta_i-\zeta_j|\asymp\delta_{ij},\qquad
 \norm{\zeta_i-\zeta_j}_{C^q}\lesssim\delta_{ij}.
\]
At the center the normalized forms have comparable distances by
projection off the other line and the denominator bounds. Apply
hyperplane avoidance to their normalized nonzero differences.
The derivative bounds follow by smoothness in the directions and
extend separation to a uniformly smaller patch.

For $z_i=(\zeta_i-\zeta_c)/H$ put
$A(z)=\prod_{i\in C}(z-z_i)$,
$D(z)=\prod_{i\in C'_0\setminus C}(1-z/z_i)$.
Their coefficients are bounded in $C^q$ since outside nodes satisfy
$|z_i|\gtrsim1$ with derivatives $O(|z_i|)$. Multiplication by $D$
modulo $A$ has determinant $\prod_{i\in C}D(z_i)$, by evaluation
then continuity at coincident nodes. It stays away from zero by
separation and boundedness of inside nodes (remote factors tend
to one). Thus $D$ times its inverse representative of degree
$<|C|$ interpolates the indicator of $C$ with bounded $C^q$
coefficients and degree at most $m-1$. Call the polynomial $L$.

Contract $r$ derivatives per input with vectors $U_\ell,V_\ell$.
The $i$th contribution is
\begin{equation}\label{eq:falling}
 \prod_{\ell=1}^r
     \frac{a_i^T U_\ell}{a_i^T x}
     \frac{c_i^T V_\ell}{c_i^T y}
     \ P(\partial_t)Q_i(\exp(t)g_i).
\end{equation}
Indeed each group of $r$ derivatives gives a falling factorial
of the logarithmic derivative. The vector coefficients are
contracted \emph{after} differentiation. Reserve one slot on
each side for contraction with $M$, giving $\mu_i/(\exp(t)g_i)$.
For a power $z_i^j$ in $L$, expand its numerator into $j$ factors,
each using one of the remaining slots. The two possible vectors
are
\[
 U=\exp(t)v'-x\,\frac{a_c^Tv'}{a_c^Tv(\xi)},\qquad
 V=w'-y\,\frac{c_c^Tw'}{c_c^T y}.
\]
Their two ratios in \eqref{eq:falling} sum to $\zeta_i-\zeta_c$.
Each vector is tangent to the central phase, since
$a_c^T U=c_c^T V=0$. There are enough slots and every unused one
can be filled with $x$ or $y$ to give a unit ratio. Multiply by
$\exp(t)$ and combine according to $L$. This proves
\eqref{eq:extractcluster} since the derivatives annihilate $T$
and the constant offset.

Expand in orthonormal bases starting with $a_c,c_c$. Other basis
directions differentiate only in $u$ since
$s=\log|(a_c^Tx)(c_c^Ty)/g_c(u_0)|$. The $j$ tangent slots lose
$j$ radial derivatives. Contracting $M$ loses another or contributes
$\mu_c=O(h)$. After factoring out $H^{-j}$ the other coefficients
have bounded derivatives. Expansion and passage to the adjoint
cannot increase radial order.
\end{proof}

\paragraph{Changing the test scale.}
At the root change variables to $s=t+f_c(u)$ in \eqref{eq:firsttest}. In each group's coordinates take
an incoming test $\omega$ supported in the angular patch and
$|s-b'|\le CH$, $b'=b+\mathrm{const}$, satisfying
\begin{equation}\label{eq:incoming}
       \int \omega(s,u)\,ds=0,\qquad
       |\partial_u^\nu\omega(s,u)|\lesssim H^{-2}
                      \quad (|\nu|\le q)
\end{equation}
at fixed $s$. These conditions hold at the root.
\begin{suppLemma}[Transferring a test]\label{lem:testmove}%
\addcontentsline{toc}{subsection}{Lemma~\thesuppProp. Transferring a test}%
For distinct fixed small real $\lambda_1,\ldots,\lambda_{q-1}$ and
sufficiently small fixed $\tau>0$, replace the incoming test by
\begin{equation}\label{eq:outgoing}
   \omega'=\sum_{j=1}^{q-1} d_j(u)
                \psi_{\tau h}'(s-b'-\lambda_j H),\qquad
   \psi_l(z)=l^{-1}\psi(z/l),
\end{equation}
where $\psi$ is a smooth nonnegative bump of integral one supported in
$(-1,1)$. The coefficients have uniformly bounded derivatives through order
$q$, with support in the original angular patch, and
\begin{equation}\label{eq:testchange}
       \mathbb E_b\big|\langle G_C,\omega-\omega'\rangle\big|
                                  \lesssim e .
\end{equation}
All tests are taken with support in the coordinate patch.
\end{suppLemma}

\begin{proof}
Match the moments of $\omega$ against $\ker P(\partial_s)$ at each
$u$. The constant moment vanishes. In $v=(s-b')/H$ the derivatives
of the kernel functions span the order-$(q-1)$ space with roots zero
once and $jH$ twice for $1\le j<r$. Normalize the first $q-1$ initial
derivatives to the coordinate vectors. The resulting basis is smooth
through $H=0$ by the matrix exponential.

A nonzero solution has at most $q-2$ distinct zeros by dividing out
a real exponential and applying Rolle inductively \cite[Sec.~5]{bern}.
Evaluation at the $\lambda_j$ is uniformly invertible on $0\le H\le1$
by compactness, even after averaging on bumps of radius $\tau h/H$
for small $\tau$. Use primitives in $s$ vanishing at $b'$. They are
$O(H)$ on the incoming support, so \eqref{eq:incoming} bounds their
pairings and angular derivatives by $O(1)$. Their pairings with the
outgoing derivative bumps give minus the averaged evaluation matrix,
proving the claims on $d_j$.

Here is a direct inversion that keeps the radial derivative count
visible. List the $q$ roots with multiplicities by $a_j=\floor{(j-1)/2}$. Set $U_0=\omega-\omega'$ and
\[
 U_j(s,u)=\int_{-\infty}^{s}\exp(-a_j(s-v))\,U_{j-1}(v,u)\,dv
       \quad(1\le j\le q).
\]
All these functions have support in the same interval $I$ of
length $O(H)$ containing both supports. Indeed the transform
$\int \exp(zs)U_0(s,u)\,ds$ vanishes at each root twice by the
moment conditions. If the transform of $U_{j-1}$ vanishes at
$a_j$, the integral defining $U_j$ vanishes beyond $I$.
Integration by parts then divides the old transform by $a_j-z$,
leaving the required zeros for the remaining steps. This proves
the support assertion by induction. Since $q$ is even,
$P(-\partial_s)\Psi=U_0$ for $\Psi=U_q$.

Let $I'$ be the union of the $q-1$ outgoing intervals of radius
$\tau h$. Integrating the incoming test once from the left gives
a primitive of size $O(H^{-1})$, supported on $I$ by zero mass.
The other primitives are the bumps themselves. Consequently
$\norm{U_1}_{L^1(ds)}=O(1)$ and
$|U_1|\lesssim H^{-1}\1_I+h^{-1}\1_{I'}$. These bounds hold for
its angular derivatives through order $q$ as well. The next
integration gives $U_2=O(1)$, and each subsequent one costs $O(H)$
since the kernels have magnitude at most one. Differentiate by
$\partial_s U_j=U_{j-1}-a_j U_j$. For $l+|\nu|\le q$ this yields
\begin{equation}\label{eq:testsize}
 |\partial_s^l\partial_u^\nu\Psi|\lesssim
 \begin{cases}
 H^{q-2-l}\1_I & l\le q-2,\\
 H^{-1}\1_I+h^{-1}\1_{I'} & l=q-1,\\
 H^{-2}\1_I+h^{-2}\1_{I'} & l=q .
 \end{cases}
\end{equation}
Only the last two orders can reach $U_1$ and only the last reaches
$U_0$. This is the reason for matching the constant moment separately.

By Lemma~\ref{lem:extractgroup} the change is
$\langle F-T,\mathcal D_C^*\Psi\rangle$. The adjoint is bounded by
$O(H^{-1}\1_I+h^{-1}\1_{I'})$. At $j=0$ the top derivative carries
$h$. For $j\ge1$ the lower orders cost $O(H^{-j}H^{j-1})$.
The extra derivative costs $O(H^{-j}hH^{j-2})$ for $j\ge2$ and
uses $(h/H)(H^{-1}\1_I+h^{-1}\1_{I'})$ for $j=1$. All intervals
translate at unit speed, so the pointwise mean is bounded. Apply
Fubini and the coordinate bounds for \eqref{eq:testchange}.
\end{proof}

\begin{proof}[Completion of the proof of Proposition~\ref{thm:mean}]
Pass each outgoing bump to each child, summing the child profiles.
The change $f_{c'}-f_c$ of radial coordinate is $O(h)$ in $C^q$
by \eqref{eq:ang}, so the derivative bump obeys \eqref{eq:incoming}
at the new scale. Centers shift by $\lambda_jH$. With at most $m$
levels, choose the shifts, angular radius and support sizes small
enough to stay in the patch, using $f_i(u_0)=0$. The bounded number
of changes costs $O(e)$ in mean by \eqref{eq:testchange}.

At leaves first take $N_i e\le V_i$. In leaf coordinates each graph
varies by $O(\varepsilon_0 h)$ on angular radius $\varepsilon_0$
by \eqref{eq:ang} and \eqref{eq:scales}. Intersection with one terminal bump
excludes shifts of length $O((\tau+\varepsilon_0)h)$. Since
$h\le\kappa\le2|\mu_i|$ and $\sum_{N_i e\le V_i} N_i|\mu_i|\le1$,
small fixed radii leave at least half the shifts. Only the direction
bounds and number of bumps enter this choice, made before estimating
\eqref{eq:testchange}. These profiles pair to zero on each remaining
bump by radial constancy.

For $V_i<N_i e$ integrate by parts once. At fixed $u$ a translated
unit-mass bump has bounded average at any jump. Only $[-1/2,1/2]$
is sampled, and $d_j,1/g_i$ are bounded, so these contributions
average $O(\sum_{V_i<N_i e}|\mu_i|V_i)=O(e)$. Restricting all
means costs at most a factor two. Now \eqref{eq:firsttest} gives
\eqref{eq:dualstep}. Separation gives the stated columns. Zero error is covered by
the constant finite-range case at the start of the proof.
\end{proof}
\subsection{An explicit bound for the mean-error converse}\label{sec:meanbudget}

In the notation of \cref{sec:fixedZ} let $\Gamma=\sqrt{(d+2)(k+2)}$,
$r=\max(2,m)$, $q=2r$, $\Lambda=4096(m+1)$ and
$C_{\rm int}(m)=\Lambda^{256q^2}$ for $m\ge1$.
For $e=\mathbb E\norm{F-T}_2$ with arbitrary levels in \eqref{eq:step}
we prove the \articlelink{constants}{article's mean bound}
\begin{equation}\label{eq:meanbound}
                  Q_Z\le C_{\rm int}(m)\Gamma e .
\end{equation}
We track the interval part of Proposition~\ref{thm:mean} without dependence
on the output dimension, rank or nonzero angle gaps.
\paragraph{Reduction to at most $m$ variables per input.}
Let $v_n$ be the volume of the real unit ball in dimension $n$, with
$v_0=1$. For $X$ uniform in that ball, $c_n=\mathbb E|X_1|$ satisfies
\begin{equation}\label{eq:volratio}
 \frac{v_{n-1}}{v_n}=\frac{n+1}{2}c_n,\qquad
 \sqrt{\frac{2}{\pi(n+2)}}\le c_n\le\frac1{\sqrt{n+2}} .
\end{equation}
Slicing gives the identity and the second moment gives the upper bound.
For the lower bound write $c_n=\Gamma_{\rm E}(t)/
(\sqrt\pi\,\Gamma_{\rm E}(t+1/2))$ with $t=(n+2)/2$ and Euler's
gamma function $\Gamma_{\rm E}$. Cauchy--Schwarz in its defining
integral gives $\Gamma_{\rm E}(t+1/2)^2\le
\Gamma_{\rm E}(t)\Gamma_{\rm E}(t+1)$. Concavity of square root
in the normalized squared singular values gives
$\mathbb E\norm{AX}_2\ge c_n\norm A_F$. Apply on both legs and
use the exact second moment for the upper bound,
\begin{equation}\label{eq:ballmeans}
 \frac{2\norm T_F}{\pi\Gamma}\le c_dc_k\norm T_F
 \le\mathbb E\norm{T(x,y)}_2\le\frac{\norm T_F}{\Gamma}.
\end{equation}
Let $P$ project onto the tensor product of the two measured spans,
of dimensions $p,l\le m$. Conditioning on the two projections
replaces $T$ by $TP$ and fixes the codes. Jensen gives mean error
at most $e$ for $TP$, hence $\norm{T(I-P)}_F\le6\Gamma e$.
The first projection, scaled by $\sqrt{d+2}$, has density on $B_p$
\[
 \frac{v_{d-p}}{v_d(d+2)^{p/2}}
 \left(1-\frac{\norm u^2}{d+2}\right)^{(d-p)/2}
 \ge\tfrac12(8\sqrt p)^{-p}.
\]
Use $v_{n-1}/v_n\ge\sqrt{n+2}/8$ from \eqref{eq:volratio},
$(d-p+3)/(d+2)\ge1/p$, and Bernoulli's inequality for $d-p\ge2$
(directly otherwise). Scale both legs, absorbing $1/\Gamma$ into
the profiles. For $TP/\Gamma$ on these smaller balls the Lebesgue
integral of Euclidean error is at most $\Lambda^{2m}e$.

For one row $x^TBy$ denote its integrated absolute error by $e_0$.
By \eqref{eq:rowdual} its contribution in norm is the supremum
of $|\langle B,M\rangle_F|$ subject to
\begin{equation}\label{eq:markweight}
 \norm M_F^2+\sum_i N_i^2|\mu_i|^2\le1,\qquad \mu_i=a_i^TMc_i .
\end{equation}
In particular $\sum_iN_i|\mu_i|\le\sqrt m$. We bound the supremum
by $\Lambda^{170q^2}e_0$.

\paragraph{Uniform charts and group extraction.}
In \cref{sec:intervals} take an angular cube of radius
$\eta=\Lambda^{-12q}$ in maximum norm and set $\tau=\Lambda^{-8q}$.
All center projections can exceed $\Lambda^{-2}$ in magnitude.
Draw from the two unit balls, normalize and halve the second.
The slab probability for half-width $a$ is at most $a\sqrt{n+2}$
by \eqref{eq:volratio}, so a union bound suffices. Pairs
$(a_i/(a_i^Tv_0),c_i/(c_i^Ty_0))$ have distances $\ge\delta_{ij}$
by projection off the other lines. The same slab bound for the
$<m^2$ normalized nonzero differences in dimension $p+l$ gives
a unit $(v',w')$ with all absolute pairings $\ge\Lambda^{-3}$.
For estimates allow complex angular coordinates in the polydisc
of radius $2\Lambda^{-20}$ about $u_0$. Use the analytic logarithm
of each ratio of a linear form to its value at the center.
All denominators have magnitude at least $\Lambda^{-2}/2$.
After choosing signs, corresponding unit representatives are at
distance at most $2\delta_{ij}$. Subtracting the two normalized
forms bounds the difference by $\Lambda^5\delta_{ij}$. Their
derivatives are negatives of tensor squares of normalized forms,
so the derivative differences are at most $\Lambda^8\delta_{ij}$
per coordinate. Hence for the $\zeta_i$ of Lemma~\ref{lem:extractgroup},
\[
 \Lambda^{-4}\delta_{ij}\le|\zeta_i-\zeta_j|\le\Lambda^6\delta_{ij},
 \qquad |f_i-f_j|\le\Lambda^6\delta_{ij}\norm{u-u_0}_\infty .
\]
For a single $f_i$ the last bound holds with $\delta_{ij}$ replaced
by one. Use $C_0=4$ in \eqref{eq:ang} for the differences of
$|\mu_i|$. The tree then satisfies $\delta\le h$, $\kappa\le8h$
and outsider distance at least $H/(2m)$, also when $h=H$ at a leaf.

Order the nodes $z_i=(\zeta_i-\zeta_c)/H$ of
Lemma~\ref{lem:extractgroup} inside first. For inside $i$ and outside $j$,
$|z_i|\le\Lambda^6$ and $|z_j-z_i|\ge\Lambda^{-12}(1+|z_j|)$,
by separation for $|z_j|\le2\Lambda^6$ and subtraction otherwise.
In the Newton interpolation of the group indicator
a divided difference of positive order within either part vanishes.
For a block $i,\ldots,j$ crossing the boundary, the recursion gives
\[
  |[z_i,\ldots,z_j]|\le
  (2\Lambda^{12})^{j-i}
  \prod_{\substack{i\le a\le j\\a\ {\rm outside}}}(1+|z_a|)^{-1}.
\]
Indeed division by $z_j-z_i$ supplies the factor for the last
outsider. The other factors persist from the preceding differences.
Thus the coefficient sum in absolute value of the Newton polynomial
is at most $\Lambda^{22q}$, since each factor $z-z_a$ costs at most
$1+|z_a|$. The recursion uses no internal division, so continuity
covers repetitions. The coefficients are analytic on the polydisc.

In Lemma~\ref{lem:extractgroup} one may bound the sum of the absolute
coefficients of the adjoint, after extracting the indicated
$H^{-j}$ and the additional $h$ in the top radial terms, by
$\Lambda^{100q}$. For detail, center a complex polydisc of radius
$\Lambda^{-20}$ at any real point of the tests in $(s,u)$.
Here $t=s-f_c(u)$ and $|\exp(\pm t)|\le10$. In \eqref{eq:falling}
all entries of $U,V,x,y$ have modulus at most $\Lambda^5$.
Expanding the $j$ binary choices and the $q$ slots costs at most
$2^q(2m)^q$ terms per power. The central pair from $M$ has magnitude
at most $8h$. Before differentiation the coefficient sum, with
the indicated factors removed, is at most $\Lambda^{40q}$.
Each Cartesian derivative in the new coordinates is a vector
field with at most $2m$ coefficients of modulus at most $\Lambda^5$.
Indeed $\nabla_x s=a_c/(a_c^Tx)$, $\nabla_y s=c_c/(c_c^Ty)$ and
$\xi=x/(v_0^T x)-v_0$. Each adjoint divergence multiplies the
coefficient sum by at most
\[
      2m\Lambda^5(1+2q\Lambda^{20})\le\Lambda^{29}
\]
by shrinking the radii by $\Lambda^{-20}/(2q)$ and using Cauchy's
derivative estimate. The radial derivative count is unchanged
from Lemma~\ref{lem:extractgroup}. The same bound covers the initial
two-derivative operator $\exp(t)P_M$.

\paragraph{Moment matching without an inverse condition number.}
Take $\lambda=1/(128q^2)$ and $\lambda_j=j\lambda$ for $1\le j<q$.
Choose a nonnegative smooth probability bump $\psi$ on $(-1,1)$
with $\norm{\psi^{(i)}}_\infty\le\Lambda^{i+1}$ for $0\le i\le q+2$.
Convolve $q+4$ normalized boxes of radius $1/(2(q+4))$ with a
smooth probability bump on $(-1/2,1/2)$. Differentiate distinct
boxes, each at cost $2(q+4)$ in total variation, and keep one
undifferentiated box for the supremum. In \eqref{eq:firsttest} take
$\rho=\psi_{1/32}$ and take $\chi$ to be the product of angular
bumps of radius $\eta$ about $u_0$.

For angular functions use the submultiplicative norm
\[
  [a]_*=\sum_{|\nu|\le q}\frac{\omega_0^{|\nu|}}{\nu!}
                  \norm{\partial_u^\nu a}_\infty,\qquad
  \omega_0=\Lambda^{-30q}.
\]
Write $[a]_+$ for the sum with the constant term omitted.
At fixed $s$ let the incoming test have $[\omega]_* \le YH^{-2}$,
support $|s-b'|\le H$ and zero integral in $s$.
The initial value $Y=\Lambda^{16q^2}$ suffices. Indeed
$[\chi]_*\le(2\Lambda/\eta)^{p+l-1}$. Cauchy's estimate gives
$[f_i-f_j]_+\le\Lambda^{25}\omega_0\delta_{ij}$, and the same
bound with unit distance for a single $f_i$. To see the sum over
orders, bound its degree-$a$ part by
$\delta_{ij}\sum_{|\nu|=a}(\Lambda^{20}\omega_0)^a$
using the polydisc bounds above. Taylor expansion through order
$q$ gives
$[\psi^{(i)}\circ f]_*\le2\Lambda^{i+1}$ for $i\le2$ if
$[f]_+\le1/(2\Lambda)$. Apply this with the rescaled phase in
$\rho''$.

For a complex parameter $z$ define
\[
  A(z)=\int\omega(s,u)\int_0^{s-b'}\exp(zv/H)\,dv\,ds,\qquad
  J(z)=\int\psi(v)\exp(z\tau hv/H)\,dv.
\]
For the outgoing test in \eqref{eq:outgoing} the corresponding
first expression is $-J(z)\sum_{j=1}^{q-1}d_j\exp(j\lambda z)$.
Match these analytic functions at $0$ once and at
$H,2H,\ldots,(r-1)H$ twice. Together with the zero integral these
are precisely the moments in Lemma~\ref{lem:testmove}. At zero the
primitive is $s-b'$, and at a nonzero node the value and derivative
supply the exponential and its linear multiple modulo constants.

With $w=\exp(\lambda z)$ interpolate
\begin{equation}\label{eq:momentdisk}
        -\frac{A((\log w)/\lambda)}
               {wJ((\log w)/\lambda)}
       \quad\text{by}\quad \sum_{j=1}^{q-1}d_j w^{j-1}
\end{equation}
at the corresponding nodes with multiplicities. The nodes lie
within $1/(64q)$ of one. On $|w-1|\le1/(32q)$ one has $|z|\le8q$,
$|J-1|\le\exp(8q\tau)-1<1/2$, and $[A(z)]_*\le2Y\exp(8q)$.
The contour formula on this circle bounds the divided difference on
$j$ nodes by $8Y\exp(8q)(64q)^j$ in angular norm, using one factor
of inverse distance per node, also with multiplicity. Expanding
Newton products gives $\sum_j[d_j]_*\le\Lambda^{10q}Y$.
When passing to a child the shift of the phase in units of $\tau h$
has positive-order norm at most
$\Lambda^{25}\omega_0/\tau\le1/(2\Lambda)$ because
$\delta_{cc'}\le h$. The bound for the outgoing derivative bump
is $2\Lambda^2(\tau h)^{-2}$. Thus $Y$ is multiplied by at most
$\Lambda^{28q}$ per level. All tests have $Y\le\Lambda^{50q^2}$
since there are at most $m$ levels. The support condition passes
to the child since $\tau+\Lambda^6\eta<1$. The accumulated center
shift is at most $m/(128q)$ and the phase shifts are at most
$\Lambda^6\eta$ each. The supports and the intervals between
matched tests remain in $-2<t<-1$ throughout.

\paragraph{Cost of all transfers.}
Removing the angular weights costs at most $q!\omega_0^{-q}$.
Thus the incoming and outgoing tests, including angular derivatives
through $q$, are bounded by $\Lambda^{90q^2}$ times $H^{-2}$ and
$h^{-2}$, respectively. For the primitive of their difference
the bounds are $\Lambda^{90q^2}(H^{-1}\1_I+h^{-1}\1_{I'})$,
where $|I|\le2H$ and $I'$ consists of at most $q-1$ intervals
of length $2\tau h$. This follows by integrating the incoming
test and undoing the derivative on each outgoing bump.

The elementary integral recursion in Lemma~\ref{lem:testmove} gives
a multiplier at most $\Lambda^{110q^2}$ in \eqref{eq:testsize}.
Indeed the first primitive has integral of its absolute value
at most $(2+2q)\Lambda^{90q^2}$ for every indicated angular
derivative, by the lengths of the supports. The next primitive
uses a kernel of modulus at most one. Thereafter each integration
costs at most $2H$. Differentiating the recursion through the
allowed orders multiplies the coefficient sum by at most
$(1+r)^q$, leaving the displayed allowance.
The derivative count of Lemma~\ref{lem:extractgroup} now gives
\[
 |\mathcal D_C^*\Psi|\le\Lambda^{150q^2}
                           (H^{-1}\1_I+h^{-1}\1_{I'}).
\]
In particular at $j=0$ the top derivative gains $h$,
at $j=1$ the next-to-top one costs $h/H\le1$, and for $j\ge2$
the factors are at most $H^{-1}$ and $hH^{-2}$.
The mean of the expression in parentheses over the length-$1/10$
interval of shifts is at most $20(q+1)$.

Fewer than $2m$ nodes with at most $q^m$ tests each give at most
$\Lambda^{2q}$ occurrences. The Jacobian costs at most $\exp(2p)$.
The expected total cost, including \eqref{eq:firsttest}, is at most
$\Lambda^{160q^2}e_0$. Since $h\le2|\mu_i|$ at leaves, total
exclusion probability is bounded by
$40\Lambda^{2q}(\tau+\Lambda^6\eta)\sum_iN_i|\mu_i|<1/2$
by \eqref{eq:markweight}. Restrict to remaining shifts where
all terminal pairings vanish. Using
$\int\exp(t)\rho(t-b)\,dt\ge\exp(-2)$ gives the scalar estimate,
including an empty active set.

The Euclidean norm of coordinate $L^1$ errors is bounded by the
integral of Euclidean error. Stack rows, undo the scaling and add
$\norm{T(I-P)}_F$. The factor $\Lambda^{170q^2+2m}+6$ is below
$C_{\rm int}(m)$, proving \eqref{eq:meanbound}.
\section{Finite optimization in singular coordinates}\label{sec:prefix}

\subsection{When the prefix lower bound is exact}
Let $\mathcal A$ be a closed cone in a finite-dimensional Hilbert space,
stable under all scalar multiples over the underlying field. Define
$\Delta_j=\inf_{S_i\in\mathcal A}\norm{T-\sum_{i\le j}S_i}$ and
$\Delta_0=\norm T$. Order the positive radii increasingly, with
$u_0=0$ and $u_{m+1}=1$. The
\articlelink{prefix}{endpoint argument} gives
\begin{equation}\label{eq:prefixlb}
 R_{\rm box}^2\ \ge\
 \sum_{j=0}^m (u_{j+1}^2-u_j^2)\Delta_j^2 .
\end{equation}
For arbitrary competitors this uses only that the $j$th prefix lies
in the class used to bound its distance. Any valid lower bounds on
$\Delta_j$ may be substituted. For example a matrix unfolding of a
tensor preserves the Frobenius norm and sends every simple term to a
rank-one matrix or zero. Its singular tails give a certificate even when
a best tensor approximation fails to exist.

If $0<u_1<\cdots<u_m<1$, equality holds exactly when a single ordered
list realizes all $m$ best prefixes. For necessity take a minimizing
sequence. Averaging over independent endpoint signs bounds all
$u_i\norm{S_i}$, hence closedness gives a minimizing list. The positive
weights in \eqref{eq:prefixlb} force every prefix to minimize. For
sufficiency, vary the coefficient of any preceding term in a best
prefix. Stationarity gives orthogonality of the residual to that
term, using both real and imaginary variations over $\C$.
Subtract the conditions at successive lengths. The increments are
pairwise orthogonal, and the last residual is orthogonal to every
increment. Pythagoras gives equality even with tied radii or $u_m=1$.
For other cones the singular tails may give only a lower bound.

\paragraph{From bits to a price.}
For a matrix with singular values $\sigma_1\ge\sigma_2\ge\cdots$,
pad the spectrum by zeros. Orthogonal singular components realize
all best prefixes \cite{ey,mirsky}. With a unit cost per bit, start
at $b_i=0$ and repeatedly choose a largest
$\sigma_i^2 4^{-b_i}$. The gain is three quarters of that quantity.
Each site's successive gains form a decreasing list. Taking the largest
available entries selects the globally largest gains, with earlier
entries first on ties, proving optimality at every integer price
\cite{greedy}. For a common discrete set of choices, a dynamic program
retains the least sum at each price after each singular component.
The rearrangement inequality pairs smaller radii with larger singular
values. The tail past $m$ is added once. If a singular coefficient is
zero its bits may be saved. A zero-bit site has radius one and is
equivalent in box value to omitting that component.

\subsection{Independent masks at unequal odds}\label{sec:pool}
For a real matrix target $T$ allow any sum of at most $m$
rank-one matrices as a competitor. Keep all $m$ slots, allowing zero
terms. The following calculation applies also to the quadratic value
over $\C$, with adjoints in place of transposes. For the real model,
the equality with dropout uses independent inverted masks. The
fixed-formula variance identity is classical \cite[Theorem~1]{drop}.
General masks lead to a covariance penalty
\cite[preprint, Lemma~10]{pal}. For common probabilities, the singular
threshold and equalization in the linear setting are closely related
to \cite[Theorems~3.3 and 3.6]{mia}.

\begin{suppProp}[Ordered mask prices]\label{prop:pool}%
\addcontentsline{toc}{subsubsection}{Proposition~\thesuppProp. Ordered mask prices}%
Set $v_i=u_i^{-2}$ with $v_1\ge\cdots\ge v_m$ and write
$t_+=\max(t,0)$. Then
\begin{equation}\label{eq:pool}
 Q^2=\sum_{i>m}\sigma_i^2+
 \max_{0\le l_1\le\cdots\le l_m}
 \sum_{i=1}^m\left(\sigma_i^2-(\sigma_i-l_i)_+^2-v_i l_i^2\right).
\end{equation}
Start with singleton blocks. Give each contiguous block $B$ the
unique nonnegative root of
\begin{equation}\label{eq:root}
 f_B(l)=\sum_{i\in B}\big((\sigma_i-l)_+-v_i l\big)=0 .
\end{equation}
While adjacent roots decrease, merge those blocks and recompute.
The final roots, repeated within each block, attain the maximum.
\end{suppProp}
\begin{proof}
Let $x_i$ be the ordered singular values of the nominal matrix sum,
padded by zeros through $m$. Let $s_i$ denote the actual term norms
in site order. Removing the first $j-1$ terms gives
\[
 \sum_{i=j}^m s_i\ \ge\ \sum_{i=j}^m x_i ,
 \qquad 1\le j\le m ,
\]
by the triangle inequality and best rank-$(j-1)$ approximation in
the nuclear norm \cite{mirsky}. The squared Frobenius residual
dominates $\sum_{i=1}^m(\sigma_i-x_i)^2+\sum_{i>m}\sigma_i^2$
by singular value alignment. For a nonnegative increasing sequence
$l_i$ (weak inequalities), the sum $\sum_i l_i(x_i-s_i)$ is
nonpositive by summation by parts. Add twice that sum to the
lower bound on the quadratic loss, which includes $\sum_i s_i^2/v_i$.
Minimize over $x_i,s_i\ge0$ separately. The minimizers are
\[
 x_i=(\sigma_i-l_i)_+,\qquad s_i=v_i l_i .
\]
This gives the right side of \eqref{eq:pool} as a lower bound for
each allowable sequence.

The merging procedure is a pool-adjacent-violators algorithm
\cite{pava}. We verify attainment to account for both the order and
the factorization. Each merged root lies between the previous roots.
Within a final block every prefix has $f_{\rm prefix}(l)\ge0$ at its
block root, and every suffix has the reverse inequality. To prove the
invariant, take a merge with left root larger than right root. A
prefix contained on the left retains its inequality since the root
moves down. Otherwise its complementary suffix lies on the right
and retains its inequality since the root moves up. The sum over
the merged block is zero. Start the induction with singletons.

Thus $x$ decreases, and $s$ decreases within blocks. Across a
boundary $i,i+1$ the suffix and prefix tests give
$s_i\ge x_i\ge x_{i+1}\ge s_{i+1}$. The prefix sums of $x$ dominate
those of $s$, with equality at every block end and in total.
In particular $\sum_i l_i(x_i-s_i)=0$.

By the Schur--Horn theorem \cite[Theorem~4]{horn} there is a real orthogonal
matrix $O$ with $\diag(O\diag(x)O^T)=s$, where the outer $\diag$
extracts the diagonal. To construct it, place $s_1$ between
$x_j$ and $x_{j+1}$ and rotate those coordinates so the first
selected direction has Rayleigh quotient $s_1$. Its orthogonal
partner has quotient $x_j+x_{j+1}-s_1$. On the remaining subspace
the compression is diagonal in the retained basis, with this value
between $x_j$ and $x_{j+1}$. Prefix sums of length below $j$ still
dominate the remaining $s$ by monotonicity. Longer prefixes use the
old inequality with $s_1$ subtracted. Continue, taking a coordinate
directly at equality.

Take the left and right singular factors of $T$ scaled by
$\sqrt{x_i}$, padded by zero columns, with directions aligned to the
first $m$ singular values. Multiply both factors on the right by
$O^T$. Their product is unchanged and each resulting pair of
columns has both squared norms $s_i$. The corresponding rank-one
term has Frobenius norm $s_i$. This realizes all equalities.
\end{proof}

At equal odds the blocks pool to one level, up to ties. The formula
allows $m$ above or below rank. Mixing two right singular vectors of a
tensor unfolding may destroy separability after folding. The matrix
construction then supplies only a relaxation of the tensor problem.

\paragraph{Exact arithmetic and intervals.}
The block root can be computed by adding singular values from the
left until the running sum divided by the number added plus
$\sum_{i\in B}v_i$ reaches or exceeds the next value, or until the
block ends. Formula \eqref{eq:pool} is nondecreasing in every
$\sigma_i\ge0$ since this holds for each fixed $l$.
Use sorted lower and upper spectral enclosures in either model,
optimizing each bound separately. A common menu for independent
masks permits enumeration of sorted allocations. The cost scan can
be combinatorial although the value at one allocation requires only
pooling. Feasibility at price $B$ and exclusion at $B-1$ prove a
minimum integral price. Overlapping bounds give no decision.

\subsection{A polynomial comparison for scalar outputs}\label{sec:chords}

Use independent uniform balls and unit product directions as in
\eqref{eq:step}. Order the $N_i$ decreasingly. Let $T_x$ be the
unfolding taking $x$ to the coefficient matrix of $y\mapsto T(x,y)$
and define $T_y$ analogously. Write $\Delta_{x,j}$ and
$\Delta_{y,j}$ for the Frobenius tails after $j$ singular values of
these matrices. Put $K_j=1+\sum_{i>j}(N_i-1)$.

\begin{suppLemma}[Conditional chord bound]\label{lem:chord}%
\addcontentsline{toc}{subsubsection}{Lemma~\thesuppProp. Conditional chord bound}%
For any decoder of the interval codes alone, including joint
nonlinear decoding, the mean Euclidean error satisfies
\begin{equation}\label{eq:chord}
 \Gamma\,\mathbb E\norm{F-T}_2\ \ge\
 \frac2\pi\max_{0\le j\le m}
       \frac{\max(\Delta_{x,j},\Delta_{y,j})}{K_j}.
\end{equation}
For prescribed directions one can replace each singular tail
by the residual after projecting the input onto the span of
its first $j$ measurement directions. One may put any subset
first, using the cell count $K_j$ of its complement.
\end{suppLemma}
\begin{proof}
Let $P$ project orthogonally onto the complement of the first $j$
directions in the first input. Fix $y$ and a unit output test $v$.
If the linear form $v^TT(Px,y)$ is nonzero, choose its unit
direction $u$. On every chord $x=w+su$ with $w\perp u$ and
$-h\le s\le h$, the first $j$ products are constant and each
remaining product is affine in $s$. Thus $F$ has at most $K_j$
constant pieces on the chord, apart from endpoints. The scalar
target has slope $\lambda=\norm{v^TT(P\,\cdot\,,y)}_2$.
Approximating a line by any constant on a piece of length $l$
costs at least $\lambda l^2/4$ in integrated absolute error.
The sum of squared lengths is at least $4h^2/K_j$. The conditional
average is at least $\lambda h/(2K_j)$, precisely the conditional
mean of $|v^TT(Px,y)|$ divided by $K_j$. Zero slope gives the
same inequality. Average first over chords and then over uniform
unit $v$. Mean absolute projection is a fixed multiple of Euclidean
norm, which cancels. Average over $y$ and apply \eqref{eq:ballmeans}.
Since $I-P$ has rank at most $j$, $\norm{T_xP}_F\ge\Delta_{x,j}$.
Exchange inputs for the other estimate.
\end{proof}

For a scalar output $T(x,y)=x^TAy$ of matrix rank $r\le m$, both
tails equal $\Delta_j$. Use the exact spectral formula and
$\Delta_m=0$. With $u_i=1/N_i$,
\begin{align}
 \sum_{j=0}^{m-1}(u_{j+1}^2-u_j^2)K_j^2
 &\le \sum_{j=0}^{m-1}(u_{j+1}^2-u_j^2)
                 \left(\sum_{i>j}N_i\right)^2 \notag\\
 &=\sum_{i,l=1}^m N_iN_l\min(u_i^2,u_l^2)\le m^2 .
 \label{eq:celltel}
\end{align}
The first inequality uses $j<m$. This proves the lower comparison
in the \articlelink{spectral}{article}. Its $m$ dependence cannot
be removed. For $xy$ assign to each of $m$ sites a disjoint
set of $N-1$ jumps of the same uniform staircase on $1+m(N-1)$
intervals. The local cumulative counts and a common affine
decoder realize worst error $1/(1+m(N-1))$, while box error is
$1/N$. This works on $[-1,1]^2$ where $\Gamma=3$.

For the other direction use the singular components of $A$. For a
unit pair $a,c$ set $z=\Gamma(a^Tx)(c^Ty)$. Then
$\mathbb E z^2=1$ and $\mathbb E z^4\le9$ by the ball moments
$\mathbb E x_1^4=3/((d+2)(d+4))$ and the corresponding identity for
$y$. On the positive half-axis divide $\arctan(z/\sqrt3)$ in
$[0,\pi/2)$ into $N_i/2$ equal cells and return the inverse at
the left endpoint. Reflect the rule on the negative half-axis.
This gives at most $N_i$ intervals after restriction to the input
range and an odd rule up to null sets. The derivative of the inverse
is increasing, so
\[
 |z-\widehat z|\le \frac{\pi}{\sqrt3 N_i}(3+z^2),\qquad
 \mathbb E|z-\widehat z|^2\le\frac{8\pi^2}{N_i^2}.
\]
Multiply by $\sigma_i/\Gamma$ and sum. Reflection in a single left
singular direction changes only the corresponding error's sign.
The cross terms vanish, without independence of the products.
Taking a square root bounds the mean by
$\pi\sqrt8\,R_{\rm box}/\Gamma$. This proves the assertion for
affine decoding with freely chosen interval codes.

\paragraph{Two immediate extensions.}
For a vector output whose first unfolding admits orthogonal left
singular vectors and simple right factors in the second input and
output, each singular term is admissible. The same comparison follows
by the identical reflection argument.

For any fixed $Z$ and any real vector output, use the same scalar
quantizer at every normalized measurement with its own interval
count. Apply the triangle inequality in $L^2$ to the residual and
all term errors with coefficients $W_*$, then Cauchy--Schwarz. Since
the residual has root mean square $\norm{T-W_*Z^T}_F/\Gamma$, this
gives $\Gamma E_{\rm int}^Z\le\sqrt{1+8\pi^2m}\,Q_Z$ without
any angle hypothesis.

\subsection{An angle-dependent converse at fixed directions}\label{sec:angles}
Group identical product directions up to sign, using one pair
$a_j,c_j$ of unit representatives per group $I_j$. Suppose the
columns of $A=[a_j]$ are independent. The second input directions
can be arbitrary. Define
\[
 d_j=\operatorname{dist}(a_j,\spn\{a_l:l\ne j\}),\qquad
 K^{(j)}=1+\sum_{i\in I_j}(N_i-1),\qquad V_j=\sum_{i\in I_j} N_i^2 .
\]
Thus $d_j^{-2}$ is the $j$th diagonal of $(A^TA)^{-1}$.
For every real bilinear target, allowing any number of outputs,
\begin{equation}\label{eq:angles}
 Q_Z\le\frac{\pi\Gamma}{2}E_{\rm int}^Z
 \left[1+\sum_j\frac{\norm A_{\rm op}^2+(K^{(j)})^2/V_j}{d_j^2}\right]^{1/2}.
\end{equation}
When $T$ already has a representation on these directions, keep
only $\sum_j(K^{(j)})^2/(V_jd_j^2)$ in the square brackets.

\begin{proof}
Take an affine interval decoder with mean error $e$ and set
$L=\pi\Gamma e/2$. Let $P$ project onto the span of $A$. Choose
the unit $v_j$ in that span orthogonal to the other columns and
oriented so that $a_j^T v_j=d_j$. In the chord bound, revealing
all products gives $\norm{T((I-P)\,\cdot\,,\cdot)}_F\le L$.
Revealing all groups except $j$ gives
$\norm{T(v_j,\cdot)}_F\le LK^{(j)}$ by the same proof, since
the orthogonal complement contains $v_j$.

Let $C_j$ project off $c_j$. Take the odd part in $x$ under
reflection in $v_j^\perp$ and the odd part in $y$ under reflection
in $\spn\{c_j\}$. Each odd projection is half the identity minus
half pullback by the reflection, an $L^1$ contraction. The first
kills all profiles outside group $j$, and the second kills the
remaining profiles. Their composition sends the target to
$(v_j^Tx)T(v_j,C_j y)$. Hence \eqref{eq:ballmeans} gives
$\norm{T(v_j,C_j\,\cdot)}_F\le L$. This is the only step that
needs the affine decoder.

The dual vectors satisfy $P=\sum_j v_j a_j^T/d_j$.
Approximate $T(Px,y)$ by using product $j$ with output column
$w_j=T(v_j,c_j)/d_j$. Its residual is
$\sum_j(a_j^Tx)T(v_j,C_jy)/d_j$, with squared coefficient norm
at most $L^2\norm A_{\rm op}^2\sum_j d_j^{-2}$.
The omitted first-input subspace is orthogonal. Split $w_j$ among
copies in proportion to $N_i^2$, correcting signs. Its penalty
is $\norm{w_j}_2^2/V_j\le L^2(K^{(j)})^2/(V_j d_j^2)$.
Substitute into $J$ and take the infimum. Exact representation on
the measured directions makes both residual contributions zero.
\end{proof}

Since $(K^{(j)})^2\le |I_j|V_j$, a positive lower bound on the
$d_j$ and a bounded operator norm of $A$ give a factor $O(\sqrt m)$
in \eqref{eq:angles}. Even a single repeated product requires that
order by the scalar width example. The roles of the two inputs may
be exchanged. Even without independence,
\eqref{eq:meanbound} still applies.
\subsection{Seven products for real two-by-two matrices}\label{sec:seven}
For the \articlelink{seven}{one-bit result}, identify the output
with its transposed coefficient leg, so that
$\langle T,U\otimes V\otimes W\rangle_F=\tr(UVW)$ and $\norm T_F^2=8$.
The seven terms of Strassen \cite[pp.~354--355]{strassen} in order
I--VII have the following factors before conjugation. The four
entries of each matrix are in row order, including the transposed
output leg.
\[
\begin{array}{c|rrr}
 i& U_i & V_i & W_i\\ \hline
 1&(1,0,0,1)&(1,0,0,1)&(1,0,0,1)\\
 2&(0,0,1,1)&(1,0,0,0)&(0,1,0,-1)\\
 3&(1,0,0,0)&(0,1,0,-1)&(0,0,1,1)\\
 4&(0,0,0,1)&(-1,0,1,0)&(1,1,0,0)\\
 5&(1,1,0,0)&(0,0,0,1)&(-1,0,1,0)\\
 6&(-1,0,1,0)&(1,1,0,0)&(0,0,0,1)\\
 7&(0,1,0,-1)&(0,0,1,1)&(1,0,0,0)
\end{array}
\]
Conjugate all three matrices of each term by
\[
 A\longmapsto H^{-1}AH,\qquad
 H=\begin{pmatrix}1&-1/2\\0&1\end{pmatrix}.
\]
The product tensor is unchanged by cyclicity of trace. Write $S_i$
for the new terms, $G_{ij}=\langle S_i,S_j\rangle_F$. Direct
multiplication gives $G_{11}=8$, $G_{1i}=-1$ for $i>1$, and each
row $i>1$ has off-diagonal magnitudes in columns $2,\ldots,7$
given by $(9,9,25,25,81)/256$ in some order. Their sum is $149/256<1$.
Thus with first sign fixed to $-1$, flipping any other negative
sign to positive strictly increases the signed quadratic form. The
maximum is $\norm{T-2S_1}_F^2=32$ since $\langle T,S_1\rangle_F=2$.
Convexity extends the vertex bound to the real box. At common radius
$u$ this exact formula gives relative error $2u$.

To see sharpness at exact decompositions, use de Groote's classification
as stated over $\C$ in \cite[preprint, Theorem~3.2 and Proposition~4.1]{cilo}
(see also \cite[Appendix~B]{fp8}). Every exact rank-seven decomposition
is in the symmetry orbit of Strassen's. In particular the image of the
first term has a representation $S=U\otimes V\otimes W$ with
$\tr(UVW)=2$ and $\det U\det V\det W=1$. Indeed the changes of bases
send the three identities to $AB^{-1},BC^{-1},CA^{-1}$.
Cycling, reversing with transposition and rescaling the factors with
product one preserve both values. The complex statement suffices
for these identities on real tensors. By the two singular values,
$\norm U_F^2\ge2|\det U|$, and likewise on the other legs.
Thus $\norm S_F^2\ge8$ and $\norm{T-2S}_F^2\ge32$. This tests
a specific sign pattern, whereas $\Phi$ in \cite[Theorem~1]{fp8}
averages squared errors over independent unbiased signs at unit radius.

Finally, take any sequence of real seven-term approximations with
box error $O(u)$ as $u\downarrow0$. Varying each sign separately
bounds the term norms by $O(1)$. Along a convergent subsequence the
limits therefore form an exact decomposition. For every sign vector
$s$ the two opposite vertices have mean squared error
$\norm{\sum_i S_i-T}_F^2+u^2\norm{\sum_i s_i S_i}_F^2$.
Apply the exact lower bound at an accumulation point of minimizing
formulas along a sequence realizing the lower limit. This proves
$\lim_{u\downarrow0}R_{\rm box}/(u\norm T_F)=2$.
The integer-bit comparison at every $L\ge1$ uses the finite
bound in the article and the explicit construction alone.
\section{A finite price at a rank gap}\label{sec:finitedual}

\subsection{Two real products for dual numbers}
Use slices $(I,J)$ with $J_{21}=1$ and other entries zero.
Both errors in this subsection use the absolute coefficient norm,
so a relative tolerance $\eta$ corresponds to $\sqrt3\,\eta$.
Let $S_1,S_2$ be arbitrary real simple terms of nominal residual
$e$, and let $A,B$ be the slices of their sum. Write
\[
 v_R=(u_1+u_2)/2,\qquad v_Q=\sqrt{u_1^2+u_2^2}/2.
\]
In the following formula choose $v=v_R$ for box error and $v=v_Q$
for the quadratic error. Each squared risk is at least
\begin{equation}\label{eq:dualLB}
 \min\left\{\frac14,\ \inf_{0<z\le1/2}
       \left[z^2+v^2\phi(z)\right]\right\},
 \qquad
 \phi(z)=\frac{(1-z)^2(1-z/2-z^2)}{z(1+z)} .
\end{equation}

\begin{proof}
If $e\ge1/2$, the nominal discrepancy alone suffices. Otherwise
$A$ is invertible. Each term has slices $(A_i,\lambda_i A_i)$
with $A_i$ of rank one, since both terms are needed in $A$.
Writing $A=UV^T$ using their factors gives
$B=U\diag(\lambda_1,\lambda_2)V^T$ with $U,V$ invertible. For all $w$,
\begin{equation}\label{eq:pencilres}
 \norm{B-wA}_F\ge
 \sqrt{1+2|w|^2}-e\sqrt{1+|w|^2}\ge1-e .
\end{equation}
In particular $\lambda_1\ne\lambda_2$. At either $\lambda_i$ the
matrix $B-\lambda_i A$ is singular. With $z=|\lambda_i|^2$, the
smaller singular value of $J-\lambda_i I$ is at most the perturbation
norm, so
\[
 \frac{\sqrt{1+4z}-1}{2}\le e\sqrt{1+z}.
\]
Squaring after rearrangement gives $z\le e\sqrt{1+z}+e^2(1+z)$.
The upper bound $\sqrt{1+z}\le1+z/2$ implies
$z\le H(e)=e(1+e)/(1-e/2-e^2)$. In particular $e=0$ is impossible.
Now
\[
 A_1=\frac{B-\lambda_2 A}{\lambda_1-\lambda_2},\qquad
 A_2=\frac{\lambda_1 A-B}{\lambda_1-\lambda_2}.
\]
Thus $\norm{A_i}_F\ge(1-e)/(2\sqrt{H(e)})$.
For the box use \eqref{eq:pencilres} at
$w=(u_1\lambda_2+u_2\lambda_1)/(u_1+u_2)$ to obtain
$\norm{u_1 A_1-u_2 A_2}_F\ge v_R(1-e)/\sqrt{H(e)}$.
Average the squared errors at $(u_1,-u_2)$ and its negative.
For masks sum the two squared column bounds with weights $u_i^2$.
In each case the nominal square $e^2$ remains, proving \eqref{eq:dualLB}.
\end{proof}

\paragraph{Upper bound and first constant.}
Put $B_h=J+h\ve_1\ve_2^T$ and
$A_\pm=(I\pm B_h/\sqrt h)/2$. The two simple terms
$(A_\pm,\pm\sqrt h A_\pm)$ are the centered approximation of
\cite[(2.4)]{blr} with parameter $\sqrt h$. They sum to $(I,B_h)$.
Write $a=(\delta_1+\delta_2)/2$, $c=(\delta_1-\delta_2)/2$.
The two slice discrepancies are $a I+c B_h/\sqrt h$ and
$h\ve_1\ve_2^T+aB_h+c\sqrt h I$. Their squared norm is
\begin{equation}\label{eq:dualvertex}
 h^2(1+a)^2+3a^2+(1/h+3h)c^2.
\end{equation}
For a real box take the largest of the four vertex values by convexity.
For masks take the average over those same vertices, which has the
matching two moments. It is $h^2+v_Q^2(3+h^2+1/h+3h)$.

For either optimum, as $v\downarrow0$ set $h=(v^2/2)^{1/3}$.
Since
\[
 \phi(z)=z^{-1}-2/(1+z)-3/2+5z/2-z^2\ge z^{-1}-7/2
 \qquad(0<z\le1/2),
\]
the minimum squared error is at least $3h^2-7h^3$ for small $h$.
For the box use $|a|,|c|\le v_R$ in \eqref{eq:dualvertex}.
In both models the resulting upper bound is $3h^2+O(h^3)$.
No bound on the ratio $u_1/u_2$ enters this calculation.

\paragraph{Certification at low precision.}
On $0<z\le1/2$ we have
$\phi''(z)=2/z^3-4/(1+z)^3-2>0$.
At any rational point evaluate the tangent of $z^2+v^2\phi(z)$
and minimize that line over $[0,1/2]$. Its smaller endpoint
and $1/4$ give a lower bound by \eqref{eq:dualLB}. In the box also
apply \eqref{eq:prefixlb} to the unfolding with singular values
$\sqrt2,1$, giving $2u_1^2+u_2^2$ for $u_1\le u_2$.
Use rational bisection on the derivative and on $2h^3-v^2$
for $48+\max_i b_i$ steps, starting on $[0,1/2]$ and $[0,1]$.
The last trial point gives the tangent or the feasible parameter.
Accuracy of root finding affects sharpness only.

\begin{table}[htbp]
\centering\small
\caption{Relative box error for two products. Bounds are rounded
outward. The lower bound covers all real two-term decompositions.
The upper bound uses the centered formula.}
\label{tab:dualbounds}
\begin{tabular}{@{}crr@{\qquad\qquad}crr@{}}
\toprule
Bits each & Lower & Upper & Bits each & Lower & Upper\\
\midrule
3 & 0.158636 & 0.206090 & 7 & 0.030135 & 0.031281\\
4 & 0.108339 & 0.126939 & 8 & 0.019240 & 0.019694\\
5 & 0.071906 & 0.079232 & 9 & 0.012223 & 0.012404\\
6 & 0.046834 & 0.049729 & 10 & 0.007741 & 0.007813\\
\bottomrule
\end{tabular}
\end{table}
For a total cap of $11$ or $15$ bits, test every pair $(i,B-i)$,
$0\le i\le\floor{B/2}$. The respective relative lower bounds exceed
$0.060296$ and $0.025033$. Extra precision cannot increase box risk,
so smaller budgets are covered. Equal widths $6$ and $8$ attain the
two target tolerances $5\%$ and $2\%$, respectively.

\subsection{Saving one of nine real products}\label{sec:tapbounds}
Consider the \articlelink{taplaw}{two-tap calculation} at $n=8$,
$e=2^{-53}$ in absolute Frobenius norm. For a feasible eight-term
formula use slices $A,B$ and $D=BA^{-1}$. Then
\[
 \norm{D-J}_F\le d=\frac{\sqrt2 e}{1-e},\qquad
 \sum_i\lambda_i^2=\tr(D^2)\le2\sqrt7 d+d^2<15e/2.
\]
The first bound follows from $(B-J)-J(A-I)$ and the norm of
$A^{-1}$. The second expands $\tr(D^2)$ using $\tr(J^2)=0$.
The eigenvalues are real because the eight terms are real.

Index from zero. The matrix $H_{ij}=\ve_7^TD^{i+j}\ve_0$ differs
from the anti-identity in operator norm by at most
$8((1+2e)^{16}-1)<2^{-40}$, by expanding powers and using
$\norm{D-J}_{\rm op}<2e$. Consequently $|\det H|\ge(1-2^{-40})^8$.
Writing $A_i$ for the first slice of term $i$ and $V_{ij}=\lambda_i^j$,
we have
\[
 H=V^T\diag(\omega_i)V,\quad
 \omega_i=\ve_7^T A_i A^{-1}\ve_0,\qquad
 |\omega_i|\le\norm{S_i}_F/(1-e).
\]
This identity follows by factoring $A$ and $B$ simultaneously
as above, even before distinctness is known. For the Vandermonde
determinant, the $28$ squared differences sum to
$8\sum_i\lambda_i^2-(\sum_i\lambda_i)^2\le60e$. Therefore
$|\det V|^2\le(15e/7)^{28}$ by the arithmetic--geometric mean
inequality. Varying one product between opposite endpoints forces
$\norm{S_i}_F\le e2^{b_i}$. Together,
\begin{equation}\label{eq:tap8}
 2^{\sum_i b_i}\ge
 \left(\frac{(1-e)(1-2^{-40})}{e}\right)^8
       \left(\frac7{15e}\right)^{28}>2^{1877}.
\end{equation}
This requires at least $1878$ integer bits.

For nine products, evaluate the polynomial factors of lengths two
and eight at
\[
 (-64,-21,-13,-6,0,6,13,21,64)/16,\qquad
 \bits=(58,58,58,60,60,60,58,58,58).
\]
Interpolate their degree-eight product and drop the last coefficient.
For node $t_i$, the coefficient tensor $S_i$ is the outer product
of $(1,t_i)$, $(1,t_i,\ldots,t_i^7)$ and the first eight coefficients
of the corresponding Lagrange polynomial. With
$G_{ij}=2^{106-b_i-b_j}\langle S_i,S_j\rangle_F$, the squared
error in units of $2^{-106}$ at a vertex $s$ is $s^TGs$. Fix
$s_1=1$ by symmetry. Each entry below is the ceiling of $10^6$
times the maximum over the $32$ choices of $s_5,\ldots,s_9$.
\[
\begin{array}{c|rrrr}
 & (s_3,s_4)=(+,+)&(+,-)&(-,+)&(-,-)\\ \hline
 s_2=+ &640419&617484&900537&693394\\
 s_2=- &940104&946474&946474&763062
\end{array}
\]
For example, $s=(+,-,+,-,+,-,+,+,-)$ attains the maximum in
the second row, second column. Thus $\max_s s^TGs\le0.946474<0.974^2$.
Convexity in each coordinate extends this bound to the box, giving
an upper bound of $528$ bits for nine products.
\section{Separating targets and allocations}\label{sec:examples}

\subsection{The 27-term example}\label{sec:fibonacci}
We give the complete construction behind the \articlelink{fibproof}{rank comparison}.
Here $T$ denotes the tensor $T_{\rm Fib}$ in the article. All estimates use the ordinary real or complex topology. A binary
tensor here means that all entries are zero or one.

\paragraph{Nine equations in 36 entries}
Index the rows of $Z$ by $0,1,2,3,4,v$ and its columns by
$0,1,2,3,4,*$. Let $\mathcal S$ be the solution space of
\begin{equation}\label{eq:fibnine}
\begin{aligned}
 Z_{10}&=Z_{01}, & Z_{v1}&=0, & Z_{44}&=Z_{v4},\\
 Z_{11}&=Z_{20}+Z_{4*}, & Z_{21}&=Z_{02}+Z_{3*}+Z_{v*},\\
 Z_{22}&=Z_{30}, & Z_{32}&=Z_{03},\\
 Z_{33}&=Z_{40}, & Z_{43}&=Z_{04}.
\end{aligned}
\end{equation}
The nine left entries are distinct and all right entries are free.
Setting one free entry at a time to one and the others to zero
gives 27 binary slices of $T\in\F^{27\times6\times6}$.
The flattening rank is 27. The slice for $01$ is
$D=E_{01}+E_{10}$.

\paragraph{A bound on every nearby rank-one matrix}
Suppose $Z=pq^T$, with both factors bounded by one in maximum
norm. Let $e$ bound the nine defects and put $x=|p_0q_1|$.
We claim $x^{34}\lesssim e$. Otherwise take a sequence with
$x>0$ and $e=o(x^{34})$. Then $|p_0|,|q_0|,|p_1|,|q_1|\gtrsim x$,
$|p_v|=o(x^{33})$ and $|p_4q_4|=o(x^{33})$.

First $|p_4|=o(x^2)$. A subsequence with $|p_4|\gtrsim x^2$
would force $|q_3|\gtrsim x^3$ and $|q_4|\gtrsim x^5$ by the last
line. Likewise $|p_3|\gtrsim x^3$ would force lower bounds of
orders $x^4,x^7,x^{10},x^{17}$ on $|q_2|,|q_3|,|p_4|,|q_4|$
in that order. Both contradict the terminal product bound, so
$|p_3|=o(x^3)$. The terms in column $*$ can no longer cancel
the leading products in the second line. Thus
$|p_2|\gtrsim x^2$ and $|q_2|\gtrsim x^3$. Each subsequent
multiplication adds the two preceding exponents, since division
by $|p_0|$ or $|q_0|$ can only increase a lower bound. Starting
at $F_1=F_2=1$ gives $F_{j+2}=F_j+F_{j+1}$ and $H=F_9=34$.
Each quantity in the top row dominates the power below it up to
a constant. Arrows mark the two factors at each multiplication.
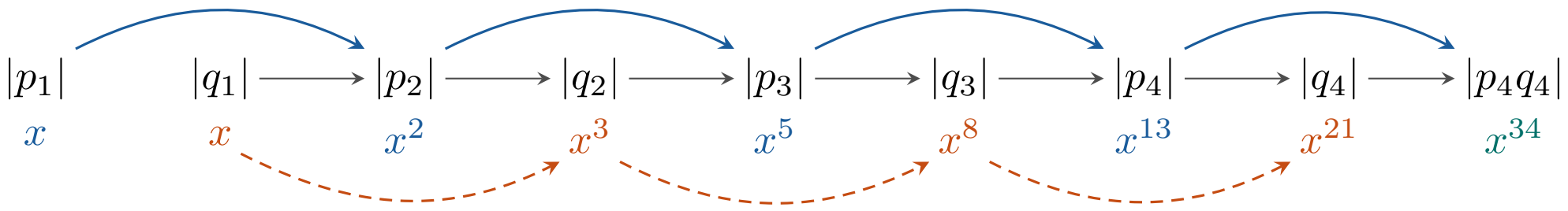
\[
\begin{tikzpicture}[x=1.55cm,y=.91cm,>=stealth,font=\small]
 \foreach \j/\var/\power/\col in {1/p_1/x/inkblue,2/q_1/x/ochre,3/p_2/x^2/inkblue,4/q_2/x^3/ochre,5/p_3/x^5/inkblue,6/q_3/x^8/ochre,7/p_4/x^{13}/inkblue,8/q_4/x^{21}/ochre,9/{p_4q_4}/x^{34}/sea}{
  \node[inner sep=1.9pt] (term\j) at (\j,0) {$|\var|$};
  \node[inner sep=1.9pt,text=\col] (pow\j) at (\j,-.53) {$\power$};}
 \foreach \j in {3,...,9}{
   \pgfmathtruncatemacro{\last}{\j-1}
   \pgfmathtruncatemacro{\prev}{\j-2}
   \draw[->,thin,black!70] (term\last.east)--(term\j.west);
   \ifodd\j
     \draw[->,inkblue,semithick] (term\prev.north east) to[out=27,in=153] (term\j.north west);
   \else
     \draw[->,ochre,semithick,densely dashed] (pow\prev.south east) to[out=-27,in=-153] (pow\j.south west);
   \fi}
\end{tikzpicture}
\]
Now $|p_v|=o(|p_4|)$, so
$|(p_4-p_v)q_4|\gtrsim x^{13+21}$, a contradiction.

In any 27-term approximation within $e$, normalize the matrix
factors to maximum entry one. They span the approximating slices
because the free-coordinate minor is $I+O(e)$. Its inverse is
bounded, so every normalized matrix is a bounded combination of
the nearby slices and satisfies \eqref{eq:fibnine} up to $O(e)$.
Its $01$ entry is $O(e^{1/34})$. Recovering $D_{01}=1$ forces
one term of norm $\gtrsim e^{-1/34}$ and a bounded sum forces
a second. More explicitly, if the largest term norm is $M$, the second
largest is at least $(M-\norm T_F-e)/26$. Each term is also bounded
away from zero as $e\to0$ since deleting a vanishing term contradicts
the flattening rank. At $e=0$ the missing entry precludes rank 27.

\paragraph{A matching construction}
We construct a rank-one basis $R_1,\ldots,R_{26}$ for
$\mathcal S\cap\{Z_{01}=0\}$ with $R_1=E_{00}$. For $V=2,\ldots,7$ take $U=V-1/V^2$, set
$p_0=q_0=1$, $p_1=q_1=0$, and choose
\[
 (p_2,q_2,p_3,q_3,p_4,q_4)=(U,V,UV,UV^2,U^2V^3,U^3V^5).
\]
Set $p_v=p_4$ and $q_*=-U/p_4$. Each product satisfies the equations,
since $V=U+U/q_3$. The six rows of the displayed coordinates have
determinant $-4320657961$ (residue $7$ modulo $11$), so projection
onto these six entries of the first column and first row has full rank.
Add $E_{00},E_{v0},E_{0*}$, the thirteen interior units absent
from \eqref{eq:fibnine}, and the four products
\[
 \begin{gathered}
 (\ve_1+\ve_4)(\ve_1+\ve_*)^T,\qquad
 (\ve_2+\ve_3)(\ve_1+\ve_*)^T,\\
 (\ve_v-\ve_3)\ve_*^T,\qquad
 (\ve_4+\ve_v)\ve_4^T .
 \end{gathered}
\]
They satisfy \eqref{eq:fibnine}. After projecting first to
$i0,0i$ for $2\le i\le4$ and then to $00,v0,0*$, independence
of the remaining products follows by reading $4*,3*,v*,v4$
and the unused entries. This gives $6+3+13+4=26$ directions.
Adding the two units in $D$ gives rank 28.

For the approximation take $p_0=q_0=1$, $p_v=q_*=0$ and use the
first eight displayed powers with $t$ in place of $x$ as entries of
$p,q$. The matrix $A(t)=pq^T$ has sole defect $t^{34}$ at $44$.
Since 34 is even,
\[
 \frac{A(t)+A(-t)}2=\sum_{i=1}^{26}b_iR_i+t^{34}E_{44},\qquad
 \frac{A(t)-A(-t)}{2t}=D+\sum_{i=1}^{26}c_iR_i .
\]
Here $b_1\to1$ and $c_i\to0$. Replace $R_1,D$ in the slice basis
by these two combinations with the defect removed. The change
of basis and its inverse stay bounded. Restoring the defect costs
$O(t^{34})$. Expanding the two combinations uses just $A(t),A(-t)$
with coefficients $O(1/t)$, alongside $R_2,\ldots,R_{26}$.
Thus border rank is 27 and $\rho_{27}=1/34<1/27$.
The 25 terms alongside $A(t),A(-t)$ stay bounded. The preceding
lower bounds therefore give the union of the orthants above
permutations of $(35/34,35/34,1,\ldots,1)$ by the termwise criterion.
The exact rank is 28.

\subsection{One common rate that prices miss}\label{sec:w4}
Here $W_k$ is the binary order-$k$ tensor supported on words of
weight one. We charge one box error per simple tensor. This convention
allows different factors in different modes. The
\articlelink{prices}{price argument} needs only the width-three
common rate of $W_4$. Its lower bound also follows from
\cite[Theorem~1.2]{hack3} once rank greater than three is known.
We give the elementary argument to make the comparison self-contained.

For an approximation of residual $e$ by three terms of maximum
norm $M$, take $e$ small enough that $M\ge1/2$. Write each term as
a scalar of modulus at most $M$ times unit legs
$(\alpha_{il},\beta_{il})$, $1\le l\le4$. Put $\tau=1/(100M)$.
Partially match the last two terms to distinct modes to maximize the
product of the weights $|\beta_{il}|/\tau$, allowing an empty matching.
Drop any unit edges. Each selected edge has weight greater than one.
An unmatched term among these two has $|\beta_{il}|\le\tau$ on every
unused mode by adding an edge. On a mode assigned to term $j$ it has
$|\beta_{il}|\le|\beta_{jl}|$ by replacing that edge.

Contract an assigned mode with $(1,-\alpha_{jl}/\beta_{jl})$,
annihilating the matched term. Its norm is at most $1/\tau$.
Retain two of the unused modes, contracting any others with $(1,0)$.
Multiply on both sides by $\diag(\sqrt\tau,1/\sqrt\tau)$.
The target matrix has off-diagonal entries one, lower right entry
zero and upper left entry of modulus at most two. Its smallest
singular value is at least $1/\sqrt6$ by its determinant.
The first term has rank at most one. For an unmatched term, each
matched contraction costs at most two and each retained leg has
norm at most $\sqrt{2\tau}$ after scaling. Both unmatched terms
together cost at most $16M\tau$. The residual contributes at most
$e/\tau^3$. Hence $1/\sqrt6\le16/100+e/\tau^3$, forcing
$M\gtrsim e^{-1/3}$ and excluding exact rank three.

For the upper bound, the nodes $s=(-2/3,1,2)$ and weights
$c=(-27/40,4/5,-1/8)$ satisfy $\sum_i c_i s_i^j=\1_{\{j=1\}}$ for
$0\le j\le3$. Thus
$t^{-1}\sum_i c_i(\ve_0+t s_i\ve_1)^{\otimes4}=W_4+O(t^3)$.
These estimates give common rate $4/3$ at three terms by direct
endpoint testing and the triangle inequality.

\subsection{A strict reversal at eight bits}\label{sec:reversal}
For $T=xy$ with independent uniform inputs on $[-1,1]$, compare
$A=(3,3,1,1)$ and $B=(3,2,2,1)$ under normalized midpoint codes.
All directions give the same product up to sign. Ties have measure zero.
For $z=|xy|$ the density is $-\log z$ on $(0,1)$ with natural logarithm.
Symmetry and convexity allow the offset to be zero, by averaging
a decoder with its negative reflection. On $I_j=[j/4,(j+1)/4)$
for $0\le j\le3$, a positive-input prediction is necessarily
$a+bj$ for $A$. The one-bit measurement supplies the constant
on the positive half. Under $B$, the two-bit code adds a free
multiple of $\1_{\{j\ge2\}}$. These descriptions are exact.

For levels $y_j$ define $L(y)=\sum_j\int_{I_j}|z-y_j|(-\log z)\,dz$.
Write $H(z)=z(1-\log z)$ and $J(z)=z^2(1/4-(\log z)/2)$, extended
by continuity at zero. At $y_j$ in the interior of $I_j=[l,r)$
the partial derivative and loss contribution are
\[
 g_j=2H(y_j)-H(l)-H(r),\qquad
 L_j=J(l)+J(r)-2J(y_j)+y_j g_j .
\]
For $a=0.0899686168$, $b=0.2529572404$ they give
$L>0.0613394$ and $|\sum g_j|,|\sum jg_j|<10^{-9}$.
Any competing line of error at most the zero predictor's $1/4$
has mean absolute prediction at most $1/2$. Each cell has mass
above $1/32$, so its intercept has magnitude at most 16 and slope
at most 32 in magnitude. The supporting plane at the displayed line
therefore bounds the best loss for $A$ below by
$0.0613394-50\cdot10^{-9}>0.061339$. Under $B$, the levels
$0.08866+0.26032j-0.01994\1_{\{j\ge2\}}$ give error below
$0.061275$.

All displayed decimals in this test are rational. For $0<z\le1$ put
$q=(1-z)/(1+z)$ and bound $-\log z$ by its partial sum
$2\sum_{j=0}^{99}q^{2j+1}/(2j+1)$ plus a remainder in
$[0,2q^{201}/(201(1-q^2))]$. The remainder is below $10^{-16}$
at each argument used here. Substitution gives the strict ordering
for optimal mean absolute error with fixed midpoint thresholds.
\section{Three ordered products for a degree-seven polynomial}\label{sec:septicproof}
We prove the \articlelink{septic}{two-corner formula} for the
scalar circuit. All polynomial norms in this section are Euclidean
coefficient norms. Relative errors act at the three original
products. Their uses in exact affine combinations share the same
perturbation. The equal-price result and the rigidity of its
minimizing rates are due to Liu \cite{early}.
For an explicit nominal approximation to $x^7$ see
\cite[preprint, (2.3a)--(2.3b)]{jl}.

\begin{suppProp}[Ordered precision for a septic]\label{prop:septic}%
\addcontentsline{toc}{subsection}{Proposition~\thesuppProp. Ordered precision for a septic}%
For every fixed $f$ of degree seven over $\R$ or $\C$, a site-indexed
nonnegative vector $\rates$ is feasible with three products if and
only if
\[
 \rates\ge(4,5,5)\qquad\text{or}\qquad \rates\ge(6,4,6)
\]
coordinatewise. For each corner one can choose a formula at every
sufficiently small tolerance.
\end{suppProp}

\subsection{Recovering the original responses}\label{sec:respoly}
Suppose that for each small $\eps>0$ we have a formula of box
error $O(\eps)$ at radii $u_i=\eps^{r_i}$. Such witnesses exist
for any feasible vector by taking the infimum to within $\eps$.
Write $\widehat P$ for its output, $P=\widehat P|_{\delta=0}$,
$P_j=[x^j]P$ and $D_i=\partial_{\delta_i}\widehat P|_{\delta=0}$.
Interpolation in the three perturbations on a fixed real grid
after scaling by $u_i$ gives
\begin{equation}\label{eq:resbudgets}
 \norm{P-f}_F=O(\eps),\qquad \norm{D_i}_F=O(\eps^{1-r_i}).
\end{equation}
Indeed the degrees in the three errors are at most $4,2,1$.
This also works for complex coefficients and discs.

Since $P_7$ tends to a nonzero number, the three raw products
must have degrees $2,4,8$. If the second has degree at most three,
or only one last operand uses the quartic, the degree is at most six.
Rescale each product to be monic at zero perturbation and compensate
in later affine combinations. Write the first nominal product as
$q=x^2+\text{affine terms}$. Subtracting its affine part from the
stored product gives the available coordinate $X=x^2+\delta_1q$.
For the second nominal product write
\[
 U=(x^2+\alpha x+\xi)(x^2+\beta x+\chi),\qquad
 \zeta=\alpha\beta,\quad c=\alpha+\beta .
\]
The coordinate obtained by removing its lower terms is
\begin{equation}\label{eq:secondcoordinate}
 Q=(1+\delta_2)(X+\alpha x+\xi)(X+\beta x+\chi)
       -(\zeta+\xi+\chi)X-(\alpha\chi+\beta\xi)x-\xi\chi .
\end{equation}
Here $Q$ denotes the quartic coordinate, nominally $x^4+cx^3$.
The correction itself uses the perturbed $X$. This accounts for the
term $-\zeta$ in the first response below. After normalizing the
last operands the output has the form
\[
 \widehat P=\eta(1+\delta_3)AB+kQ+h_2X+h_1x+h_0,\qquad
 A=Q+a_2X+a_1x+a_0,\quad B=Q+b_2X+b_1x+b_0 .
\]
From now on evaluate $A,B$ and the following quantities at zero error
unless specified otherwise. Put
\[
 \begin{gathered}
 S_j=a_j+b_j,\qquad T=a_2b_1+b_2a_1,\qquad V=a_1b_1,\\
 W=\eta(A+B)+k,\qquad K=W(0),\\
 H=(2x^2+cx-\zeta)W+\eta(a_2B+b_2A)+h_2 .
 \end{gathered}
\]
Differentiation gives
\begin{equation}\label{eq:responses}
             D_1=qH,\qquad D_2=UW,\qquad D_3=\eta AB.
\end{equation}
Comparing coefficients of $P$ and $H$, with $H_j=[x^j]H$, yields
\begin{align}
 \eta&=P_8,\qquad c=P_7/(2\eta),&
 S_2&=P_6/\eta-c^2,\qquad S_1=P_5/\eta-cS_2, \notag\\
 K&=P_4-\eta(cS_1+a_2b_2),&
 \eta T&=P_3-cK, \label{eq:septid}\\
 H_2&=2P_4-\eta(cS_1+\zeta S_2),&
 H_1&=P_3-\eta\zeta S_1,\qquad H_0=P_2-\eta V-\zeta K .
 \notag
\end{align}

\subsection{Why a cheaper middle product forces two expensive ones}\label{sec:twoprices}
Write $C=|c|$. Since $0<|\eta|=O(\eps)$ and $|P_7|\asymp 1$,
\begin{equation}\label{eq:septscales}
 C\gtrsim\eps^{-1},\qquad |\eta|\asymp C^{-1},\qquad
 S_2/c^2\longrightarrow-1,\qquad S_1/c^3\longrightarrow1 .
\end{equation}
For polynomials of bounded degree, the norm of a product is comparable
to the product of the norms. Indeed multiplication is continuous
on the product of unit spheres, and its norm never vanishes there.

The combination
\[
 S_1H_2-S_2H_1=2P_4S_1-P_3S_2-\eta c S_1^2
\]
eliminates $\zeta$ and has magnitude comparable to $C^6$. Hence
$\norm{H}_F\gtrsim C^3$ and $\norm{D_1}_F\gtrsim C^3$ since $q$
is monic. The cubic coefficient of $U$ is $c$, and its two factors
have linear coefficients $\alpha,\beta$. Consequently
\[
 \norm{U}_F\gtrsim\max(C,|\zeta|),\qquad
 \norm W_F\ge\max(|K|,|\eta S_1|)\gtrsim\max(|K|,C^2).
\]
In particular $\norm{D_2}_F\gtrsim C^3$.

We also have $\norm{D_3}_F\gtrsim C^4$. Otherwise take a sequence
on which it is $o(C^4)$ and interchange $A,B$ so that
$|a_1|\ge|S_1|/2$. The product norm bound gives $\norm B_F=o(C^2)$.
Thus $b_1,b_2=o(C^2)$, $a_2=O(C^2)$ and $a_1=O(C^3)$.
In \eqref{eq:septid}, $K$ has magnitude comparable to $C^3$
since $a_2b_2=o(C^4)$. But $\eta T=o(C^4)$ contradicts
$\eta T=P_3-cK$.

These three estimates and \eqref{eq:resbudgets} give
$\rates\ge(4,4,5)$. If $r_2\ge5$ this proves the first alternative.
Otherwise $\norm{D_2}_F=o(C^4)$, so $K=o(C^3)$ and
$\zeta=o(C^2)$. By \eqref{eq:septid},
\[
 \frac{a_2b_2}{c^4}\longrightarrow-1,\qquad
 \frac{a_2b_1+b_2a_1}{c^5}\longrightarrow0 .
\]
After labeling, $a_2/c^2,b_2/c^2$ tend to the distinct nonzero
roots $u,v$ of $z^2+z-1=0$. The limits $l,l'$ of
$a_1/c^3,b_1/c^3$ solve $l+l'=1$ and $vl+ul'=0$.
The system is nonsingular and both limits are nonzero.
Thus $\norm{D_3}_F\gtrsim C^5$. Also $|\eta V|\asymp C^5$
while $\zeta K=o(C^5)$, so $|H_0|\gtrsim C^5$ and
$\norm{D_1}_F\gtrsim C^5$. By \eqref{eq:resbudgets} the two outer
rates are at least six. This proves necessity.

\subsection{Formulas attaining the two corners}\label{sec:septicbuild}
Write $p_j=[x^j]f$. Set $\eta=\eps>0$, prescribe $P=f+\eta x^8$,
and take $c,S_2,S_1$ from \eqref{eq:septid}. Now $C\asymp\eps^{-1}$.
Choose $q=x^2$ and $Q=(1+\delta_2)X(X+cx)$ with $X=(1+\delta_1)x^2$.
Set $a_0=b_0=0$ and use
\begin{equation}\label{eq:septicout}
 \widehat P=\eta(1+\delta_3)AB+KQ+(p_2-\eta a_1b_1)X+p_1x+p_0.
\end{equation}
It remains to satisfy the two equations for $K,T$ in
\eqref{eq:septid}. All error estimates below are for the full
polynomial output on the box. To bound successive changes switch
on the perturbations in order and retain the earlier ones.

\paragraph{Corner $(4,5,5)$.}
Take $a_1=0$, $b_1=S_1$, $a_2=a$, $b_2=S_2-a$, and choose
\[
 c a^2+(S_1-cS_2)a-c^2S_1-(p_3-cp_4)/\eta=0,\qquad
 a/c^2\longrightarrow\sqrt2-1 .
\]
After division by $c^5$ the limiting equation is $y^2+2y-1=0$
for $y=a/c^2$. Its roots are simple, so the chosen branch exists,
with real coefficients for real data. Taking $K$ from
\eqref{eq:septid} gives the nominal identity and $K=O(C^3)$.

With only the first error active, expand \eqref{eq:septicout} in
$X,x$. The two potentially larger contributions are
$\eta a S_1Xx$ and $KcXx$. Their coefficient sum is $p_3$.
All other coefficients are $O(C^3)$, so the first change costs
$O(C^3u_1)$ by telescoping powers of the bounded $X$. Before the
second error the last operands have norms $O(C^2)$ and $O(C^3)$.
Changing $Q$ by $J=\delta_2X(X+cx)$ changes the output by
$\eta(AJ+JB+J^2)+KJ$, of norm $O(C^4u_2)$ since
$\norm J_F=O(Cu_2)$. The perturbed operands retain their bounds,
so the last product costs $O(C^4u_3)$. The sum is $O(\eps)$
at the stated corner.

\paragraph{Corner $(6,4,6)$.}
Set $K=0$. Choose $a_2,b_2$ with sum $S_2$ and product
$p_4/\eta-cS_1$. Their discriminant divided by $c^4$ tends to five.
Thus $|a_2-b_2|\asymp C^2$ and real data admit real solutions.
Solve $a_1+b_1=S_1$ and $b_2a_1+a_2b_1=p_3/\eta$.
Then $a_1,b_1=O(C^3)$ and \eqref{eq:septid} holds.

Both last operands have norm $O(C^3)$. Changing $X$ alters each
by $O(C^2u_1)$, and the coefficient of $X$ outside the product
is $O(C^5)$. With $K=0$ the second change costs only $O(C^3u_2)$.
The total perturbation is $O(C^5u_1+C^3u_2+C^5u_3)=O(\eps)$.
Adding the nominal error $\eps$ proves sufficiency at both corners,
and smaller radii preserve the bounds. This completes the proof
of Proposition~\ref{prop:septic}.

\subsection{Checking all perturbation terms for a monomial}\label{sec:monomial}
For $f=x^7$ the two constructions can be checked exactly without
solving a parameter-dependent equation. Here $c=1/(2\eps)$ and
$S_2=-c^2$, $S_1=c^3$. Write
\[
 (a,b)=(a_2,b_2)/c^2,\quad
 (l,h)=(a_1,b_1)/c^3,\quad \kappa=K/(\eps c^4).
\]
The nominal identities reduce to
\[
 a+b=-1,\qquad l+h=1,\qquad ab+1+\kappa=0,\qquad ah+bl+\kappa=0 .
\]
The following rows solve all four equations.
\[
\begin{array}{c@{\quad}ccccc}
 \rates & a & b & l & h & \kappa\\
 \hline
 (4,5,5) & \sqrt2-1 & -\sqrt2 & 0 & 1 & 1-\sqrt2\\[2pt]
 (6,4,6) & (\sqrt5-1)/2 & -(\sqrt5+1)/2 &
 (1-1/\sqrt5)/2 & (1+1/\sqrt5)/2 & 0
\end{array}
\]
Set $\delta_i=\eps^{r_i}z_i$ in \eqref{eq:septicout}. The two
rows give, respectively,
\[
 \frac{\widehat P-x^7}{\eps}
 =x^8+
 \begin{cases}
 -x^4z_1/16+(\sqrt2-1)x^3(z_3-z_2)/32, & \rates=(4,5,5),\\[2pt]
 x^2(z_3-z_1)/320+x^4 z_2/16, & \rates=(6,4,6)
 \end{cases}
 +O(\eps).
\]
Indeed, at zero perturbation the four nominal identities cancel
the lower powers of $x$. For the linear terms, substitute
$X=(1+\delta_1)x^2$ and $Q=(1+\delta_2)X(X+cx)$ and collect the
constant powers of $\eps$ after division. The only possible
negative power in the first row's linear terms comes from
$(ah+bl+\kappa)c^5\delta_1x^3$ and vanishes. In both rows,
all coefficients of the nonlinear terms in $\del$ after division
are $O(c^6)$. Since $|\delta_i|\le\eps^4$ and $c=1/(2\eps)$,
their contribution is $O(\eps^2)$ uniformly for $|z_i|\le1$.
The general construction is in \cref{sec:septicbuild}.

At prices $(1,4,1)$ the cost per unit of $L$ is
$4+4\cdot5+5=29$ on the first vertex and $6+4\cdot4+6=28$
on the second. The lower bound for all septics
uses the response estimates in \cref{sec:respoly,sec:twoprices}.
\par\ifdim\pagetotal>.79\textheight\clearpage\fi
\section{Numerical data and verification}\label{sec:evidence}

\subsection{A single cut of a trained tensor train}\label{sec:cuts}
A tensor train (TT) with two cores takes $28\times28$ images to
$8\times16$ features by eight two-sided products
\cite[preprint, (5)]{ttr}. For a coefficient test we unfolded the
two cores into factors $L\in\R^{8\times224}$ and $R\in\R^{8\times448}$.
Rows correspond to cut labels, and $T=L^TR$ is the unfolding.
An alternative representation can use any eight rank-one terms across
this cut. One independent relative perturbation acts on each completed
term. The test charges the eight local precisions. It holds linear
operations and stored factors exact, allowing refactorization.

We used all five fitted tensor trains from a Fashion-MNIST
experiment \cite{fmn}. The split contained $5400/300/300$ images
per class for training, validation and calibration. We trained with
binary32 Adam and cross-entropy for ten epochs, using cosine decay
from $0.003$ to one twentieth of that value, and retained the earliest
minimum of the validation loss. We treated the fitted binary32
entries as exact dyadic numbers. Once the two cores are fixed, the
allocation depends only on the normalized singular values
$s_i=\sigma_i/\norm T_F$. We chose the $1\%$ relative Frobenius
tolerance retrospectively and used the same bit choices
$\{0,\ldots,8\}$ at $2\%$, $5\%$ and $10\%$.

\begin{table}[htbp]
\centering\small
\caption{Normalized singular values at the cut. An entry $a_i$ gives
the enclosure $a_i/10^8\le s_i<(a_i+1)/10^8$. Each row determines
all four minimum costs in \cref{tab:cuts}.}\label{tab:spectra}
\setlength{\tabcolsep}{.42em}
\begin{tabular}{@{}rrrrrrrrr@{}}
\toprule
Seed & $a_1$ & $a_2$ & $a_3$ & $a_4$ & $a_5$ & $a_6$ & $a_7$ & $a_8$\\
\midrule
1103&41771177&40994079&36112434&35384525&33838523&32553504&31699367&28440383\\
2311&45335568&38886100&36516793&35089719&32670644&32547021&30814524&28135000\\
3701&43642202&40925712&37486585&34026369&32673134&31923212&29983183&29526086\\
4801&42907269&40443853&39481940&34183346&33536013&31756432&29816496&27816857\\
6047&42544321&40364204&37860309&36624496&33660536&32843379&29215952&26845179\\
\bottomrule
\end{tabular}
\end{table}

\paragraph{Recovering the minimum costs.}
Start with $b_i=0$. For $c=0$ and $1$ separately, keep the eight
integer scores $u_i=(a_i+c)^2\,4^{8-b_i}$. At each step increment a
site of largest score among those with $b_i<8$, dividing its score by
four. By the \articlelink{observed}{marginal gain rule}, the sum of
the scores divided by $10^{16}4^8$ bounds the optimal squared
relative error from below for $c=0$ and above for $c=1$.
Both sums first cross each squared tolerance at the same budget.
For example, at seed $1103$ use five sevens and three sixes at
$53$ bits and six sevens and two sixes at $54$ bits. The respective
endpoints give errors above $1.0660\%$ and below $0.9708\%$.

\begin{table}[htbp]
\centering\small
\caption{Minimum total bits for each cut and tolerance. At $1\%$ the
last columns give an upper bound at 54 bits and a lower bound at 53
bits, in percent rounded outward. The uniform totals at the four
tolerances are $56,48,40,32$.}\label{tab:cuts}
\begin{tabular}{@{}rrrrrrr@{}}
\toprule
Seed & $1\%$ & $2\%$ & $5\%$ & $10\%$ & Upper at 54 & Lower at 53\\
\midrule
1103&54&46&36&28&0.9708&1.0660\\
2311&54&46&35&27&0.9640&1.0597\\
3701&54&46&35&27&0.9668&1.0588\\
4801&54&46&35&27&0.9565&1.0485\\
6047&54&46&35&27&0.9480&1.0469\\
\bottomrule
\end{tabular}
\end{table}

\paragraph{Spectral verification.}
Put $X=LL^T$, $Y=RR^T$. The squared nonzero singular values are
the nonzero eigenvalues of $XY$ since $AB$ and $BA$ have the same
nonzero spectrum. For the first check, clear denominators,
compute the characteristic polynomial by Newton identities, and
count roots strictly above
$t^2\tr(XY)$ by translating the polynomial and counting sign changes,
omitting zero coefficients. Descartes' rule is exact here because
all roots are real. Indeed the sign variations for a polynomial
and its reflection sum to at most its degree after removing zero
roots. Bisect $t\in[0,1]$ for 48 steps.

The second calculation scales each factor by $2^{149}$, removes
the gcd from each integer Gram matrix, and verifies both are positive
definite. At each endpoint compute the signs of the leading principal
minors of
\[
 t^2\tr(XY)X-XYX.
\]
Congruence by $X^{-1/2}$ reduces this to comparison with the
eigenvalues of $X^{1/2}YX^{1/2}$. For these data all pivots are
nonzero. Sign changes starting from the empty minor one count negative
pivots. Both checks isolate all eight positive ratios for each cut.
The smallest ratios lie between $0.26845$ and $0.29527$.
In particular a single site with at most four bits forces relative error
at least $0.26845/16$, whatever the other widths. The schedule with
seven eights and one five gives squared relative error
$(1+63s_8^2)/65536<10^{-4}$.

We cross-checked the budgets by dynamic programming and by
enumerating all $\binom{16}{8}=12870$ sorted schedules at each cut.
The unrestricted greedy rule reaches each tolerance before any
site needs a ninth bit, so removing the eight-bit cap leaves the
minima unchanged.

\subsection{Winograd filtering}\label{sec:filterdata}
For $p=2,4$ put $m=p+2$. We compute
$T_j(x,y)=\sum_{l=0}^2 x_{j+l}y_l$, $0\le j<p$.
These are one-dimensional minimal filtering problems
\cite[preprint, pp.~2 and 4]{lavin}. The six choices of interpolation
points are explicit design variants. The node order is
$(0,q,-q,\infty)$ at $p=2$ and $(0,1,-1,q,-q,\infty)$ at $p=4$.
Take $q=1/2,1,2$ and $q=1/2,2,3$, respectively. For $V_k$ the
$m\times k$ matrix of powers zero through $k-1$, the row at
infinity extracts the coefficient of degree $k-1$. Then
\[
 T(x,y)=V_p^T\left[(V_m^{-T}x)\odot (V_3y)\right],
\]
where $\odot$ is entrywise multiplication. Indeed multiplying the
kernel by an output test polynomial and interpolating gives the
transpose identity. Each input row is normalized before quantization,
moving the product of the row norms to the decoder. All six unrounded
maps were verified over the rationals. The first directions are
independent. For $p=2$, the sums $\sum_i d_i^{-2}$ in the
\articlelink{anglebound}{angle bound} are $1003/32,8,1003/32$ in the
listed order. For $p=4$ they are $4961/48,4961/48,69137/216$.
To obtain these numbers, let $A=V_m^{-T}$. The squared reciprocal
distance of normalized row $i$ from the span of the other rows is
$(AA^T)_{ii}[(AA^T)^{-1}]_{ii}$. Thus $\log_2(Q_Z/E_{\rm int}^Z)$ is bounded
above by $7.48$ bits for every allocation on these six designs.
This bound on possible gain for optimized interval coding leaves
room for reversals at two to four bits.

\paragraph{Plans and samples.}
Each site had choices $2,3,4$ bits with total at most $3m$.
The certificates of \cref{sec:fixedZ} cover $50$ and $435$ affordable
vectors per design at $p=2$ and $4$, respectively.
In the rounding comparison all assignments spend exactly $3m$,
giving $19$ and $141$ choices per design. The minimum of $Q_Z$
on this slice equals its minimum under the cap. The diagonal rule
minimizes $\sum_i4^{-b_i}\norm{w_i^{(0)}}_2^2$ with the original
normalized decoder. Ties use the first exact-spend vector in lexicographic
order. The predictions for the two rules coincided in all six designs.
We fixed these choices before sampling. To check the optimum
directly, form the rational columns in \cref{sec:fixedZ} from the
unnormalized rows of $V_m^{-T}$ and $V_3$. For each exact-spend vector
evaluate the trace in \eqref{eq:fixedtrace} and take its minimum.
Increasing a width cannot increase the trace, so this enumeration
also checks the optimum under the cap.

For each shape and each seed from $634001$ through $634004$, start
a fresh NumPy PCG64 generator. For dimension $n$, draw a
$16384\times n$ array of independent standard normal entries in row
order. Normalize each row and multiply row $i$ by $U_i^{1/n}$,
using a subsequent vector of independent uniform draws on $[0,1)$.
Generate the first ball ($n=m$) before the second ($n=3$).
Use the same pairs for all designs and allocations of that shape.
For a normalized product $z$ and $N=2^b$ the quantized value is
\[
 j=\min\{N-1,\max\{0,\floor{N(z+1)/2}\}\},\qquad
 q_N(z)=(2j+1-N)/N .
\]
This assigns interior ties to the upper cell. The remaining arithmetic
uses binary64. For each allocation we evaluated its own $W_*$ and
the original decoder. We report the mean Euclidean error and its
root mean square (RMS) over the same pairs.

\begin{table}[htbp]
\centering\small
\caption{Results over $65536$ pairs per shape. Bit strings follow node
order. The predicted vector minimizes both design objectives. The
observed vector minimizes sample mean error on the exact-spend menu
for the indicated decoder and is used only for evaluation.
$P$ and $U$ denote the predicted and uniform plans. Correlation
is Spearman's rank correlation between $Q_Z$ and mean error across
assignments, with midranks for exact ties.}\label{tab:filters}
\begin{tabular}{@{}ccccrrrrr@{}}
\toprule
$p$&$q$& Predicted & Observed & Mean $P$ & Mean $U$ & RMS $P$ & RMS $U$ & Correlation\\
\midrule
\multicolumn{9}{@{}l}{Each plan uses its own $W_*$}\\
2 & $1/2$ & 4332 & 4332 & 0.3384 & 0.3616 & 0.3744 & 0.4137 & $0.883$\\
2 & $1$ & 3333 & 3333 & 0.2244 & 0.2244 & 0.2467 & 0.2467 & $0.968$\\
2 & $2$ & 2334 & 2334 & 0.3382 & 0.3609 & 0.3739 & 0.4134 & $0.883$\\
4 & $1/2$ & 433332 & 333333 & 0.6311 & 0.6219 & 0.6727 & 0.6747 & $0.563$\\
4 & $2$ & 233334 & 333333 & 0.6301 & 0.6203 & 0.6720 & 0.6731 & $0.547$\\
4 & $3$ & 222444 & 334332 & 0.7274 & 0.6046 & 0.7654 & 0.6634 & $-0.316$\\
\midrule
\multicolumn{9}{@{}l}{Original decoder}\\
2 & $1/2$ & 4332 & 4332 & 0.3638 & 0.4065 & 0.4029 & 0.4689 & $0.979$\\
2 & $1$ & 3333 & 3333 & 0.2303 & 0.2303 & 0.2532 & 0.2532 & $0.968$\\
2 & $2$ & 2334 & 2334 & 0.3635 & 0.4057 & 0.4024 & 0.4685 & $0.979$\\
4 & $1/2$ & 433332 & 433332 & 0.7769 & 0.8235 & 0.8380 & 0.9157 & $0.950$\\
4 & $2$ & 233334 & 233334 & 0.7753 & 0.8199 & 0.8371 & 0.9124 & $0.952$\\
4 & $3$ & 222444 & 222444 & 0.9513 & 1.1675 & 1.0175 & 1.3923 & $0.880$\\
\bottomrule
\end{tabular}
\end{table}

For $p=4,q=3$, the observed vector $334332$ had mean error $0.5664$
after refitting. The predicted-to-uniform ratios lay between $1.200$ and $1.207$ across the four batches. Refitting reduced
the predicted plan's own error relative to its original decoder.
Uniform allocation gained more. A second computation used augmented least squares and a search
over cell boundaries. It reproduced the error summaries for all
$2\cdot4\cdot3(19+141)=3840$ decoder, batch, design and allocation
combinations on these same inputs.

\subsection{Two decoding calculations}\label{sec:codes}
In the \articlelink{twomechanisms}{threshold diagram}, three
four-level encoders share the nine boundaries
$t_j=-1+j/5$, $1\le j\le9$. Encoder $i$ counts thresholds with
indices $i,i+3,i+6$ for $i=1,2,3$. If the counts sum to $h$,
the decoded value is $-1+(2h+1)/10$, with maximum error $1/10$.

For the missing product, put $a=sy_1$, $c=sy_3$, $d=ty_1$.
Then $a(ty_3)=dc$. Write $q_1,q_3,q_5$ for the three rounded
values and $\eta=1/N$. On $|a|\ge c_\alpha$ with
$\eta\le c_\alpha/2$, the rounded pivot has magnitude at least
$c_\alpha/2$. Using $|c|,|d|,|ty_3|\le1$ gives
\[
 \left|\frac{q_5q_3}{q_1}-ty_3\right|
 \le\frac{|q_5q_3-dc|+|q_1-a|\,|ty_3|}{|q_1|}
 \le\frac{2(3+\eta)\eta}{c_\alpha}.
\]
The dependence on $c_\alpha$ explains the restriction to a fixed
success fraction in the joint decoding bound.
\clearpage
\renewcommand{\runhead}{Minhao Liu\hspace{1.5em}\textit{\papertitle}}
\phantomsection\label{sec:sources}
\end{document}